\documentclass[11pt, oneside]{article}
\usepackage[paper=a4paper, total={16cm,23cm}]{geometry}
\usepackage[T1]{fontenc}
\usepackage{setspace} 
\usepackage[hang]{footmisc} 
\usepackage{titling} 
\usepackage{tocloft} 
\usepackage{parskip} 
\usepackage{comment}

\usepackage{amsfonts}
\usepackage{amsmath}
\usepackage{amssymb}
\usepackage{mathrsfs, amsthm}
\usepackage{physics}
\usepackage{mathtools}
\numberwithin{equation}{section} 

\usepackage{xcolor}
\usepackage{array}
\usepackage{colortbl}
\definecolor{dark-red}{rgb}{0.50,0.12,0.12} 
\definecolor{mblue}{rgb}{0.30, 0.45, 0.70}
\definecolor{mred}{rgb}{0.70, 0.20, 0.20}
\definecolor{mgray}{rgb}{0.63, 0.63, 0.63}

\usepackage{hyperref} 
\hypersetup{colorlinks=true, allcolors=dark-red, linktoc=all}

\usepackage{cite}

\usepackage{tikz}
\usetikzlibrary{calc, patterns, decorations, decorations.markings, shapes, positioning, intersections, quotes, angles}
\usepackage[subrefformat=parens]{subcaption}

\hypersetup{pdftitle={Black hole reflection amplitudes via interior analytic continuation},pdfauthor={Joydeep Chakravarty and Diksha Jain}}
\newcommand{\mathdefault}[1][]{}

\newcommand{\beq}{\begin{equation}}
\newcommand{\eeq}{\end{equation}} 
\newcommand{\del}{\partial}
\newcommand{\lc}{\left(}
\newcommand{\rc}{\right)}
\newcommand{\ls}{\left[}
\newcommand{\rs}{\right]} 
\newcommand{\ic}{\mathrm{i}}
\newcommand{\diff}{\mathrm{d}}

\definecolor{changeblue}{RGB}{0,73,185}

\begin{document}


\hypersetup{pageanchor=false}
\begin{titlingpage}
    \vspace*{3em}
    \onehalfspacing
    \begin{center}

   {\LARGE Black hole reflection amplitudes\\[0.25em] via interior analytic continuation}

    \end{center}
    \singlespacing
    \vspace*{2em}
      \begin{center}
        \textbf{
       Joydeep Chakravarty$^{1,2}$ and Diksha Jain$^{3}$
        }
    \end{center}
    \vspace*{1em}
    \begin{center}
        \textsl{
        $^{1}$Department of Physics, Harvard University, Cambridge, MA, USA \\[0.5\baselineskip]
        $^{2}$Department of Physics, McGill University, Montr\'eal, QC, Canada \\[0.5\baselineskip]
        $^{3}$Department of Applied Mathematics and Theoretical Physics, \\ University of Cambridge,
        Cambridge, UK \\[\baselineskip]
        }
  \href{mailto:joydeepchakravarty@fas.harvard.edu}{\small joydeepchakravarty@fas.harvard.edu},
  \href{mailto:dj428@cam.ac.uk}{\small dj428@cam.ac.uk}
    \end{center}
    \vspace*{3em}
    \begin{abstract}
At fixed angular momentum, a black hole reflects an exponentially small part of a high-frequency wave. For Schwarzschild the decay rate is set by the singularity. We compute the reflected amplitude by continuing the exterior wave equation to complex radius and matching it to local solutions near the singularity. For scalars, photons and gravitons we obtain the prefactor of this exponential and its first corrections, and verify them numerically. For Kerr the continuation ends instead at a complex radius where two turning points merge. The decay rate is then set by this point rather than by the Hawking temperature, and stays finite as the temperature goes to zero. The prefactor carries a power of the frequency set by the angular mode, and slow rotation can more than double the energy reflected in the scalar case, compared with Schwarzschild at the same mass.
    \end{abstract}
\end{titlingpage}
\hypersetup{pageanchor=true}
\tableofcontents

\section{Introduction}
\label{sec:intro}

Consider a wave incident upon an asymptotically flat black hole of mass $M$. Specifically, we are interested in a single partial wave, keeping its angular labels fixed as its frequency $\omega$ is increased. At high frequency the wave passes well above the peak of the potential barrier outside the horizon, and, following geometric optics, we would naively predict that the wave falls into the black hole. A distant observer, however, receives an exponentially suppressed reflected wave. We ask what sets the amplitude of this wave and also how it changes when the black hole rotates.\footnote{A high-frequency plane wave also contains modes with large angular momentum. On Schwarzschild, modes above a threshold $\ell\simeq 3\sqrt{3}\,M\omega$ miss the black hole and account for much of the scattering of a plane wave \cite{Fabbri:1975,Sanchez:1976,Sanchez:1978,Andersson:1995}.} 

In the simplest case of Schwarzschild, an expansion in inverse powers of the frequency misses the reflected wave. Such an expansion describes the transmitted wave to successively higher accuracy, but the reflection is smaller than every power of $1/\omega$. To follow this small contribution, we continue the exterior solution to complex values of the radial coordinate. As we deform the contour into the lower half of the complex $r_*$ plane, the incident wave decreases in magnitude and the reflected wave grows. Using this behavior, we can follow a path on which the two terms are of comparable order, even though their coefficients at infinity differ enormously. This allows us to track both terms through the region where geometric optics breaks down and determine the reflection amplitude measured at infinity. This use of complex paths goes back to the theory of reflection above a smooth barrier \cite{PK,LL,BerryMount:1972,Berry:1982}.\footnote{For earlier phase-integral treatments of black hole quasinormal modes and Schwarzschild scattering, see Refs.~\cite{Froman:1992,Andersson:1992,Andersson:1995}.}

For Schwarzschild the curve follows the analytically continued interior and passes around the curvature singularity at $r=0$. To extend the construction to a rotating black hole, we have to find a different curve, since the Kerr radial equation is regular at $r=0$. The Kerr curve passes close to two turning points that merge at high frequency. In both geometries the boundary conditions are those of the exterior scattering problem. The interior enters only through this continuation of the exterior geometry, so the result also applies to a black hole formed by collapse after the exterior has settled down and on timescales short compared with the evaporation time. Conversely, any modification confined behind the horizon that leaves the exterior wave equation and its boundary conditions unchanged does not alter the reflection amplitude.

\begin{figure}[!tbp]
\centering
\resizebox{0.99\textwidth}{!}{%
\begin{tikzpicture}[>=latex]
\begin{scope}[shift={(0,0.76)}, scale=1.28]
 \fill[gray!16] (0,-2.60) .. controls (0.38,-1.40) and (0.44,-0.10) .. (0.34,1.20) -- (0,1.20) -- cycle;
 \draw[thin, gray!85] (0,-2.60) .. controls (0.38,-1.40) and (0.44,-0.10) .. (0.34,1.20);
 \draw[thick] (0,-2.60) -- (0,1.20);
 \draw[thick] (1.40,1.20) -- (2.60,0.00) -- (0,-2.60);
 \draw[thin, gray] (0,-0.20) -- (1.40,1.20);
 \draw[thick] (0,1.20) \foreach \i in {1,...,7} { -- ++(0.10,0.07) -- ++(0.10,-0.07) };
 \draw[densely dotted, gray!90, thick] (0,-2.60) .. controls (1.55,-0.95) and (1.68,0.45) .. (1.40,1.20);
 \draw[->, thick, mred] (2.046,-0.475) -- (1.506,0.065);
 \draw[->, thick, mred] (1.486,0.085) -- (0.766,0.805);
 \draw[->, thick, mred] (1.486,0.085) -- (1.956,0.555);
 \node[left] at (-0.05,-0.85) {\footnotesize $r=0$};
 \node[above] at (0.54,1.30) {\footnotesize singularity};
 \node at (0.88,0.95) {\scriptsize $\mathcal H^+$};
 \node[above right] at (2.00,0.60) {\scriptsize $\mathcal I^+$};
 \node[below right] at (1.38,-1.24) {\scriptsize $\mathcal I^-$};
 \node[above right, inner sep=2pt] at (1.44,1.22) {\scriptsize $i^+$};
 \node[right, inner sep=2pt] at (2.60,0.00) {\scriptsize $i^0$};
 \node[below, inner sep=2pt] at (0,-2.60) {\scriptsize $i^-$};
 \node[below left, inner sep=1.5pt, mred] at (1.22,0.34) {\scriptsize $\mathcal T_\ell$};
 \node[above left, inner sep=1.5pt, mred] at (1.82,0.46) {\scriptsize $\mathcal R_\ell$};
\end{scope}
\node at (1.59,-3.12) {\small (a) {Black hole formed by collapse}};
\draw[->, thick, dark-red] (4.05,0.00) -- (5.76,0.00);
\node[above] at (4.905,0.06) {\footnotesize analytic};
\node[below] at (4.905,-0.06) {\footnotesize continuation};
\begin{scope}[shift={(6.14,0.05)},color=black,
      move/.style={line width=1.03pt,black,postaction={decorate},
           decoration={markings,mark=at position .5 with {\arrow{latex}}}}]
\foreach \xpos/\titleturn in {2.0/Half-turn,6.60/Full turn}{
 \begin{scope}[shift={(\xpos,0)}]
 \node[font=\small\bfseries] at (0,2.36) {\titleturn};
 \fill[gray!5] (-2.0,-1.73) rectangle (2.0,1.73);
 \draw[black!75,thin,->] (-2,1.73)--(2.04,1.73);
 \draw[black!65,thin,densely dashed] (-2,-1.73)--(2,-1.73);
 \node[font=\footnotesize] at (0,1.37) {Real exterior, $\mathrm{Im}\,r_*=0$};
 \node[font=\footnotesize] at (0,-2.10) {First image, $\mathrm{Im}\,r_*=-\beta_H/2$};
 \draw[mblue,thin] (-2,0)--(0,0);
 \draw[mred,line width=.9pt] (0,0)--(2,0);
 \fill[black] (0,0) circle (1.8pt);
 \node[font=\footnotesize] at (-1.32,-.31) {{Interior}};
 \end{scope}
}
\begin{scope}[shift={(2,0)}]
 \draw[move] (-1.93,.075)--(-.56,.075);
 \draw[move] (-.56,.075) arc(180:0:.56);
 \draw[move] (.56,.075)--(1.93,.075);
 \node[font=\footnotesize] at (-1.32,.37) {Horizon};
 \node[font=\footnotesize] at (1.31,.37) {Infinity};
 \node[font=\footnotesize,align=center] at (0,-.46) {$r=0$\\[1pt]{$\mathrm{Im}\,r_*=-\beta_H/4$}};
 \node[font=\small] at (0,-1.18) {$\mathcal R_\ell$ to leading order};
\end{scope}
\begin{scope}[shift={(6.60,0)}]
 \draw[move] (1.94,.15)--(.71,.15);
 \draw[move] (.71,.15) .. controls (.40,.15) and (.30,.59) .. (0,.59) arc (90:270:.59);
 \draw[line width=1.03pt] (0,-.59) .. controls (.30,-.59) and (.40,-.15) .. (.71,-.15);
 \draw[move] (.71,-.15)--(1.94,-.15);
 \node[font=\footnotesize] at (1.31,.43) {Above cut};
 \node[font=\footnotesize] at (1.31,-.43) {Below cut};
 \node[font=\small] at (0,-1.18) {Jump $\mathcal D(\omega)$};
\end{scope}
\node at (4.30,-3.17) {\small (b) Schwarzschild in the complex $r_*$ plane};
\end{scope}
\end{tikzpicture}}
\caption{(a) In a single-sided black hole (collapsing region shaded), a wave sent in from past null infinity ($\mathcal I^-$) encounters the exterior potential (schematically depicted by the dotted line). Most of the wave crosses the horizon ($\mathcal H^+$). The reflected part reaches future null infinity ($\mathcal I^+$). (b) The two paths in the complex $r_*$ plane. In each panel the top line represents the real exterior and the dashed line its first image. The dot marks the image of $r=0$ {at ${\rm Im}\,r_*=-\beta_H/4$, the blue line to its left is the interior $0<r<r_s$,} and the red line is the branch cut. {On this middle line the outgoing wave $e^{\ic\omega r_*}$ is larger than the incoming wave $e^{-\ic\omega r_*}$ by a factor $e^{\beta_H\omega/2}$, which compensates the suppression of $\mathcal R_\ell$.} The arrows indicate the direction in which we continue the same exterior solution along each path.}
\label{fig:intro}
\end{figure}
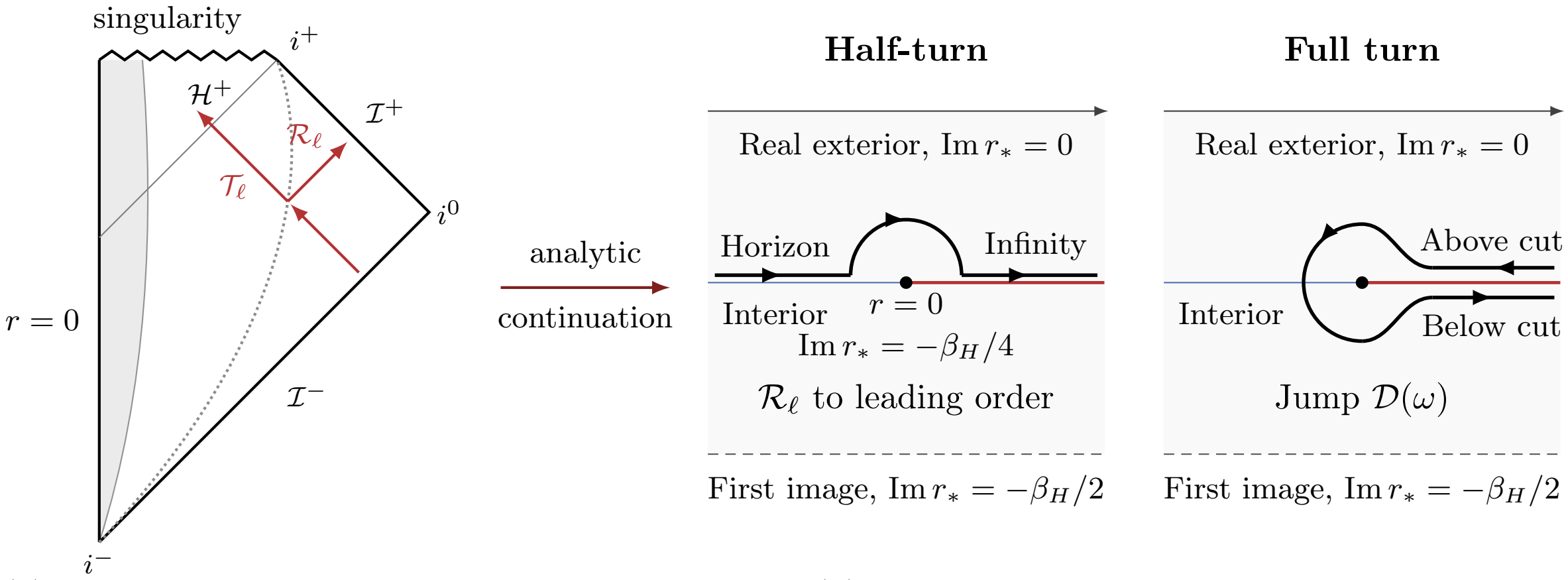

To see how the curve determines the amplitude, consider \textbf{Schwarzschild} in the tortoise coordinate $r_*$. Far from the barrier the waves have phases $e^{\pm\ic\omega r_*}$. The analytically continued potential is periodic under the shift $r_*\to r_*+\ic\beta_H/2$, where $\beta_H=8\pi M$ is the inverse Hawking temperature. The nearest image of $r=0$ corresponds to {$r_*=-\ic\beta_H/4$}. This value sets the suppression $e^{-\beta_H\omega/2}$ in the reflection amplitude \cite{Itzhaki:2018,Basha:2018pvt}. Figure~\ref{fig:intro} shows the two contours in the $r_*$ plane.

To use this periodicity, let $f_-$ be the solution with unit ingoing amplitude and no outgoing wave at the horizon, and let $A_{\rm in}$ and $A_{\rm out}$ be its incoming and outgoing amplitudes at infinity. Continuing $f_-$ once counterclockwise around the singular point in the $r_*$ plane, from above its branch cut to below it, changes the outgoing coefficient by an amount $\mathcal D(\omega)$ (initial minus final). Comparing the solution with its translated image gives
\beq
\mathcal R_\ell(\omega)=\frac{A_{\rm out}(\omega)}{A_{\rm in}(\omega)},
\qquad
\mathcal D(\omega)=A_{\rm out}(\omega)\big(1-e^{-\beta_H\omega}\big).
\label{intro-images}
\eeq
The \emph{half-turn} follows the solution clockwise around the image of $r=0$ in the $r_*$ plane, from the horizon side towards infinity. It gives the leading reflection amplitude. The \emph{full~turn} runs counterclockwise from just above the cut to just below it and gives the jump $\mathcal D(\omega)$.

Here $\mathcal R_\ell$ is the reflection amplitude, and $|\mathcal R_\ell|^2$ is the fraction of the incident energy reflected to infinity. Extracting $A_{\rm out}$ by directly solving the wave equation in the exterior requires tracking exponentially small terms and is difficult. We can instead compute the leading reflection amplitude $\mathcal R_\ell$ by solving the analytically continued wave equation within a distance of order $1/\omega$ of the singular point in $r_*$. There it reduces to Bessel's equation. The discontinuity $\mathcal D(\omega)$ can be computed using analytic properties of Bessel functions. The same Bessel equation appears in calculations of quasinormal frequencies and of scattering at large imaginary frequency \cite{MotlNeitzke,Neitzke:2003,Harmark:2007}.

For fixed angular labels the resulting expansion is
\beq
\mathcal R_\ell(\omega)\simeq e^{-\beta_H\omega/2}\ls C_0+\frac{C_1}{(\omega r_s)^{1/2}}+\frac{C_2}{\omega r_s}+\dots\rs,
\qquad r_s=2M,\qquad \ell(\ell+1)\ll\sqrt{\omega r_s}.
\label{intro-schw}
\eeq
The leading coefficient is set by the index $\nu$ of the Bessel equation, $C_0=-2\ic\cos(\pi\nu)$, with $\nu=j/2$ for spin-$j$ Regge-Wheeler modes and $\nu=0$ for polar Zerilli perturbations. Thus $C_0=-2\ic$ for a scalar. For photons $C_0$ vanishes, so the expansion starts at order $(\omega r_s)^{-1/2}$. For axial and polar gravitational waves $C_0$ takes opposite signs, $+2\ic$ and $-2\ic$, respectively, meaning that a reflected graviton reverses its helicity at high frequency. We compute $C_1$ and $C_2$ for all three fields and compare the expansion with numerical solutions of the exterior equations. The power corrections in \eqref{intro-schw} come from a single passage around the singular point. To resolve individual windings around the horizon using \eqref{intro-images}, we would need $\mathcal D(\omega)$ to exponential accuracy.

For \textbf{Kerr} the first question is where to continue the radial solution. At fixed angular labels the scalar angular wave function concentrates near the poles, $\theta=0,\pi$, as the frequency increases. At either pole, the Kerr singularity condition reduces to \(r^2+a^2=0\), where \(a=J/M\). Continuing the radial coordinate into the complex plane gives two roots, $r=\pm\ic a$. These are also the points where the leading radial momentum vanishes. For reflection at positive frequency, the relevant pair of turning points approaches $r=-\ic a$. Propagation to this point gives a decay $e^{-E(a)\omega}$. The rate $E(a)$ approaches the Schwarzschild value $4\pi M$ at small rotation. As $a\to M$ it approaches $(4+3\pi)M$, with the high-frequency limit taken first. The reflected wave thus has a finite decay rate even as the Hawking temperature tends to zero.\footnote{{For related recent work on Kerr, see}~\cite{Bonelli:2021,Bautista:2023,Arnaudo:2026gtd,Ciattaglia:2026uie,Abedi:2026Kerr}.}

\begingroup\clubpenalty=10000 Rotation changes the local equation as well. Near $r=-\ic a$ it takes Whittaker's form, and the scalar prefactor acquires a power of the frequency set by the angular labels. To understand how the constant Schwarzschild prefactor is recovered, consider the images of the two critical points in $r_*$. At small $a$ they are separated by a distance of order $a^2/M$. The wave resolves them when this distance is large compared with $1/\omega$. For $a^2\omega/M\ll1$ the two points act together and the Schwarzschild result follows. In between, a slowly rotating black hole can reflect more energy than a Schwarzschild black hole of the same mass. For the scalar monopole at the same frequency and incident flux, the ratio of reflected energies peaks at $2.28$ near $a^2\omega/M=0.186$ in the slow-rotation limit. Both reflected waves are exponentially small.\par\endgroup

For photons and gravitons, the localization near the axis has a further consequence. Most angular modes occur in pairs and have the same decay rate and frequency power as a scalar with the corresponding angular labels. For some of the lowest levels at fixed $m$ there is no partner. The incoming wave and an outgoing wave of the same helicity are then concentrated at opposite poles. A photon preserves its helicity, so its reflection involves the exponentially small overlap between the two poles. Its amplitude acquires an extra factor $e^{-2a\omega}$. A graviton can return to the same pole by reversing its helicity. The amplitude then retains the radial decay rate $E(a)$, with a prefactor one power of $\omega$ lower than the paired-mode formula would give. The smallness of the angular Teukolsky-Starobinsky constants for these modes and the possibility of gravitational helicity reversal were known \cite{CasalsTeixeira:2021,Dolan:2008}. We obtain the leading constants and use them to determine the reflected amplitudes.
 
For {an} uncharged scalar on a Reissner-Nordstr\"om black hole, the singularity at $r=0$ is timelike. For black holes with charge $0<Q<M$, the exponential remains the same as for Schwarzschild{,} $e^{-4\pi M\omega}$, while the leading coefficient changes to $-\ic\sqrt{3}$. The first correction depends on the charge.

We also consider the limit in which $\ell$ grows with $\omega$ so that the impact parameter $b=(\ell+\tfrac12)/\omega$ stays fixed below the capture threshold. For Schwarzschild, as $b$ increases towards the threshold, the turning point moves from the neighborhood of the singularity towards the photon sphere. We compute how the reflection changes between these regimes.

For the Schwarzschild scalar, several earlier calculations address the same partial wave at large positive real frequency. The decay $e^{-4\pi M\omega}$ was traced to the singularity in \cite{Itzhaki:2018} and derived in the first Born approximation in \cite{Basha:2018pvt}. The methods differ in how they treat the wave near this point. The first Born approximation uses the full potential but replaces the wave in the scattering integral by the incident wave. It gives $\pi/2$ for the modulus of the prefactor. A solvable approximation to the radial equation gives $\sqrt{2}$ \cite{Liu:1996,Andersson:1997,Correia:2025bhsmatrix}. This equation preserves the location of the singularity but changes the strength of the inverse-square term there. Using the local equation derived from the full Schwarzschild potential, we obtain $2$ for the same coefficient and check this value by numerical integration outside the horizon. Section~\ref{sec:schw-numerics} gives the numerical comparison and discusses the estimate obtained from the exterior scattering map in \cite{Masaood:2026}. Table~\ref{tab:summary} summarizes the results and their origins.

\begin{table}[tbp]
\centering
\small
\setlength{\tabcolsep}{4pt}
\renewcommand{\arraystretch}{1.25}
\begin{tabular}{|>{\centering\arraybackslash}m{.204\linewidth}%
                |>{\centering\arraybackslash}m{.385\linewidth}%
                |>{\centering\arraybackslash}m{.102\linewidth}%
                |>{\centering\arraybackslash}m{.230\linewidth}|}
\hline
Geometry and regime & Leading behavior of the reflected amplitude & Equation & Origin of results\\
\hline
Schwarzschild,\par fixed $\ell$ & Scalars and gravitons have modulus $2e^{-4\pi M\omega}$. For photons the exponential is multiplied by a term of order $(\omega r_s)^{-1/2}$. & \eqref{leading-result},\par \eqref{result-Maxwell} & Decay rate \cite{Itzhaki:2018,Basha:2018pvt}\par This work (real-frequency prefactors)\\
Schwarzschild,\par fixed $b$ below capture & The decay rate $E(b)$ falls to zero as the turning point approaches the photon sphere. & \eqref{E-of-b} & Turning-point formula \cite{PK,LL}\par New (connection to fixed $\ell$)\\
\hline
Kerr, scalar & A mode-dependent power of $\omega$ multiplies $e^{-E(a)\omega}$. & \eqref{kerr-result} & Scalar, this work\par Gravitational rate \cite{Abedi:2026Kerr}\\
Kerr, paired photon and graviton modes & The scalar decay rate and frequency power apply. The coefficient depends on spin. & \eqref{kerr-spin-paired} & Photon, this work\par Graviton, see also \cite{Abedi:2026Kerr}\\
Kerr, unpaired\par photons & The angular wave supplies an additional factor $e^{-2a\omega}$. & \eqref{kerr-photon-unpaired} & Small angular constants \cite{CasalsTeixeira:2021}\par New (photon decay rate)\\
Kerr, unpaired\par gravitons & Helicity reversal dominates. The decay rate is $E(a)$. & \eqref{kerr-graviton-unpaired} & Helicity reversal \cite{Dolan:2008}\par Energy for $\ell=m$ \cite{Abedi:2026Kerr}\par Helicity analysis, this work\\
Kerr, slow rotation & The scalar amplitude can exceed its Schwarzschild value before the faster Kerr decay sets in. & \eqref{crossover-function} & Schwarzschild rate \cite{Itzhaki:2018,Basha:2018pvt}\par New (crossover function)\\
\hline
Reissner-Nordstr\"om,\par uncharged scalar & At fixed $0<Q<M$ the modulus is $\sqrt3\,e^{-4\pi M\omega}$. & \eqref{RN-result} & Decay rate \cite{Basha:2018pvt}\par New (prefactor)\\
\hline
\end{tabular}
\caption{Leading reflection amplitudes. The Kerr results at fixed $0<a<M$ assume $a^2\omega/M\gg1$. For the connection between fixed $b$ and fixed $\ell$, see \S\ref{sec:impact}.}
\label{tab:summary}
\end{table}

\begingroup\interfootnotelinepenalty=10000 In anti-de Sitter space, null paths that reach the singularity of an eternal black hole account for singularities of correlation functions at complex times \cite{Fidkowski:2003nf,Festuccia:2005pi,Dodelson:2023vrw,Ceplak:2024bja,Ceplak:2025censor, Amado:2008Cavities}. Thermal correlators can also encode the proper time from the horizon to the singularity \cite{Grinberg:2020fdj,Singhi:2024sdr}. For related work on thermal correlators and their operator product expansions, see \cite{Singhi:2026xbc,Barrat:2025twb,Arnaudo:2026axe,Oh:2026qcm,Jia:2026qvp,Bhattacharya:2026fqs,Ratcliffe:2026fux}. Other studies have explored four-point functions \cite{Chakravarty:2025four,Chakravarty:2026xvr}, bulk-cone singularities \cite{Chen:2025cee,Chen:2025jbf,Almheiri:2026cpv} and the relation to Kasner exponents \cite{Hartnoll:2026,Oh:2026dky,Lyu:2026xec,Liu:2026nid}. Complex geodesics and quasinormal modes are discussed in \cite{Batra:2026gbq,Chen:2026efa,Parnachev:2026mai,Grozdanov:2026c,Arnaudo:2026,Grozdanov:2026,Grozdanov:2026b}, and the fate of bouncing singularities beyond the classical limit in \cite{LiuRuan:2026Bouncing,Dodelson:2025,Buric:2026,Komargodski:2026,Grozdanov:2026gaq}. A closer analogue is the continuation of a single-exterior correlator at large real frequency \cite{AfkhamiJeddi:2025} (see also \cite{Jia:2025jbi,Giombi:2026kdz,Jia:2026ryl,Chakravarty:2026fdm, Chakravarty:2026les}). There, the bouncing geodesic ends on the other boundary of the two-sided geometry. In our scattering problem the reflected wave returns to the same exterior and probes the analytic continuation of the exterior geometry. 

Section~\ref{sec:method} explains how matching fixes the frequency dependence of the reflected wave. We carry out the calculation and compare with exterior scattering data for Schwarzschild in \S\ref{sec:schw} and Kerr in \S\ref{sec:kerr}. We turn to charged black holes and Kasner singularities in \S\ref{sec:charged} and discuss the implications for exterior measurements in \S\ref{sec:discussion}.

\section{The matching problem at high frequency}
\label{sec:method}

The leading power of $\omega$ multiplying the exponential decay can be found by matching the local solution to the incoming and outgoing WKB waves where their regimes of validity overlap. Consider a scalar field at fixed angular labels and real $\omega>0$. In the tortoise coordinate $r_*$ the radial equation is
\beq
\frac{\diff^2\psi}{\diff r_*^2}+\big[\omega^2-V(r_*,\omega)\big]\psi=0 .
\label{general-radial}
\eeq
We allow $V$ to depend on $\omega$ because for Kerr both the angular eigenvalue and the frame-dragging term proportional to $am\omega$ depend on frequency. The ingoing wave at the horizon is $e^{-\ic\omega r_*}$ for Schwarzschild and $e^{-\ic(\omega-m\Omega_H)r_*}$ for Kerr, where $\Omega_H$ is the angular velocity of the horizon. In both cases $V\to0$ at infinity. 

We use $\pm$ subscripts to indicate how a solution behaves at $r_* \to \pm \infty$. Let us take $f_-$  to be the solution with unit ingoing amplitude at the future horizon. At infinity we expand it in the two solutions $f_+^{\rm in}$ and $f_+^{\rm out}$ that approach $e^{-\ic\omega r_*}$ and $e^{\ic\omega r_*}$, respectively,
\beq
f_-=A_{\rm in}f_+^{\rm in}+A_{\rm out}f_+^{\rm out}.
\label{general-basis}
\eeq
With $W[f,g]=fg'-f'g$, where a prime denotes $\diff/\diff r_*$, we have $W[f_+^{\rm in},f_+^{\rm out}]=2\ic\omega$. Taking the Wronskian of \eqref{general-basis} with each basis function gives
\beq
A_{\rm in}=\frac{W[f_-,f_+^{\rm out}]}{2\ic\omega},
\qquad
A_{\rm out}=-\frac{W[f_-,f_+^{\rm in}]}{2\ic\omega}.
\label{Wronskians}
\eeq
The Wronskians are constant. We may therefore evaluate them at any point to which all three solutions can be continued along the same path. The advantage of doing so becomes clear at large $\mathrm{Re}\,r_*$, where
\beq
\left|\frac{A_{\rm out}f_+^{\rm out}}{A_{\rm in}f_+^{\rm in}}\right|
\sim \left|\frac{A_{\rm out}}{A_{\rm in}}\right|e^{-2\omega\,\mathrm{Im}\,r_*}.
\label{general-waves}
\eeq
Below the real axis the exponential can compensate for the small reflected amplitude. The coefficients themselves remain fixed under a deformation that preserves the branches of the solutions and their normalizations at both ends.

As $\omega$ increases, the relevant turning points approach a singular point $r_{*,s}$ of \eqref{general-radial}. For Schwarzschild this is the image of $r=0$. For Kerr it is the image of a point of the tortoise map where the radial equation in $r$ is regular. We need a contour that reaches its neighborhood from the exterior without encountering another singularity. We check this in \S\ref{sec:images-shift} and \S\ref{sec:kerr-singular}. Near $r_{*,s}$ an inverse-square term in $V$ competes with $\omega^2$ over a distance of order $1/\omega$. With $z=r_*-r_{*,s}$ and $y=\omega z$ the equation becomes
\beq
\frac{\diff^2\psi}{\diff y^2}+
\left[1-\frac{1}{\omega^2}V\!\left(r_{*,s}+\frac{y}{\omega},\omega\right)\right]\psi=0 .
\label{general-scaling}
\eeq
We take $\omega$ large at fixed $y$. For Schwarzschild and Reissner-Nordstr\"om only the inverse-square term survives in $V/\omega^2$. For Kerr at fixed nonzero rotation there is also a term proportional to $\omega/z$ in $V$. It survives as a $1/y$ term in the local equation. These two cases give Bessel's and Whittaker's equations, respectively.

\pagebreak[3]
In the overlap with the WKB solution on the ray leading to infinity ($1\ll |y|\ll \omega r_s$ for Schwarzschild and $1\ll |y|\ll a^2\omega/M$ for Kerr), the two local equations have the form
\beq
\frac{d^2\psi}{dy^2}+\left[1-\frac{2\ic\kappa}{y}+O(y^{-2})\right]\psi=0,
\qquad
\kappa=0\quad\text{(Schwarzschild)},\qquad
\kappa=\frac{2n+1}{4}\quad\text{(Kerr)},
\label{general-overlap}
\eeq
where $n=\lfloor(\ell-m)/2\rfloor$ for the Kerr scalar, as derived in \S\ref{sec:kerr-local}. For {an} uncharged scalar on Reissner-Nordstr\"om we also have $\kappa=0$ (\S\ref{sec:RN}). Substituting $\psi =e^{\pm\ic y}y^p$ gives $2\ic(\pm p-\kappa)/y$ at first order in $1/y$. Thus the two waves behave as $e^{\pm\ic y}y^{\pm\kappa}$. The solution ingoing on the horizon side fixes their relative coefficient when we continue it through the local region.

We can now separate the frequency dependence from the radial dependence by writing each wave in terms of $z$,
\beq
e^{\pm\ic y}y^{\pm\kappa}
=e^{\mp\ic\omega r_{*,s}}(\omega M)^{\pm\kappa}
 e^{\pm\ic\omega r_*}(z/M)^{\pm\kappa}.
\label{general-matching}
\eeq
The factors $e^{\pm\ic\omega r_*}(z/M)^{\pm\kappa}$ match the WKB waves continued from infinity up to factors independent of $\omega$. The remaining factors multiply their coefficients. Provided the leading local reflection coefficient is nonzero, at fixed black hole parameters and angular labels the ratio of the coefficients therefore scales as
\beq
\frac{A_{\rm out}}{A_{\rm in}}\propto
(\omega M)^{2\kappa}\,e^{-2\ic\omega r_{*,s}}
\qquad (\omega\to+\infty).
\label{general-amplitude}
\eeq
For the Schwarzschild scalar, $\kappa=0$ and the prefactor is constant. For Schwarzschild photons the leading coefficient vanishes, so we have to go to the next order. For the Kerr scalar at fixed $0<a<M$ the power is $2\kappa=n+\tfrac12$, as in \eqref{kerr-result}. To find the complex constant of proportionality we must solve the local equation and keep track of the phases acquired on the way to infinity.

Two approximations enter this argument. The WKB waves must remain valid along the contour outside the matching region. Inside it, the terms omitted from \eqref{general-scaling} at large $\omega$ must be small. We do not derive a bound on the remainder. We test the expansion by solving the exterior scattering problem numerically with the same boundary conditions and phase convention. Appendix~\ref{app:numerics} describes how we resolve the exponentially small reflected wave on the real axis.

\section{Schwarzschild}
\label{sec:schw}

For Schwarzschild the periodicity of the potential in imaginary $r_*$ gives an exact relation between the reflected wave and the jump $\mathcal D(\omega)$ defined in \eqref{intro-images}. We use the high-frequency expansion to evaluate the jump and the phase of $A_{\rm in}$ in \eqref{intro-images}.

\subsection{The radial equation and scattering data}
\label{sec:setup}

Consider a massless wave incident from infinity on a Schwarzschild black hole of mass $M$. With $r_s=2M$ and inverse Hawking temperature $\beta_H$, the metric is
\beq
\diff s^2=-f(r)\,\diff t^2+\frac{\diff r^2}{f(r)}+r^2\diff\Omega_2^2,
\qquad f(r)=1-\frac{r_s}{r},
\qquad \beta_H=4\pi r_s .
\label{Schwarzschild-metric}
\eeq
For a massless scalar field $\Phi$, the Klein-Gordon equation on this background is
\[
\Box_g\Phi=-\frac{1}{f}\partial_t^2\Phi
+\frac{1}{r^2}\partial_r\!\left(r^2 f\,\partial_r\Phi\right)
+\frac{1}{r^2}\Delta_{S^2}\Phi=0 .
\]
We expand the field in frequency and spherical harmonics,
\[
\Phi(t,r,\theta,\phi)=
\sum_{\ell=0}^{\infty}\sum_{m=-\ell}^{\ell}
\int_{-\infty}^{\infty}\frac{\diff\omega}{2\pi}\,
e^{-\ic\omega t}Y_{\ell m}(\theta,\phi)\,
\frac{\psi_{\ell m}(r,\omega)}{r}.
\]
Spherical symmetry makes the radial equation independent of $m$, so we suppress this label. The factor $1/r$ removes the first derivative of $\psi_\ell$ when we use the tortoise coordinate $r_*$. The resulting equation is
\beq
\frac{\diff^2\psi_\ell}{\diff r_*^2}
+\big[\omega^2-V(r(r_*))\big]\psi_\ell=0,
\qquad r_*=r+r_s\log\!\left(\frac{r}{r_s}-1\right).
\label{RW-equation}
\eeq
Here $r(r_*)$ is the inverse tortoise map. The potentials have a simpler form in the radial coordinate $r$. For the scalar ($j=0$), the Maxwell field ($j=1$), and axial gravitational perturbations ($j=2$), the Regge-Wheeler potential is
\beq
V_j(r)=f(r)\left[\frac{L}{r^2}+\frac{(1-j^2)r_s}{r^3}\right],
\qquad L=\ell(\ell+1).
\label{RW-potential}
\eeq
For electromagnetic and gravitational waves, $\psi_\ell$ denotes the corresponding radial master variable obtained from the angular decomposition. Polar gravitational perturbations obey \eqref{RW-equation} with the Zerilli potential
\beq
V_Z(r)=f(r)\,
\frac{L(L-2)^2r^3+3(L-2)^2r_s r^2+9(L-2)r_s^2r+9r_s^3}
{r^3\big[(L-2)r+3r_s\big]^2}.
\label{Zerilli-potential}
\eeq

The exterior $r>r_s$ covers the full real $r_*$ axis. For a wave of positive frequency and unit incident amplitude, the boundary conditions are
\beq
\psi_\ell\sim
\begin{cases}
\mathcal T_\ell\,e^{-\ic\omega r_*}, & r_*\to-\infty \quad\text{(horizon)},\\[2pt]
e^{-\ic\omega r_*}+\mathcal R_\ell\,e^{+\ic\omega r_*},
 & r_*\to+\infty \quad\text{(infinity)}.
\end{cases}
\label{boundary-conditions}
\eeq
With our time dependence $e^{-\ic\omega t}$, the minus sign in the radial phase describes an ingoing wave. Thus $\mathcal T_\ell$ is the amplitude transmitted through the horizon and $\mathcal R_\ell$ is the amplitude reflected to infinity. A real shift $r_*\to r_*+d$ multiplies $\mathcal R_\ell$ by $e^{-2\ic\omega d}$. We therefore quote its phase using the origin fixed in \eqref{RW-equation}.

To use \eqref{Wronskians}, we set the ingoing amplitude at the horizon to one. The resulting solution $f_-=\psi_\ell/\mathcal T_\ell$ has the asymptotic form
\beq
f_-\sim A_{\rm in}\,e^{-\ic\omega r_*}+A_{\rm out}\,e^{+\ic\omega r_*},
\qquad \mathcal R_\ell=\frac{A_{\rm out}}{A_{\rm in}},
\qquad \mathcal T_\ell=\frac{1}{A_{\rm in}}.
\label{Jost-expansion-infinity}
\eeq

For real $\omega\ne0$, evaluating the conserved Wronskian $W[\psi_\ell^*,\psi_\ell]$ at the two ends gives $|\mathcal R_\ell|^2+|\mathcal T_\ell|^2=1$, or equivalently $|A_{\rm in}|^2=1+|A_{\rm out}|^2$. The two terms in the first identity are the reflected and transmitted fractions of the incident energy flux. The latter is the greybody factor that multiplies the Planck spectrum in the Hawking flux\footnote{{For recent work relating greybody factors to the ringdown spectrum and to quasinormal modes, see}~\cite{Oshita:2022pkc,Oshita:2023cjz,Okabayashi:2024qbz,Rosato:2024arw,Oshita:2024fzf,Konoplya:2024lir,Konoplya:2024vuj,Rosato:2025ulx,Rosato:2026moe,Rosato:2026apq,Konoplya:2026qql}.}.

At fixed $\ell$ we can write $f_-$ as $e^{-\ic\omega r_*}$ times the exponential of a series in $1/\omega$. Plugging this into the wave equation and then solving the resulting equation order by order gives the WKB expansion of the transmission phase (the basic technique used is from \cite{Caron-Huot:2022lff, Caron-Huot:2025hmk, Caron-Huot:2025she}). Note that no finite order in $1/\omega$ gives the reflected wave.

We will also use the time-domain version of the reflection amplitude,
\beq
\widetilde{\mathcal R}_\ell(t)=\int\frac{\diff\omega}{2\pi}\,e^{-\ic\omega t}\,\mathcal R_\ell(\omega),
\qquad
\mathcal R_\ell(\omega)=\int\diff t\,e^{\ic\omega t}\,\widetilde{\mathcal R}_\ell(t).
\label{time-domain-def}
\eeq

The kernel $\widetilde{\mathcal R}_\ell(t)$ gives the reflected waveform by convolution with the incident one. It is real because $\mathcal R_\ell(-\omega)=\mathcal R_\ell(\omega)^*$ for real $\omega$. With the convention of \cite{AfkhamiJeddi:2025}, a singularity at $t_*$ in the upper half-plane contributes the factor $e^{\ic\omega t_*}$ at large positive $\omega$. In particular, $t_*=\ic c$ gives $e^{-c\omega}$. For $\omega>0$, exposing the reflected wave via \eqref{general-waves} requires $\mathrm{Im}\,r_*<0$, which we reach by continuing the logarithm in \eqref{RW-equation} from the exterior through the lower half of the $r$ plane.

\subsection{Analytic continuation and the reflection amplitude}
\label{sec:images-shift}\label{sec:identity}\label{sec:half-turn}

As $r$ increases from the horizon to spatial infinity, $r_*$ runs from $-\infty$ to $+\infty$. The exterior thus occupies the entire real $r_*$ axis. To see where the interior lies in the complex $r_*$ plane, we invert \eqref{RW-equation} using the principal branch of the Lambert $W$ function,
\beq
\frac{r}{r_s}=1+W\!\lc e^{r_*/r_s-1}\rc .
\label{Lambert}
\eeq
In the exterior the argument of $W$ is positive. In the interior, $0<r<r_s$, it lies between $-1/e$ and $0$.

To pass from one region to the other, start just outside the horizon and follow a small semicircle below $r=r_s$ in the complex $r$ plane. After this half-turn, the logarithm in \eqref{RW-equation} has acquired an imaginary part $-\pi$. Continuing along the real interior gives
\beq
r_*=r+r_s\log\!\lc 1-\frac{r}{r_s}\rc-\ic\pi r_s,
\qquad 0<r<r_s .
\label{interior-segment}
\eeq
Since $\beta_H=4\pi r_s$ by \eqref{Schwarzschild-metric}, the imaginary part of $r_*$ is fixed at $-\beta_H/4$ throughout the interior. Its real part increases from $-\infty$ at the horizon to $0$ at the curvature singularity.

Now consider a full clockwise turn around the horizon. We return to the same exterior radius $r$, while the logarithm changes by $-2\pi\ic$. Thus $r_*$ shifts by $-2\pi\ic r_s=-\ic\beta_H/2$. The argument of $W$ in \eqref{Lambert} is unchanged under this shift or its inverse, so on the branch of $W$ reached from the exterior the potential is periodic,
\beq
V\Big(r_*+\frac{\ic\beta_H}{2}\Big)=V(r_*),
\qquad \frac{\ic\beta_H}{2}=2\pi\ic r_s .
\label{shift}
\eeq
We call the copy of the exterior on the line $\mathrm{Im}\,r_*=-\beta_H/2$ its first image. The two lines describe the same exterior radii on different branches of the logarithm \cite{Basha:2018pvt}. We have continued $r$ alone, keeping $t$ fixed. The construction uses only the analytic continuation of the exterior radial equation and applies equally to a black hole formed by collapse once its exterior has settled down.

At $r=0$ the argument of $W$ reaches the branch point $-1/e$. Solving \eqref{Lambert} for the corresponding values of $r_*$ gives
\beq
r_*=\pm\ic\pi r_s(2k+1),\qquad k=0,1,2,\ldots .
\eeq
A branch cut runs horizontally to the right from each of these points. The nearest such point below the real axis is
\beq
r_{*,s}=-\ic\pi r_s=-\frac{\ic\beta_H}{4}.
\label{complex-singularity-location}
\eeq

The strip in Figure~\ref{fig:strip} extends down to $\mathrm{Im}\,r_*=-\beta_H/2$. Its width is one full period of the potential, twice the distance from the real axis to $r_{*,s}$. This allows us to compare the wave in the original exterior with its image on the lower edge of the strip. Halfway down, at $\mathrm{Im}\,r_*=-\beta_H/4$, the real interior lies to the left of $r_{*,s}$ and the branch cut runs to its right. We can reach the first image by continuing through the interior, passing to the left of $r_{*,s}$ without crossing the cut.

\begin{figure}[tbp]
\centering
\begin{tikzpicture}[>=latex,x=1cm,y=1cm]
 \fill[gray!5] (-5.8,-4.2) rectangle (5.8,0);
 \draw[->] (-5.9,0) -- (6,0) node[right] {\small $\mathrm{Re}\,r_*$};
 \draw[dashed] (-5.8,-4.2) -- (5.8,-4.2);
 \node[above] at (0,0) {\small exterior, $\mathrm{Im}\,r_*=0$};
 \node[above] at (-5.05,.03) {\footnotesize horizon};
 \node[above] at (5.05,.03) {\footnotesize infinity};
 \node[below] at (0,-4.2) {\small first image, $\mathrm{Im}\,r_*=-\beta_H/2$};
 \draw[<->,gray] (-6.03,-.04)--(-6.03,-2.06) node[midway,left,black] {\footnotesize $\beta_H/4$};
 \draw[<->,gray] (-6.03,-2.14)--(-6.03,-4.16) node[midway,left,black] {\footnotesize $\beta_H/4$};
 \draw[very thick,mblue] (-5.8,-2.1)--(0,-2.1);
 \draw[very thick,mred] (0,-2.1)--(5.8,-2.1);
 \node[above,mblue!80!black] at (-3.35,-2.08) {\small real interior, $0<r<r_s$};
 \node[right,mred] at (5.82,-2.1) {\small cut};
 \fill (0,-2.1) circle (2.1pt);
 \node[below] at (0,-2.79) {\small $r_{*,s}=-\ic\beta_H/4$};
 \draw[->,thick] (4.6,-1.66)--(2.35,-1.66);
 \draw[->,thick] (2.35,-1.66)--(0,-1.66) arc (90:270:.44) -- (4.6,-2.54);
 \node at (3.45,-.91) {\small $A_{\rm in},\,A_{\rm out}$};
 \node at (3.6,-3.33) {\small $A_{\rm in},\,A_{\rm out}e^{-\beta_H\omega}$};
\end{tikzpicture}
\caption{One period of the Schwarzschild potential in the complex $r_*$ plane. The exterior and its first image are separated by $\beta_H/2$. Halfway between them, the blue segment is the real interior and the red line is the branch cut from $r=0$. Following the arrows around the end of the cut takes the wave from its upper side to its lower side. The incoming coefficient is the same on both sides. The difference of the outgoing coefficients, upper minus lower, is $\mathcal D(\omega)$.}
\label{fig:strip}
\end{figure}
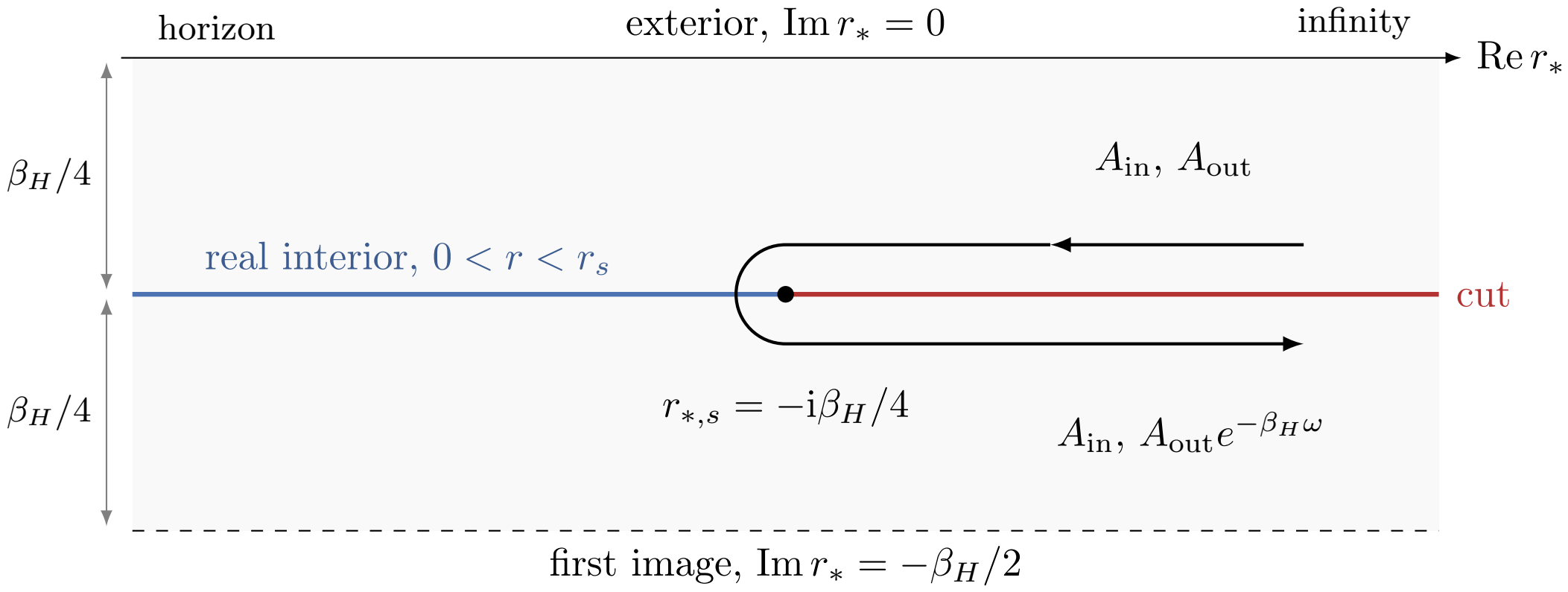

To compare the two edges of the strip we use the normalization at the horizon. By \eqref{shift}, the image $f_-(r_*+\ic\beta_H/2)$ solves the same equation as $f_-(r_*)$. At the horizon the shift multiplies the ingoing wave $e^{-\ic\omega r_*}$ by $e^{\beta_H\omega/2}$. Since the ingoing boundary condition fixes the solution up to this overall factor, we have
\beq
f_-\Big(r_*+\frac{\ic\beta_H}{2}\Big)=e^{\beta_H\omega/2}f_-(r_*),
\label{image}
\eeq
where both sides are reached by continuation from the horizon without crossing a cut.\footnote{A similar continuation around the horizon underlies the gravitational Schwinger-Keldysh (grSK) contour \cite{Glorioso:2018SK,Jana:2020SK,Chakrabarty:2019Langevin,Loganayagam:2025Loops,Loganayagam:2022teq,Martin:2024mdm,Ammon:2026zla}.}

Take $r_*$ on the lower edge of the strip. The point $r_*+\ic\beta_H/2$ is on the real axis, where we know the expansion \eqref{Jost-expansion-infinity}. Continuing from the horizon and using \eqref{image}, we find at large $\mathrm{Re}\,r_*$
\begin{align}
f_-(r_*)&=e^{-\beta_H\omega/2}f_-\Big(r_*+\frac{\ic\beta_H}{2}\Big) \notag\\
&\sim e^{-\beta_H\omega/2}
\Big[A_{\rm in}e^{\beta_H\omega/2}e^{-\ic\omega r_*}
+A_{\rm out}e^{-\beta_H\omega/2}e^{\ic\omega r_*}\Big]\notag\\
&= A_{\rm in}e^{-\ic\omega r_*}
   +A_{\rm out}e^{-\beta_H\omega}e^{\ic\omega r_*}.
\label{first-image-waves}
\end{align}
The factors cancel for the incoming wave and multiply for the outgoing wave. This is the origin of the thermal factor in \eqref{intro-images}.

Suppose the strip were free of singular points. We could then shift the contour at infinity as well as at the horizon. The Wronskians in \eqref{Wronskians} would give the same two coefficients on both edges. Comparing \eqref{first-image-waves} with \eqref{Jost-expansion-infinity} would require $A_{\rm out}=e^{-\beta_H\omega}A_{\rm out}$. For real $\omega>0$ this would imply $A_{\rm out}=0$. There would be no reflection.

For Schwarzschild, the point $r_{*,s}$ lies between the two paths. It is the only singular point in the strip on the sheet reached from the exterior. The pole of the Zerilli potential at negative $r$, for instance, lies on a different branch of $W$ in \eqref{Lambert}. We can move the upper and lower edges of the strip towards each other until they meet the two sides of the cut in Figure~\ref{fig:strip}. The coefficients remain fixed during each deformation. Above the cut they are those of \eqref{Jost-expansion-infinity}, and below it they are those of \eqref{first-image-waves}.

Starting just above the cut, continue $f_-$ counterclockwise around its tip and return just below it. This continuation is the monodromy of the solution. We need only the change in one coefficient. Taking the outgoing coefficient before the turn minus its value afterwards, we obtain
\beq
\mathcal D(\omega)=A_{\rm out}(\omega)\big(1-e^{-\beta_H\omega}\big).
\label{disc}
\eeq
Dividing $A_{\rm out}$ by the incident amplitude gives the exact relation
\beq
\mathcal R_\ell(\omega)=
\frac{\mathcal D(\omega)}{A_{\rm in}(\omega)\big(1-e^{-\beta_H\omega}\big)} .
\label{image-formula}
\eeq
A contour around the same strip was used at first order in the potential in \cite{Itzhaki:2018,Basha:2018pvt} (see also \cite{Giveon:2015cma}). A related use of periodicity appears in the exact treatment of R-current correlators in \cite[App.~E]{AfkhamiJeddi:2025}.

We define $\mathcal D (\omega)$ at infinity because the two sides of the cut need not have the same potential. Near $r=0$ the difference $r_*-r_{*,s}$ is proportional to $r^2$. One turn interchanges the two local branches of the inverse map. The difference of the continued waves need not itself solve the radial equation. At infinity the potential vanishes on both sides, and for real $\omega$ the difference tends to $\mathcal D(\omega)\,e^{\ic\omega r_*}$.

The derivation uses the periodicity \eqref{shift} on the sheet reached from the exterior and the normalization \eqref{image} fixed by the ingoing condition at the horizon. We can attribute the entire jump to $r_{*,s}$ because there are no other singular points in the strip on this sheet. A single horizon alone does not guarantee these properties. Neither \eqref{disc} nor \eqref{image-formula} requires a high-frequency approximation.

The phase accumulated along a radial null ray is another way of expressing the
relative phase acquired by the incoming and outgoing
radial waves and it also explains why a single reflection and a further winding give different exponential factors. Along such a ray, $\diff t/\diff r=\pm1/f$. Continuing this relation from an exterior radius $r_0$ to $r=0$ below the pole at $r=r_s$, and back with the opposite sign of $\diff t/\diff r$, gives the phase difference between the two waves in terms of a complex delay,
\beq
\Delta t(r_0)=2\int_0^{r_0}\frac{\diff r}{f(r)}=2\big[r_*(r_0)-r_{*,s}\big]=2r_*(r_0)+\frac{\ic\beta_H}{2},
\label{bounce-time-r0}
\eeq
where the integral runs below the pole at $r=r_s$. Each of the two radial phases contributes $\ic\beta_H/4$ to the delay. The residue of $1/f$ at $r_s$ is $r_s$, and a half turn around it gives $\ic\pi r_s$. This is the mechanism that produces the imaginary part of the bounce time in AdS \cite{AfkhamiJeddi:2025}. For the reflection amplitude the asymptotic phase is removed by the plane-wave normalization, which leaves $\Delta t=-2r_{*,s}=\ic\beta_H/2$ in the convention of \eqref{time-domain-def}. In particular, a single reflection gives the factor $e^{\ic\omega\Delta t}=e^{-\beta_H\omega/2}$.

The next image of $r=0$ lies a further $\beta_H/2$ down the imaginary axis. The round trip adds $\ic\beta_H$ to $\Delta t$, hence the factor $e^{-\beta_H\omega}$ in \eqref{disc}. Expanding \eqref{image-formula} for positive $\omega$ gives
\[
 A_{\rm out}=\mathcal D(\omega)\sum_{k\geq0}e^{-k\beta_H\omega}.
\]
The point $r_{*,s}-\ic k\beta_H/2$ in Figure~\ref{fig:images}(a) thus gives a radial delay $\ic(2k+1)\beta_H/2$. At first Born order these delays give the singularities in Figure~\ref{fig:images}(b). For the full reflection amplitude the series for $A_{\rm out}$ alone does not establish the more distant singularities, since both $\mathcal D (\omega)$ and $A_{\rm in}$ depend on frequency.

\begin{figure}[tbp]
\centering
\resizebox{0.92\textwidth}{!}{%
\begin{tikzpicture}[>=latex]
\begin{scope}[shift={(0,1.45)}, scale=1.02]
 \fill[gray!8] (-1.3,-3.10) rectangle (3.3,0.28);
 \draw[->] (-1.45,0) -- (3.65,0) node[right] {\footnotesize ${\rm Re}\,r_*$};
 \node[above] at (1.0,0.03) {\footnotesize exterior, ${\rm Im}\,r_*=0$};
 \draw[dashed] (-1.3,-1.5) -- (3.3,-1.5);
 \node[below] at (1.0,-1.52) {\footnotesize first image, ${\rm Im}\,r_*=-\beta_H/2$};
 \draw[dashed] (-1.3,-3.0) -- (3.3,-3.0);
 \node[below] at (1.0,-3.02) {\footnotesize second image, ${\rm Im}\,r_*=-\beta_H$};
 \draw[mred, very thick] (0.6,-0.75) -- (3.3,-0.75);
 \draw[mred, very thick] (0.6,-2.25) -- (3.3,-2.25);
 \fill (0.6,-0.75) circle (1.9pt); \fill (0.6,-2.25) circle (1.9pt);
 \draw[thick, mblue] (-1.3,-0.75) -- (0.6,-0.75);
 \draw[thick, mblue] (-1.3,-2.25) -- (0.6,-2.25);
 \node[left] at (-1.3,-0.75) {\footnotesize interior};
 \draw[->, thick] (3.2,-0.59) -- (1.9,-0.59);
 \draw[->, thick] (1.9,-0.59) -- (0.6,-0.59) arc (90:270:0.16) -- (3.2,-0.91);
 \draw[->, gray, thick] (3.2,-2.09) -- (1.9,-2.09);
 \draw[->, gray, thick] (1.9,-2.09) -- (0.6,-2.09) arc (90:270:0.16) -- (3.2,-2.41);
 \node[right] at (3.32,-0.75) {\footnotesize $\mathcal D(\omega)$};
 \node[right] at (3.32,-2.25) {\footnotesize $\mathcal D\,e^{-\beta_H\omega}$};
 \node at (1.0,-3.75) {\small (a)};
\end{scope}
\begin{scope}[shift={(8.2,0)}, scale=1.02]
 \draw[->] (-1.85,0) -- (1.95,0) node[right] {\footnotesize ${\rm Re}\,t$};
 \draw[->] (0,-1.90) -- (0,2.05) node[above] {\footnotesize ${\rm Im}\,t$};
 \foreach \y in {0.52,1.56,-0.52,-1.56} { \draw[mred, very thick] (-1.75,\y) -- (0,\y); \fill (0,\y) circle (1.9pt); }
 \node[right] at (0.18,0.52) {\footnotesize $\ic\beta_H/2$};
 \node[right] at (0.18,1.56) {\footnotesize $3\ic\beta_H/2$};
 \node[right] at (0.18,-0.52) {\footnotesize $-\ic\beta_H/2$};
 \node[right] at (0.18,-1.56) {\footnotesize $-3\ic\beta_H/2$};
 \draw[->, thick, gray] (-1.70,0.09) -- (1.65,0.09);
 \node[below, text=gray!75!black] at (-1.05,-0.01) {\scriptsize Fourier contour};
 \draw[->, thick] (-1.70,0.38) -- (-0.75,0.38);
 \draw[thick] (-0.75,0.38) -- (0,0.38) arc (-90:90:0.14) -- (-1.70,0.66);
 \draw[->, thick] (-0.45,0.66) -- (-1.10,0.66);
 \node at (-0.90,0.88) {\footnotesize $\omega>0$};
 \node at (0,-2.30) {\small (b)};
\end{scope}
\end{tikzpicture}}
\caption{Schwarzschild images and the response at infinity. (a) The images of $r=0$ lie halfway between successive copies of the exterior. The blue lines trace the continued interior and the red lines mark the cuts. The outgoing coefficient changes by $\mathcal D (\omega)$ around the first cut and by $\mathcal D\,e^{-k\beta_H\omega}$ around the $k$th image, with $k=0$ for the first. (b) In the first Born approximation the upper cuts follow from (a) by $t=-2r_*$ (Appendix~\ref{app:born}). Their endpoints at $t=\ic(2k+1)\beta_H/2$ give successive exponentials for $\omega>0$. The lower cuts follow by complex conjugation. For the full equation we determine only the nearest singularities at $t=\pm\ic\beta_H/2$.}
\label{fig:images}
\end{figure}
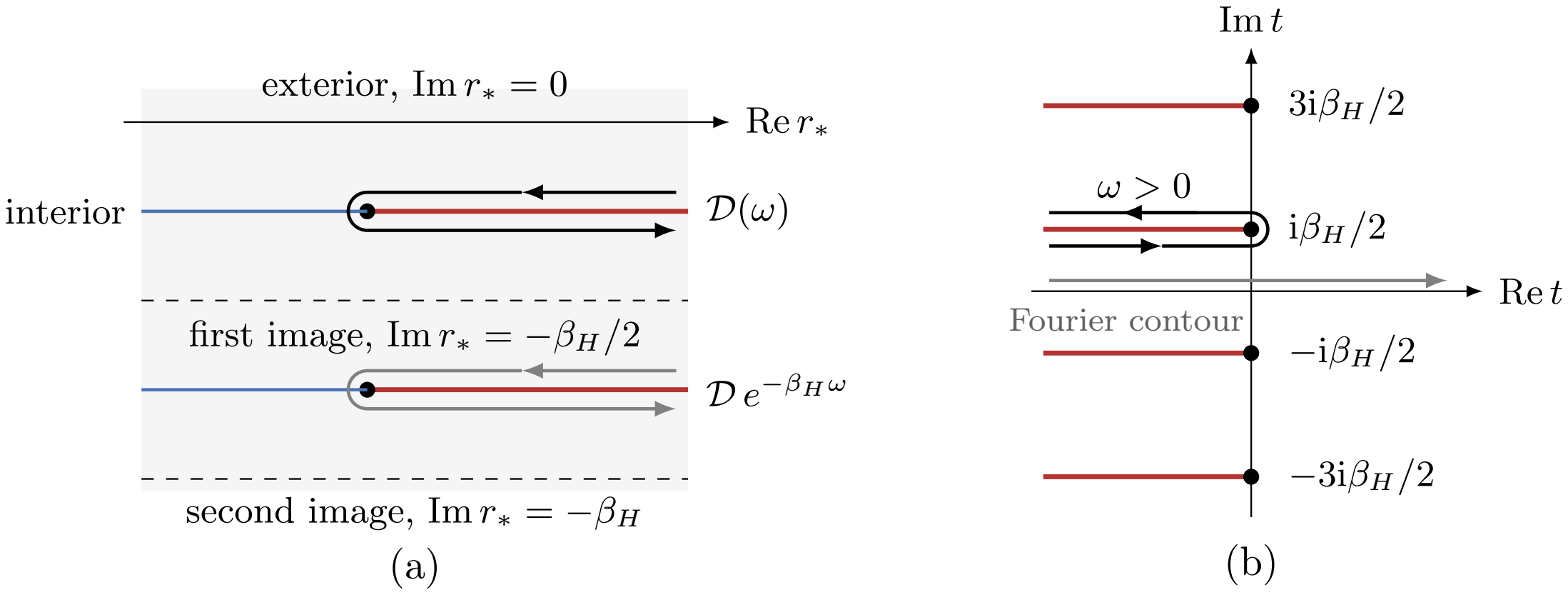

To obtain the physical reflection amplitude, we must divide $A_{\rm out}$
by the incident amplitude $A_{\rm in}$. Flux conservation gives
$|A_{\rm in}|^2=1+|A_{\rm out}|^2$. Since the reflected wave is
exponentially small, this division changes the modulus only at relative
order $|A_{\rm out}|^2$, which is of order $e^{-\beta_H\omega}$ for a
nonzero $C_0$ and smaller for photons. The
geometric series for $A_{\rm out}$ therefore does not carry over
directly to the physical reflection amplitude, as the example in
\S\ref{sec:images} illustrates.

The phase of $A_{\rm in}$, however, starts receiving corrections already at order $1/\omega$. Using the WKB expansion of \S\ref{sec:setup} {up to} this subleading order, we find
\beq
A_{\rm in}=\exp\ls\frac{\ic}{2\omega}
\int_{-\infty}^{\infty}V\,\diff r_*+O\big(\omega^{-3}\big)\rs,
\qquad
\int_{-\infty}^{\infty}V_j\,\diff r_*=
\frac{1}{r_s}\ls L+\frac{1-j^2}{2}\rs,
\label{Ain-phase}
\eeq
up to exponentially small corrections to the modulus. The Zerilli
potential has the same integral as $V_2$, $(L-\tfrac32)/r_s$, consistent
with the identical transmission amplitudes of the two gravitational
perturbations. Thus $\mathcal D(\omega)$ and $\mathcal R_\ell$ have the same
modulus to all orders in the inverse-frequency expansion. To determine
the complex reflection amplitude through order $1/\omega$, we must
also account for the phase accumulated in the exterior.

\subsection{The interior problem}
\label{sec:local}

We first compute the reflected wave by matching across the singular point and then relate it to $\mathcal D(\omega)$. We deform the exterior contour down to the line $\mathrm{Im}\,r_*=-\beta_H/4$, approaching the cut from above. Along this line the two terms in \eqref{Jost-expansion-infinity} are of comparable exponential order. Away from $r_{*,s}$ the WKB waves carry their phases, while near $r_{*,s}$ we must solve the wave equation locally. We derive that equation and then follow its solutions from the horizon side to the side connected to infinity.

\subsubsection{The radial equation near the singularity}
\label{sec:schw-local}

Near $r=0$ we use the local coordinate $z=r_*-r_{*,s}$, so that
the singularity lies at $z=0$. Subtracting
\eqref{complex-singularity-location} from \eqref{interior-segment}
and expanding the logarithm, we find
\beq
z=r+r_s\log\!\lc 1-\frac{r}{r_s}\rc
=-\frac{r^2}{2r_s}-\frac{r^3}{3r_s^2}-\frac{r^4}{4r_s^3}
+O\lc\frac{r^5}{r_s^4}\rc .
\label{z-expansion}
\eeq
The linear terms cancel, so $r^2\simeq-2r_s z$. For the scalar
field, the most singular term in \eqref{RW-potential} therefore gives
\[
V_0\simeq-\frac{r_s^2}{r^4}\simeq-\frac{1}{4z^2}.
\]
More generally, the potentials \eqref{RW-potential} and
\eqref{Zerilli-potential} have the form
\beq
V=\frac{\nu^2-\frac14}{z^2}
+O\!\left(\frac{1}{\sqrt{r_s}\,|z|^{3/2}}\right),
\label{V-leading}
\eeq
where $\nu=j/2$ for the Regge-Wheeler equation and $\nu=0$ for
the Zerilli equation. For the Maxwell field, $\nu=1/2$ and the
inverse-square term vanishes.

When present, the inverse-square term becomes comparable to
$\omega^2$ at $|z|\sim 1/\omega$. To resolve this region we set
$y=\omega z$. Since $\del_{r_*}=\omega\del_y$, dividing
\eqref{RW-equation} by $\omega^2$ and taking $\omega r_s\to\infty$
at fixed $y$ and $\ell$ gives
\beq
\ls\del_y^2+1-\frac{\nu^2-\frac14}{y^2}\rs\psi=0.
\label{scaling-equation}
\eeq

The function $\psi/\sqrt y$ obeys Bessel's equation. Its solutions are given by the following Hankel functions
\beq
u(y)=\sqrt y\,H^{(1)}_\nu(y),
\qquad
v(y)=\sqrt y\,H^{(2)}_\nu(y),
\qquad
W[u,v]=-\frac{4\ic}{\pi},
\label{uv-def}
\eeq
where $W[u,v]$ is the Wronskian with respect to $y$.
\begin{figure}[htbp]
\centering
\begingroup
\fontencoding{OT1}\selectfont
\begin{tikzpicture}[x=1cm,y=1cm,>=latex]
 \begin{scope}
 \node[font=\small\bfseries] at (0,1.65) {Schwarzschild, local matching};
 \node[font=\footnotesize] at (0,1.13) {Clockwise half-turn};
 \draw[thick,mblue] (-3.32,0)--(0,0);
 \draw[thick,mred] (0,0)--(3.32,0);
 \draw[->,thick] (-3.28,.07)--(-1.42,.07);
 \draw[->,thick] (-1.42,.07)--(-.73,.07) arc (180:75:.73);
 \draw[->,thick] (0.189,.775) arc (75:0:.73)--(2.99,.07);
 \fill (0,0) circle (1.9pt);
 \node[above,align=center,font=\footnotesize] at (-2.14,.16) {Interior ray};
 \node[above,align=center,font=\footnotesize] at (2.14,.16) {Exterior ray};
 \node[below,align=center,font=\footnotesize] at (-2.14,-.12) {$\arg y=\pi$\\from the horizon};
 \node[below,align=center,font=\footnotesize] at (2.14,-.12) {$\arg y=0$\\towards infinity};
 \node[below,font=\footnotesize] at (0,-.12) {$y=0$};
 \end{scope}
 \draw[gray!35] (3.71,-1.03)--(3.71,1.86);
 \begin{scope}[shift={(7.55,0)}]
 \node[font=\small\bfseries] at (0,1.65) {Schwarzschild, monodromy};
 \node[font=\footnotesize] at (0,1.13) {Counterclockwise full turn};
 \draw[thick,mblue] (-3.32,0)--(0,0);
 \draw[thick,mred] (0,0)--(3.32,0);
 \fill (0,0) circle (1.9pt);
 \draw[->,thick] (3.05,.17)--(.82,.17);
 \draw[->,thick] (.82,.17) .. controls (.34,.22) and (.31,.72) .. (0,.72) arc (90:175:.72);
 \draw[->,thick] (-.717,.063) arc (175:270:.72) .. controls (.31,-.72) and (.34,-.22) .. (.82,-.17) -- (3.05,-.17);
 \node[above,font=\footnotesize] at (2,.23) {Start above the cut};
 \node[below,font=\footnotesize] at (2,-.23) {End below the cut};
 \node[below,font=\footnotesize] at (-2,-.12) {$\arg y=\pi$};
 \node[above,font=\footnotesize] at (-2,.12) {Interior ray};
 \end{scope}
\end{tikzpicture}
\endgroup
\caption{The two continuations in the Schwarzschild $y$ plane, with $y=\omega(r_*-r_{*,s})$. Left, the clockwise half-turn takes the ingoing solution from the interior ray to the exterior ray and determines the leading reflection amplitude. Right, the counterclockwise full turn compares the outgoing coefficients just above and just below the cut in Figure~\ref{fig:strip}, giving the jump in \eqref{disc}.}
\label{fig:paths-main}
\end{figure}
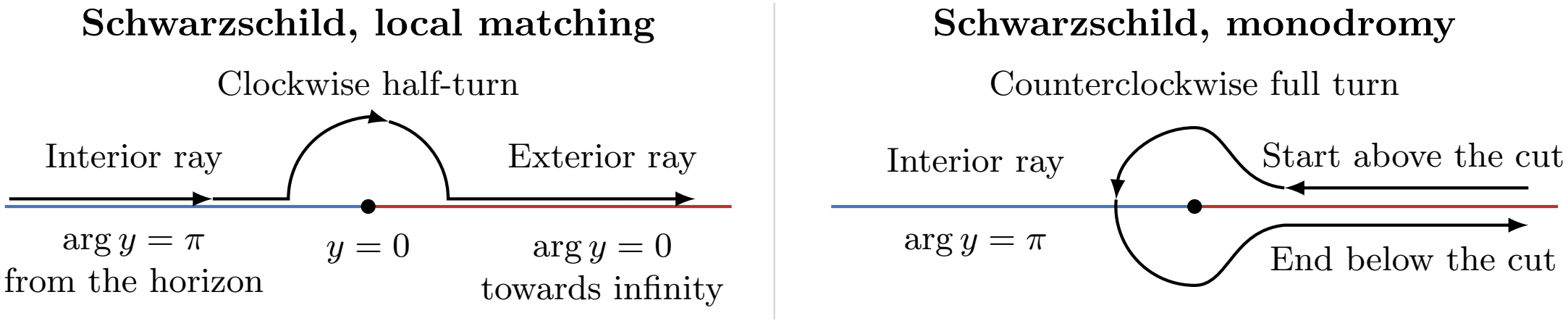

\subsubsection{From the interior ray to the exterior ray}
\label{sec:interior-exterior}
In the $y$ plane the singular point lies at the origin. In Figure~\ref{fig:paths-main}, the negative real axis is the \emph{interior ray}. It represents $0<r<r_s$ and runs from the horizon towards $r=0$. The positive real axis just above the cut is the \emph{exterior ray}. It follows a complex curve in $r$ that leaves the origin in the direction $-\ic$ and approaches $r\to\infty-\ic\pi r_s$. We call it the exterior ray because it connects to the asymptotic waves at infinity.

On the exterior ray, for $y$ large and positive,
\beq
u(y)\simeq\sqrt{\frac2\pi}\,e^{-\ic\lc\frac{\pi\nu}{2}+\frac\pi4\rc}e^{+\ic y},
\qquad
v(y)\simeq\sqrt{\frac2\pi}\,e^{+\ic\lc\frac{\pi\nu}{2}+\frac\pi4\rc}e^{-\ic y}.
\label{Hankel-asymptotics}
\eeq

The phases $e^{\pm\ic y}=e^{\pm\ic\omega(r_*-r_{*,s})}$ identify $u$ as outgoing and $v$ as incoming. Following the wave from the interior ray to the exterior ray takes $\arg y$ from $\pi$ to $0$ through the upper half-plane. This is a clockwise half-turn.

We impose the ingoing condition at the horizon (on the interior ray). To see which combination on the exterior ray satisfies it, continue the two waves \emph{back} through the same semicircle, from $\arg y=0$ to $\arg y=\pi$. For $y>0$, the Hankel identities \cite[eqs.~10.11.3--10.11.4]{DLMF} give
\[
\begin{aligned}
u(e^{\ic\pi}y)&=-\ic e^{-\ic\pi\nu}v(y),\\
v(e^{\ic\pi}y)&=\ic e^{\ic\pi\nu}u(y)+2\ic\cos(\pi\nu)v(y).
\end{aligned}
\]
At the point $e^{\ic\pi}y=-y$ the incoming wave has phase $e^{+\ic y}$. We must therefore cancel the terms proportional to $v(y)$. The required combination on the exterior ray is
\beq
\phi_0=v+2\cos(\pi\nu)\,e^{\ic\pi\nu}\,u .
\label{phi0}
\eeq

Continuing this combination gives
\beq
\phi_0\big(e^{\ic\pi}y\big)=\ic\,e^{\ic\pi\nu}\sqrt y\,H^{(1)}_\nu(y)\propto e^{\ic y}\qquad(y\to+\infty),
\eeq
which has the incoming phase on the interior ray. On the exterior ray, the ratio of the outgoing to the incoming plane wave follows from \eqref{phi0} and \eqref{Hankel-asymptotics},
\beq
\mathcal R^{\rm loc}=2\cos(\pi\nu)\,e^{\ic\pi\nu}\cdot e^{-2\ic\lc\frac{\pi\nu}{2}+\frac\pi4\rc}=-2\ic\cos(\pi\nu),
\label{R-loc}
\eeq
where $\mathcal R^{\rm loc}$ is the local reflection coefficient in the variable $y$. To relate $\mathcal R^{\rm loc}$ to the reflection amplitude
at infinity, we restore the time dependence and express the
two waves in terms of $r_*$. Using
$y=\omega(r_*-r_{*,s})$ in \eqref{Hankel-asymptotics},
we find on the exterior ray
\[
\begin{aligned}
e^{-\ic\omega t}u(y)
&\simeq \sqrt{\frac2\pi}\,
e^{-\ic\lc\frac{\pi\nu}{2}+\frac\pi4\rc}
e^{-\ic\omega r_{*,s}}\,
e^{-\ic\omega(t-r_*)},\\
e^{-\ic\omega t}v(y)
&\simeq \sqrt{\frac2\pi}\,
e^{+\ic\lc\frac{\pi\nu}{2}+\frac\pi4\rc}
e^{+\ic\omega r_{*,s}}\,
e^{-\ic\omega(t+r_*)}.
\end{aligned}
\]
The reflection amplitude is the ratio of the coefficients
of $e^{-\ic\omega(t-r_*)}$ and $e^{-\ic\omega(t+r_*)}$
in \eqref{phi0}. Since $r_{*,s}=-\ic\beta_H/4$,
the outgoing coefficient acquires a factor
$e^{-\beta_H\omega/4}$ and the incoming one a factor
$e^{+\beta_H\omega/4}$. Taking their ratio gives
\beq
e^{\beta_H\omega/2}\mathcal R_\ell(\omega)
=C_0+O\big((\omega r_s)^{-1/2}\big),
\qquad C_0=\mathcal R^{\rm loc}=-2\ic\cos(\pi\nu).
\label{leading-result}
\eeq
The factor $e^{-2\ic\omega r_{*,s}}$ can equivalently
be absorbed into the phase of the reflected wave,
\[
e^{-2\ic\omega r_{*,s}}e^{-\ic\omega(t-r_*)}
=e^{-\ic\omega(t-r_*-\Delta t)},
\qquad
\Delta t=-2r_{*,s}=\frac{\ic\beta_H}{2}.
\]
This is the complex time delay discussed in
\S\ref{sec:images-shift}. It follows directly from
the radial matching, with $t$ held fixed throughout
the analytic continuation.

For the scalar $C_0=-2\ic$. For Maxwell $C_0=0$, so the first nonzero contribution comes from the next term, given in \eqref{result-Maxwell}.

The axial and polar gravitational equations give $C_0=+2\ic$ and $-2\ic$, respectively. The Chandrasekhar relation \eqref{Chandrasekhar-relation} implies that the moduli of the two gravitational amplitudes agree at every real frequency, which agrees with our finding. The relative sign at high frequency leads to helicity reversal, as we explain in \S\ref{sec:kerr-spin}.

\subsubsection{The full turn and the jump}
The half-turn suffices to obtain \eqref{R-loc}. To relate it to the jump in \eqref{disc}, we now start on the exterior ray just above the cut and follow the path in the right panel of Figure~\ref{fig:paths-main}. We return just below the cut after one counterclockwise turn. This is a loop around the image of $r=0$ in the $r_*$ plane. Applying the half-turn identities twice gives the continuation of the Hankel functions
\begin{align}
H^{(1)}_\nu\big(e^{2\pi\ic}y\big)&=-H^{(1)}_\nu(y)-2\cos(\pi\nu)\,e^{-\ic\pi\nu}H^{(2)}_\nu(y),\\
H^{(2)}_\nu\big(e^{2\pi\ic}y\big)&=2\cos(\pi\nu)\,e^{\ic\pi\nu}H^{(1)}_\nu(y)+\big(4\cos^2\pi\nu-1\big)H^{(2)}_\nu(y),
\end{align}
while $\sqrt y$ changes sign. The monodromy matrix acting on the two basis functions of the leading local equation is
\beq
\begin{pmatrix}u\\ v\end{pmatrix}\longrightarrow\mathcal M_\nu\begin{pmatrix}u\\ v\end{pmatrix},
\qquad
\mathcal M_\nu=\begin{pmatrix}1 & 2\cos\pi\nu\,e^{-\ic\pi\nu}\\ -2\cos\pi\nu\,e^{\ic\pi\nu} & 1-4\cos^2\pi\nu\end{pmatrix},
\qquad
\det\mathcal M_\nu=1 .
\label{monodromy-matrix}
\eeq

The conserved Wronskian fixes the determinant to one. Applying this to the combination in \eqref{phi0} gives
\beq
\phi_0(e^{2\pi\ic}y)=v(y),\qquad
\phi_0(y)-\phi_0(e^{2\pi\ic}y)=2\cos(\pi\nu)e^{\ic\pi\nu}u(y).
\label{monodromy-identity}
\eeq
The incoming coefficient is unchanged. The difference is a single outgoing wave, whose coefficient we read off using \eqref{Hankel-asymptotics}. Restoring the propagation phases as in \eqref{leading-result} gives
\[
 e^{\beta_H\omega/2}\mathcal D(\omega)=-2\ic\cos(\pi\nu)+O\big((\omega r_s)^{-1/2}\big).
\]
The matrix $\mathcal M_\nu$ describes the continuation of the local basis. The jump $\mathcal D(\omega)$ refers to the outgoing coefficient at infinity for the solution normalized at the horizon. In particular, $|\mathcal R^{\rm loc}|^2=-(\mathcal M_\nu)_{12}(\mathcal M_\nu)_{21}$. For $C_0\ne0$ the reflected flux fraction at infinity is $|\mathcal R_\ell|^2\simeq |C_0|^2 e^{-\beta_H\omega}$ by \eqref{leading-result}.

The full turn works at leading order because \eqref{scaling-equation} is unchanged by $y\to e^{2\pi\ic}y$. The subleading potential contains odd powers of $r\propto(-y)^{1/2}$ that change sign under this continuation. We therefore compute corrections along the half-turn that connects the two rays.

\subsubsection{The first two corrections}
\label{sec:corrections}

To go beyond the leading result, we need the next terms in the
potential near $z=0$. Since $r^2\simeq-2r_s z$, the expansion is
in half-integer powers of $z$. We write it in terms of the
dimensionless variable
\[
\rho=\sqrt{-\frac{2z}{r_s}},\qquad \rho>0\quad\text{for }0<r<r_s .
\]
Inverting the exact logarithmic relation in \eqref{z-expansion} gives
\beq
\frac r{r_s}=\rho-\frac{\rho^2}{3}+\frac{\rho^3}{36}+\frac{\rho^4}{270}+\frac{\rho^5}{4320}+O(\rho^6).
\label{inverse-r-series}
\eeq
Substituting this series into \eqref{RW-potential} and
\eqref{Zerilli-potential}, we obtain
\begin{align}
r_s^2V_j&=-\frac{1-j^2}{\rho^4}-\frac{L+\frac{1-j^2}{3}}{\rho^3}
+\lc\frac{L}{12}+\frac{23(1-j^2)}{540}\rc\frac1\rho+O(\rho^0),
\label{potential-q-expansion}\\
r_s^2V_Z&=-\frac{1}{\rho^4}-\frac{L-1}{3\rho^3}
-\frac{40L^3-120L^2-15L+167}{540\,\rho}+O(\rho^0).
\label{Zerilli-q-expansion}
\end{align}
Since $\rho^{-4}=r_s^2/(4z^2)$, the first terms reproduce
\eqref{V-leading}. The next terms in $V/\omega^2$ are of order
$(\omega r_s)^{-1/2}$ at fixed $y$. Using $\rho^2=-2y/(\omega r_s)$
we find
\[
\frac{1}{\omega^2 r_s^2\rho^3}
=\frac{(-y)^{-3/2}}{2^{3/2}\sqrt{\omega r_s}}.
\]
In both potentials the coefficient of $\rho^{-2}$, or equivalently of $1/z$, vanishes. At fixed $y$ there is therefore no term of order $(\omega r_s)^{-1}$ in $V/\omega^2$. Retaining the $\rho^{-3}$ term gives
\beq
\ls\del_y^2+1-\frac{\nu^2-\frac14}{y^2}\rs\psi=-\epsilon\,(-y)^{-3/2}\psi+O\big((\omega r_s)^{-3/2}\big),
\qquad
\epsilon=\frac{c_3}{2^{3/2}\sqrt{\omega r_s}},
\label{perturbed-scaling-equation}
\eeq
where
\beq
\nu=\frac j2,\quad c_3=L+\frac{1-j^2}{3}\quad\text{(Regge-Wheeler)},
\qquad
\nu=0,\quad c_3=\frac{L-1}{3}\quad\text{(Zerilli)}.
\label{nu-and-c3}
\eeq
We work at fixed $\ell$, so that $\epsilon$ is small at high frequency.

For Maxwell, $1-j^2=0$ in \eqref{RW-potential}, leaving only the centrifugal term. Near $r=0$ this is proportional to $r^{-3}$. The leading local solutions are plane waves, as in the reflectionless examples of \cite{BerryHowls:1990}, and the first reflection comes from the perturbation proportional to $\epsilon$.

Factoring out the exponential in \eqref{leading-result}, we write
\beq
e^{\beta_H\omega/2}\mathcal R_\ell(\omega)=C_0+\frac{C_1}{(\omega r_s)^{1/2}}+\frac{C_2}{\omega r_s}+\dots,
\label{transseries}
\eeq
The term linear in $\epsilon$ gives $C_1$. Iterating the same perturbation once gives a term proportional to $\epsilon^2$ and hence a contribution to $C_2$, even though the potential has no $1/z$ term. When $C_0\ne0$, the finite part of the WKB phase between the matching region and infinity also contributes to $C_2$. For Maxwell, this phase first contributes to $C_3$. We derive these coefficients in Appendix~\ref{app:corrections} and summarize our results in Table \ref{tab:schw-coefficients} given below.
\begin{table}[h]
\centering
\small
\setlength{\tabcolsep}{4pt}
\renewcommand{\arraystretch}{1.25}
\begin{tabular}{|>{\centering\arraybackslash}m{.275\linewidth}%
                |>{\centering\arraybackslash}m{.094\linewidth}%
                |>{\centering\arraybackslash}m{.217\linewidth}%
                |>{\centering\arraybackslash}m{.330\linewidth}|}
\hline
Channel & $C_0$ & $C_1$ & $C_2$\\
\hline
Scalar & $-2\ic$
& $-2\ic\gamma\big(L+\tfrac13\big)$
& \rule[-11pt]{0pt}{28.5pt}$\displaystyle -\frac{|C_1|^2}{6}-\frac{12L+5}{18}$\\
Maxwell & $0$
& $-\sqrt{\pi}\,e^{\ic\pi/4}L$
& \rule[-11pt]{0pt}{28.5pt}$\displaystyle -\frac{\pi L^2}{2}$\\
Regge-Wheeler ($j=2$) & $+2\ic$
& $\displaystyle +\frac{2\ic\gamma}{3}(L-1)$
& \rule[-11pt]{0pt}{28.5pt}$\displaystyle +\frac{|C_1|^2}{6}-\frac{4L^2-20L+19}{18}$\\
Zerilli & $-2\ic$
& $\displaystyle -\frac{2\ic\gamma}{3}(L-1)$
& \rule[-11pt]{0pt}{28.5pt}$\displaystyle -\frac{|C_1|^2}{6}-\frac{8L^2-4L-19}{18}$\\
\hline
\end{tabular}
\caption{Coefficients in \eqref{transseries} at fixed $\ell$, with $L=\ell(\ell+1)$.
In the expression for $C_2$, $|C_1|^2$ refers to the same row. Here $
\gamma=\frac{I_0}{2^{5/2}}
=\frac{e^{-\ic\pi/4}\,\Gamma(\frac14)^4}{16\pi^{3/2}}
\simeq 1.371401\,(1-\ic).$}
\label{tab:schw-coefficients}
\end{table}

For scalar and gravitational waves $C_1$ and $C_2$ give the first
two corrections to the leading amplitude. For Maxwell, $C_1$ itself
sets the leading amplitude which is given by
\beq
\mathcal R_\ell
=-\sqrt{\pi}\,e^{\ic\pi/4}\frac{L}{\sqrt{\omega r_s}}\,
e^{-\beta_H\omega/2}
\ls 1+\frac{\sqrt{\pi}}{2}e^{-\ic\pi/4}
\frac{L}{\sqrt{\omega r_s}}+O\Big(\frac{1}{\omega r_s}\Big)\rs .
\label{result-Maxwell}
\eeq
The real part of the correction in brackets gives the fractional
increase in $|\mathcal R_\ell|$, namely
$\sqrt{\pi/8}\,L/\sqrt{\omega r_s}$ to this order.

One consequence of the phases in the table is that $C_2$ drops out
of the reflected flux at this order. Indeed, $C_0$ is purely
imaginary and $C_2$ is real, so $\mathrm{Re}(C_0^* C_2)=0$ and
\[
e^{\beta_H\omega}|\mathcal R_\ell|^2
=|C_0|^2+\frac{2\,{\rm Re}(C_0^*C_1)}{\sqrt{\omega r_s}}
+\frac{|C_1|^2}{\omega r_s}
+O\big((\omega r_s)^{-3/2}\big).
\]
For Maxwell the term $|C_1|^2/(\omega r_s)$ gives the leading
contribution to the scaled flux.

At fixed $\ell$ the turning points near $r_{*,s}$ lie within $|z|\lesssim1/\omega$. Matching through this region determines the power corrections to a single reflection. {The next image} $r_{*,s}+\ic\beta_H/2$ has a Stokes line along $\mathrm{Re}\,r_*=0$ that meets our contour at $r_{*,s}$. A contribution to $\mathcal D (\omega)$ of relative order $e^{-\beta_H\omega}$ would enter $A_{\rm out}$ at the same order as the first winding in \eqref{image-formula}. A finite number of power corrections cannot separate the two. The P\"oschl-Teller barrier in \S\ref{sec:images} gives an example in which the full sum is known.

\subsubsection{Comparison with the Born approximation}
\label{sec:born-comparison}

At first order in the potential, the exact relation \eqref{disc} reduces to the Born contour argument of \cite{Itzhaki:2018,Basha:2018pvt} mentioned in \S\ref{sec:images-shift}. In the first Born approximation we keep the same potential and replace the wave $f_-$ inside the integral of Appendix~\ref{app:born} by $e^{-\ic\omega r_*}$. The outgoing coefficient is then the Fourier transform of $V$ at momentum $2\omega$. Since $V$ is periodic, the integral along the real axis can be moved down to the line ${\rm Im}\,r_*=-\beta_H/2$, where it picks up the factor $e^{-\beta_H\omega}$, leaving an integral around the singular point and its cut in Figure~\ref{fig:strip}:
\beq
A^{\rm Born}_{\rm out}=\frac{1}{2\ic\omega}\int_{-\infty}^{\infty}V\,e^{-2\ic\omega r_*}\,\diff r_*,
\qquad
A^{\rm Born}_{\rm out}\big(1-e^{-\beta_H\omega}\big)=\frac{1}{2\ic\omega}\oint_{\mathcal C_{\rm cut}} V\,e^{-2\ic\omega r_*}\,\diff r_* .
\label{Born-identity}
\eeq
The contour $\mathcal C_{\rm cut}$ runs clockwise around the singular point and its cut. It comes in from ${\rm Re}\,r_*=+\infty$ below the cut and goes back out above it, so it is the reverse of the counterclockwise turn shown in Figure~\ref{fig:strip}. This is \eqref{disc} with both sides at first order, and the contour integral is the first-order jump. Keeping the residue at the singular point, where $V\simeq-g/z^2$ with $z=r_*-r_{*,s}$, gives the result of \cite{Basha:2018pvt},
\beq
\mathcal R_\ell^{\rm Born}\simeq-2\pi\ic g\,e^{-\beta_H\omega/2}.
\label{Born-leading}
\eeq

For a scalar $g=1/4$ in both calculations, so the Born coefficient is $-\ic\pi/2$. In the region $|z|\sim1/\omega$ the potential is of order $\omega^2$, and repeated scattering there contributes at the same exponential order \cite{Berry:1982}. The $\tfrac14$ in $\nu^2=\tfrac14-g$ comes from differentiating the factor $\sqrt y$ in \eqref{uv-def}. We can see the successive contributions by expanding \eqref{R-loc} in $g$ at fixed $y$,
\beq
-2\ic\cos\big(\pi\sqrt{1/4-g}\big)=-2\pi\ic g\,\big(1+g+O(g^2)\big).
\label{Born-local}
\eeq

The first term reproduces \eqref{Born-leading}. It is the expansion about the free local equation at $\nu=1/2$. For a scalar the exact local coefficient exceeds the Born result in modulus by a factor $4/\pi$. Appendix~\ref{app:born} follows this expansion order by order for the P\"oschl-Teller barrier and discusses its range of validity for black holes.

\subsubsection{Continuation to complex frequency}
\label{sec:complex-frequency}

In computing the reflection amplitude we kept $\omega$ real and
continued the radial coordinate into the complex plane. A quasinormal
mode obeys the same ingoing condition at the horizon, but has no
incident wave at infinity. This selects complex frequencies $\omega_n$
for which $A_{\rm in}(\omega_n)=0$. For highly damped modes the
continuation follows a different contour, yet near $r=0$ one encounters
the same Bessel equation \eqref{scaling-equation} \cite{MotlNeitzke}.

The connection is particularly simple for scalar and gravitational
waves. At large imaginary frequency, approaching the imaginary axis
from $\mathrm{Re}\,\omega>0$, the result of
Refs.~\cite{Neitzke:2003,Harmark:2007} can be written in our notation as
\beq
\mathcal R_\ell(\omega)\mathcal R_\ell(-\omega)
\simeq \frac{4\cos^2(\pi\nu)}
{e^{\beta_H\omega}+1+2\cos(2\pi\nu)}
=\frac{|C_0|^2}{e^{\beta_H\omega}-(\mathcal M_\nu)_{22}} .
\label{Neitzke}
\eeq
Here $C_0$ is the prefactor of the reflected wave in
\eqref{leading-result}. Since $(\mathcal M_\nu)_{22}=1-|C_0|^2$
by \eqref{monodromy-matrix}, the zeros of the denominator give the
asymptotic quasinormal condition $e^{\beta_H\omega_n}\simeq 1-|C_0|^2$.
Thus the same Bessel index that gives $|C_0|=2$ also gives
$e^{\beta_H\omega_n}\simeq-3$, or $\mathrm{Re}\,\omega_n\to T_H\ln 3$.

For real $\omega$ the product on the left of \eqref{Neitzke} is the
reflected flux fraction $|\mathcal R_\ell|^2$. Since the approximation
on the right was derived near the imaginary axis, its validity at large
real frequency requires a separate argument. In \S\ref{sec:interior-exterior} we obtained
the reflection amplitude directly at real frequency. Taking the squared
modulus of \eqref{leading-result} gives $|\mathcal R_\ell|^2\simeq
4e^{-\beta_H\omega}$ for scalar and gravitational waves, in agreement
with the leading term obtained by formally expanding the right hand
side of \eqref{Neitzke} at large positive real $\omega$. Our calculation
also fixes the phase of the reflected wave, which the product alone
cannot determine.

\subsection{The exterior problem and numerical comparison}
\label{sec:schw-numerics}
In the previous subsection, we determined the high-frequency
reflection amplitude by analytically continuing the wave equation
and solving it near the singularity at $r=0$. We now examine the
consequences of this result for the time-domain response at infinity
and the greybody factor. To independently check our calculation, we
then solve the full radial equation numerically, working entirely
outside the horizon, and compare the resulting reflection amplitude
with the analytical expansion \eqref{transseries}.
\subsubsection{The response at infinity and the greybody factor}
\label{sec:images}

In \S\ref{sec:images-shift} we found a complex delay
$\Delta t=-2r_{*,s}=\ic\beta_H/2$ by following a radial ray to $r=0$
and back along a complex path. The reflected signal received at infinity also captures this time delay. To see this, consider the reflected profile obtained by convolving the incident
pulse with the response kernel $\widetilde{\mathcal R}_\ell(t)$.

Consider first the positive frequencies in \eqref{time-domain-def}.
At large $\omega$, the leading term in \eqref{leading-result} gives
an integrand proportional to $C_0 e^{-\omega(\beta_H/2+\ic t)}$.
Using \eqref{time-domain-def} and integrating this term from any fixed positive frequency to infinity
gives a singular contribution {$C_0/[2\pi\ic(t-\ic\beta_H/2)]$}.
Since $\mathcal R_\ell(-\omega)=\mathcal R_\ell(\omega)^*$ for real
$\omega$, the negative frequencies give the conjugate pole. Using
$C_0=-2\ic\cos(\pi\nu)$, we obtain
\beq
\widetilde{\mathcal R}_\ell(t)\supset
-\frac{\cos(\pi\nu)}{\pi}
\ls\frac{1}{t-\ic\beta_H/2}+\frac{1}{t+\ic\beta_H/2}\rs .
\label{time-domain}
\eeq
The terms proportional to $C_1$ and $C_2$ in \eqref{transseries} give
inverse square root and logarithmic singularities at the same two
points (Appendix~\ref{app:corrections}). For Maxwell, $C_0=0$, so
the leading singularity is an inverse square root. These are the
asymptotically flat counterparts of the bouncing singularities
discussed in \cite{AfkhamiJeddi:2025}. Hence the time delay $\Delta t$ is encoded in the singularities of the response function.

A measurement of the reflected energy alone loses some of this
information. Axial and polar gravitational waves, for example,
have opposite residues in \eqref{time-domain}, although their reflection
probabilities agree at every real frequency by
\eqref{Chandrasekhar-relation}. The greybody factor is the transmitted flux fraction
$|\mathcal T_\ell|^2=1-|\mathcal R_\ell|^2$. Writing
$\eta=e^{-\beta_H\omega}$ and using \eqref{disc} together with
$|A_{\rm in}|^2=1+|A_{\rm out}|^2$, we obtain the exact relation
\beq
|\mathcal T_\ell|^2
=\frac{1}{1+|A_{\rm out}|^2}
=\frac{(1-\eta)^2}{(1-\eta)^2+|\mathcal D(\omega)|^2}.
\label{greybody-exact}
\eeq
The high-frequency expansion of the greybody factor now follows
from \S\ref{sec:corrections}. To isolate the effect of the windings discussed in \S\ref{sec:images-shift},
suppose for the moment that $\mathcal D(\omega)=C_0e^{-\beta_H\omega/2}$
exactly. Each additional winding contributes a factor of $\eta$, giving
\[
A_{\rm out}=C_0\sqrt{\eta}\,(1+\eta+\eta^2+\dots)
=\frac{C_0\sqrt{\eta}}{1-\eta}.
\]
Accounting for the {normalization} of the incident wave through
\eqref{greybody-exact}, we find
\beq
|\mathcal T_\ell|^2
=\frac{(1-\eta)^2}{(1-\eta)^2+4\cos^2(\pi\nu)\eta}
=\frac{(1-\eta)^2}{1+2\cos(2\pi\nu)\eta+\eta^2}.
\label{greybody-closed}
\eeq
For $\nu=0$ this reduces to $|\mathcal T_\ell|^2=\tanh^2(\beta_H\omega/2)$.

The P\"oschl-Teller barrier $V(r_*)=U_0/\cosh^2 r_*$ provides an
example where this assumption holds exactly. Its imaginary period
$\ic\pi$ plays the role of $\ic\beta_H/2$. With $\nu=\sqrt{1/4-U_0}$,
the exact solution \cite{LL} gives
\beq
A_{\rm out}(\omega)
=\frac{-2\ic\cos(\pi\nu)\,e^{-\pi\omega}}{1-e^{-2\pi\omega}} .
\label{PT-images}
\eeq
For $\nu=0$, for instance,
\[
|A_{\rm out}|=\frac{2e^{-\pi\omega}}{1-e^{-2\pi\omega}},
\qquad
|\mathcal R|=\frac{2e^{-\pi\omega}}{1+e^{-2\pi\omega}} .
\]
In this example we clearly see that the geometric series is a property of $A_{\rm out}$ rather than of the reflection amplitude. The division by $|A_{\rm in}|$ makes successive terms in the
expansion of $|\mathcal R|$ alternate in sign.

For Schwarzschild, $\mathcal D (\omega)$ itself receives power corrections.
At any finite order in $1/\sqrt{\omega r_s}$, the first omitted
correction multiplying $e^{-\beta_H\omega}$ in the reflected flux
is larger than $e^{-2\beta_H\omega}$ at sufficiently high frequency.
Resolving the next winding would therefore require an exponentially
accurate determination of $\mathcal D (\omega)$.

\subsubsection{Matching the analytic and numerical amplitudes}

To test the calculation near $r=0$, we solve the scattering problem
in the exterior of the black hole. We impose the boundary conditions
\eqref{boundary-conditions} on the full radial equation with the
potential \eqref{RW-potential} or \eqref{Zerilli-potential} and
extract $\mathcal R_\ell=A_{\rm out}/A_{\rm in}$ from the Wronskians
\eqref{Wronskians}. All phases refer to the choice of $r_*$ in
\eqref{RW-equation}.

On the real axis the reflected wave is exponentially smaller than
the incident wave. To resolve it we increase the working precision
with the frequency. We start with the ingoing series at the horizon
and continue the solution to large real $r$ by successive Taylor
expansions (Appendix~\ref{app:numerics}). In this way we can test
the prediction from the singularity using only the exterior potential.

For the scalar monopole we find
$e^{\beta_H\omega/2}|\mathcal R_0|=2.05796$ at $\omega r_s=256$. The approach to the
limit is slow because the first correction is of order
$(\omega r_s)^{-1/2}$. Fitting the scaled complex amplitude at
$\omega r_s=64,128,256,512$ to the first three terms of
\eqref{transseries}, with all three coefficients free, gives
$|C_0|\simeq1.99991$, in agreement with the prediction $|C_0|=2$.
Including $\omega r_s=32$ in the fit gives $1.99982$.

Figure~\ref{fig:residuals} tests the expansion without fitting any
coefficients. In the upper panel we subtract $C_0$ from the scaled
complex amplitude before taking the modulus. This subtraction makes
the comparison sensitive to the phase. For instance, the Regge-Wheeler
and Zerilli amplitudes have equal moduli at every real frequency,
but their distances from their respective limits can differ at
finite frequency. Their first corrections have opposite signs and
equal moduli, so the two theoretical lines coincide.

In the lower panels each successive subtraction lowers the
remainder by one power of $(\omega r_s)^{-1/2}$. For the scalar
monopole, increasing the frequency by a factor of four reduces
the remainder after $C_2$ by a factor close to eight, as expected
for a term of order $(\omega r_s)^{-3/2}$.

\begin{figure}[!tbp]
\centering
\includegraphics[width=0.98\textwidth]{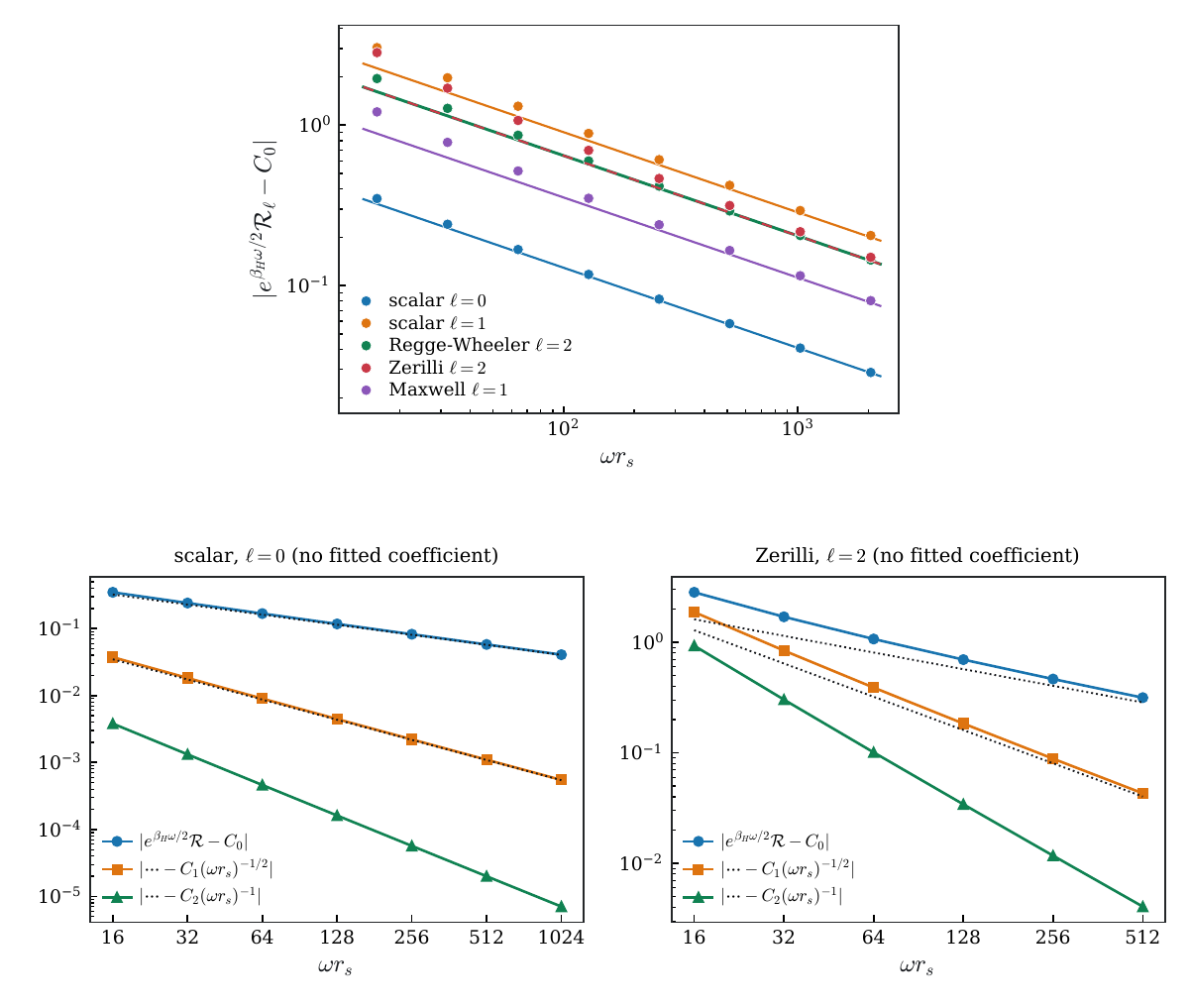}
\caption{The upper panel shows the distance of
$e^{\beta_H\omega/2}\mathcal R_\ell$ from $C_0$ in five channels.
The points come from the full equations on the real exterior. The lines
give $|C_1|(\omega r_s)^{-1/2}$. For $\ell=2$ the red Zerilli line
is dashed to show the coincident green Regge-Wheeler line. For
Maxwell, $C_0=0$. The lower panels show the remainders after
subtracting successive terms through $C_0$, $C_1$ and $C_2$ for
the scalar monopole (left) and the Zerilli quadrupole (right).
The dotted lines give $|C_1|(\omega r_s)^{-1/2}$ and
$|C_2|(\omega r_s)^{-1}$. No coefficient is fitted.}
\label{fig:residuals}
\end{figure}

Table~\ref{tab:fits} gives a separate check. We fix $C_0$ and fit
the remaining coefficients of \eqref{transseries} to the complex
amplitudes from the real axis. In all nine channels the estimate
of $C_1$ improves as we include more powers. The shorter fits are less accurate at large
$c_3$, as expected from the expansion parameter in
\eqref{perturbed-scaling-equation}. In these channels the agreement
improves when we raise the lowest frequency from $\omega r_s=32$
to $64$.

\begin{table}[!htbp]
\centering
\small
\begin{tabular}{lcccc|ccc}
\hline
 & & & & & \multicolumn{3}{c}{$|C_1^{\rm fit}/C_1-1|$}\\
channel & $\nu$ & $c_3$ & $C_0$ & $C_1$ predicted & $n=4$ & $n=6$ & $n=8$ \\
\hline
scalar, $\ell=0$ & $0$ & $1/3$ & $-2\ic$ & $-0.9143\,(1+\ic)$ & $1.7\times10^{-6}$ & $3.0\times10^{-9}$ & $1.9\times10^{-12}$\\
scalar, $\ell=1$ & $0$ & $7/3$ & $-2\ic$ & $-6.400\,(1+\ic)$ & $2.5\times10^{-4}$ & $8.6\times10^{-7}$ & $8.9\times10^{-10}$\\
scalar, $\ell=2$ & $0$ & $19/3$ & $-2\ic$ & $-17.37\,(1+\ic)$ & $6.4\times10^{-3}$ & $8.5\times10^{-5}$ & $5.3\times10^{-7}$\\
Maxwell, $\ell=1$ & $1/2$ & $2$ & $0$ & $-2.5066\,(1+\ic)$ & $2.1\times10^{-4}$ & $5.9\times10^{-7}$ & $4.6\times10^{-10}$\\
Maxwell, $\ell=2$ & $1/2$ & $6$ & $0$ & $-7.520\,(1+\ic)$ & $4.8\times10^{-3}$ & $3.9\times10^{-5}$ & $1.5\times10^{-7}$\\
Regge-Wheeler, $\ell=2$ & $1$ & $5$ & $2\ic$ & $4.571\,(1+\ic)$ & $1.4\times10^{-3}$ & $1.7\times10^{-5}$ & $8.8\times10^{-8}$\\
Regge-Wheeler, $\ell=3$ & $1$ & $11$ & $2\ic$ & $10.06\,(1+\ic)$ & $2.4\times10^{-2}$ & $5.3\times10^{-4}$ & $5.0\times10^{-6}$\\
Zerilli, $\ell=2$ & $0$ & $5/3$ & $-2\ic$ & $-4.571\,(1+\ic)$ & $2.7\times10^{-3}$ & $2.5\times10^{-5}$ & $1.1\times10^{-7}$\\
Zerilli, $\ell=3$ & $0$ & $11/3$ & $-2\ic$ & $-10.06\,(1+\ic)$ & $3.4\times10^{-2}$ & $6.6\times10^{-4}$ & $5.8\times10^{-6}$\\
\hline
\end{tabular}
\caption{Coefficients of \eqref{transseries} and relative differences
between the fitted and predicted $C_1$. For Maxwell, $C_1$ is the
leading coefficient. We use the real-axis data
at $\omega r_s=32\cdot2^{k/2}$ for $k=0,\ldots,8$, extending to
$k=12$ for Maxwell with $\ell=2$ and both gravitational modes with
$\ell=3$. We fix $C_0$ and fit $C_1,\ldots,C_n$ by unweighted
complex least squares for $n=4,6,8$. At the lowest frequency the
expansion parameter is $\epsilon=c_3/16$.}
\label{tab:fits}
\end{table}

For $n=8$ the relative difference in $C_1$ is below $10^{-5}$ in all
nine channels. In the six channels fitted at nine frequencies, however,
this leaves only one complex degree of freedom.
We repeated the integrations with higher precision and a larger
matching radius. The fitted values of $C_1$ were unchanged to the
accuracy quoted. Figure~\ref{fig:residuals} provides a check that
does not depend on the choice of fit.

Fixing both $C_0$ and $C_1$ allows us to extract $C_2$.
For the six scalar and gravitational channels with $\ell\geq1$,
fitting $C_2,\ldots,C_8$ gives a relative error below
$10^{-4}$ except for the Regge-Wheeler mode with $\ell=3$, where
it is $1.22\times10^{-4}$. For Zerilli with $\ell=2$, the fitted
and predicted values of $C_2/C_0$ both round to $-10.28841\,\ic$.
For the scalar monopole, fitting $C_2,\ldots,C_5$ gives
$C_2\simeq-0.55641$. Fixing $C_2$ as well gives
$C_3\simeq0.229\,e^{3\ic\pi/4}$, with the phase suggested by
Appendix~\ref{app:corrections}. For Maxwell, fitting $C_2,\ldots,C_8$
gives relative errors of $4.0\times10^{-9}$ and $6.8\times10^{-7}$
in $C_2=-\pi L^2/2$ for $\ell=1$ and $2$, respectively. The independently
integrated gravitational amplitudes satisfy the Chandrasekhar
relation \eqref{Chandrasekhar-relation} to at least twelve digits
at $\omega r_s=1,2,4$ for $\ell=2,3$.

The scalar result allows a direct comparison with earlier work.
At fixed $\ell$ both the first Born approximation and the reduction
to a confluent hypergeometric equation give the decay
$e^{-4\pi M\omega}$. The difference lies in the prefactor.
The first Born approximation uses the full Schwarzschild potential
but replaces the wave in the scattering integral by the incident
wave \cite{Basha:2018pvt}. It keeps only the first term in
\eqref{Born-local}, giving
$|\mathcal R_\ell^{\rm Born}|\simeq(\pi/2)e^{-4\pi M\omega}$.
For the scalar, repeated scattering near $r=0$ contributes at the
same exponential order. For Maxwell the inverse-square term
vanishes and the first Born approximation gives the leading
nonzero coefficient correctly (Appendix~\ref{app:born}).

The confluent hypergeometric approximation
\cite{Liu:1996,Andersson:1997,Correia:2025bhsmatrix} changes
the radial equation itself. In the notation of \eqref{RW-potential}
the replacement is
\[
 V_0(r)=f(r)\left[\frac{L}{r^2}+\frac{r_s}{r^3}\right]
 \quad\longrightarrow\quad
 f(r)\left[-\frac{1}{4r^2}+\frac{3r_s}{4r^3}\right].
\]
On the real exterior the difference between the two potentials
is small compared with $\omega^2$ at high frequency. Near $r=0$, however, the leading term of the
scalar potential changes from $-1/(4z^2)$ to $-3/(16z^2)$.
The index in \eqref{leading-result} therefore changes from $0$ to
$1/4$. This gives $2\cos(\pi/4)=\sqrt{2}$ for the modified
equation. The full scalar potential gives $2$, in agreement with
the exterior calculation. Although the approximate equation
describes the incident wave increasingly well at high frequency,
it gives {a different} prefactor for the reflected wave. This is
because the approximation changes the leading {behavior} of the
potential near the singularity.

The change of index also affects the asymptotic quasinormal
frequencies. The condition in \S\ref{sec:complex-frequency} gives
$e^{\beta_H\omega_n}\simeq-1$ for the modified equation and
$e^{\beta_H\omega_n}\simeq-3$ for the Schwarzschild scalar
\cite{MotlNeitzke,Andersson:1997}.

A further comparison can be made with the analysis of the exterior
scattering map in \cite{Masaood:2026}. For fixed $\ell$ and large
positive real $\omega$, Eq.~(4.1.51) of that work gives
$|\mathcal R_\ell|\simeq e^{-\beta_H\omega/2}$ in our units,
whereas we obtain $|\mathcal R_\ell|\simeq 2e^{-\beta_H\omega/2}$.
The wave in \cite{Masaood:2026} is incident from the horizon side.
However, the Wronskian identity and flux conservation imply that
the reflection probability is the same for incidence from either
side. {That analysis uses the same confluent hypergeometric functions as \S4.3 of}~\cite{Correia:2025bhsmatrix}{. The Gamma functions in its Eq.~(4.1.50) give $\sqrt2\,e^{-\beta_H\omega/2}$ at large $\omega$, the value of this approximation found above, while Eq.~(4.1.51) keeps only the exponential.}
\subsection{Fixed impact parameter}
\label{sec:impact}

The results so far hold at fixed $\ell$. The corrections in \eqref{transseries} grow with $L=\ell(\ell+1)$, and the variable that controls them is
\beq
u=\frac{L}{\sqrt{\omega r_s}} .
\label{u-def}
\eeq
If $\omega r_s\to\infty$ at fixed $u$, the centrifugal term stays in the local problem. Equation \eqref{perturbed-scaling-equation} then holds with $\epsilon=u/2^{3/2}$ and without further corrections, and it has to be solved exactly in $\epsilon$. Its connection problem along the half turn defines one function of $u$ for each spin,
\beq
\big|e^{\beta_H\omega/2}\,\mathcal R_\ell(\omega)\big|\;\longrightarrow\;G_j(u),
\label{G-def}
\eeq
which we computed numerically (Appendix~\ref{app:numerics}). For small $u$ it gives, in agreement with {Table~\ref{tab:schw-coefficients}}, $G_0\simeq2+2\,{\rm Re}\,\gamma\,u$, $G_1\simeq\sqrt\pi\,u$ and $G_2\simeq2+\tfrac23\,{\rm Re}\,\gamma\,u$.

Here $G_2$ refers to the Regge-Wheeler equation. For polar gravitational waves the reduction does not go through as it stands. The Zerilli potential \eqref{Zerilli-potential} has a pole at $r=-3r_s/(L-2)$, and for $u$ of order one this pole lies inside the local region, where the expansion \eqref{Zerilli-q-expansion} then fails. By \eqref{Chandrasekhar-relation}, however, the polar reflection amplitude has the same modulus as the axial one at every real frequency, so it is also described by $G_2(u)$, and the same holds at fixed impact parameter below. Inserting the Zerilli values of $\nu$ and $c_3$ into the reduction would instead give $G_0(u/3)$, which agrees with $G_2(u)$ only to first order in $u$. At $\omega r_s=256$ and $\ell=8$, for example, the moduli of the computed polar and axial amplitudes agree to $10^{-13}$, while $G_0(u/3)$ is smaller than both by a factor of four. The complex amplitudes differ by the phase \eqref{Chandrasekhar-relation}.

For large $u$ the three functions approach each other (Figure~\ref{fig:impact}, right),
\beq
G_j(u)\simeq\exp\!\big(c_b\,u^{2/3}\big)\,\Big[1+O\big(u^{-2/3}\big)\Big],
\qquad
c_b=\frac{\sqrt{3\pi}\;\Gamma(\frac13)}{4\,\Gamma(\frac56)}\approx1.8215 .
\label{G-large}
\eeq
For $u\gg1$ the equation has turning points at a distance of order $u^{2/3}$ from $y=0$. The wave is then reflected at a turning point before it reaches the singular point, and the leading behavior no longer depends on $\nu$.

This is the beginning of the regime of fixed impact parameter. Let $b=(\ell+\tfrac12)/\omega$ be fixed as $\omega\to\infty$, below the critical value $b_c=3\sqrt3\,M$ at which a null ray asymptotically approaches the photon sphere. For all the fields the WKB momentum is then $\omega\sqrt{1-f\,b^2/r^2}$, and it vanishes at the roots of
\beq
r^3-b^2r+b^2r_s=0 .
\label{tp-cubic}
\eeq
For $0<b<b_c$ one root is real and negative, and the other two are complex conjugates. The continued path reaches the one in the lower half plane, $r_{\rm tp}(b)$. As $b$ decreases from $b_c$ to zero, this point moves from the photon sphere, $r=3M$, to the singularity, which it approaches as $r_{\rm tp}\simeq(b^2r_s)^{1/3}e^{-\ic\pi/3}$ (Figure~\ref{fig:impact}, left). The turning point is simple, so at fixed $0<b<b_c$ the modulus of the reflection amplitude is a pure exponential \cite{PK,LL},
\beq
|\mathcal R_\ell(\omega)|\simeq e^{-E(b)\,\omega},
\qquad
E(b)=2\,\bigg|\,{\rm Im}\int_{r_0}^{r_{\rm tp}(b)}\sqrt{1-\frac{f\,b^2}{r^2}}\;\frac{\diff r}{f}\,\bigg| ,
\label{E-of-b}
\eeq
where $r_0$ is any real point outside the horizon and the contour lies in the lower half-plane, passing below $r=r_s$ when $\mathrm{Re}\,r_{\rm tp}<r_s$. The exponent decreases from $\beta_H/2$ to zero,
\beq
E(b)\simeq\frac{\beta_H}{2}-c_b\,\frac{b^{4/3}}{r_s^{1/3}}\quad(b\to0),
\qquad
E(b)\simeq\pi\,(b_c-b)\quad(b\to b_c).
\label{E-limits}
\eeq
The first form agrees with \eqref{G-large}, since $c_b\,b^{4/3}r_s^{-1/3}\,\omega\simeq c_b\,u^{2/3}$. Both apply when $u\gg1$ and $b\ll r_s$, that is, for $(\omega r_s)^{1/4}\ll\ell\ll\omega r_s$, and there the two exponents agree to leading order. The second form matches the reflection above a parabolic barrier, $|\mathcal R_\ell|^2\simeq[1+e^{2\pi(b_c\omega-\ell-1/2)}]^{-1}$, which is the usual description of scattering near the photon sphere \cite{Sanchez:1978}. The exponential \eqref{E-of-b} is not uniform there. When $\omega(b_c-b)$ is of order one the two turning points are not separated, and the barrier formula has to be used. The reflection off the singularity and the reflection at the photon sphere are thus the two ends of one family of complex turning points, and the functions $G_j$ describe the passage from the singular point to the turning point.

\begin{figure}[tbp]
\centering
\includegraphics[width=\textwidth]{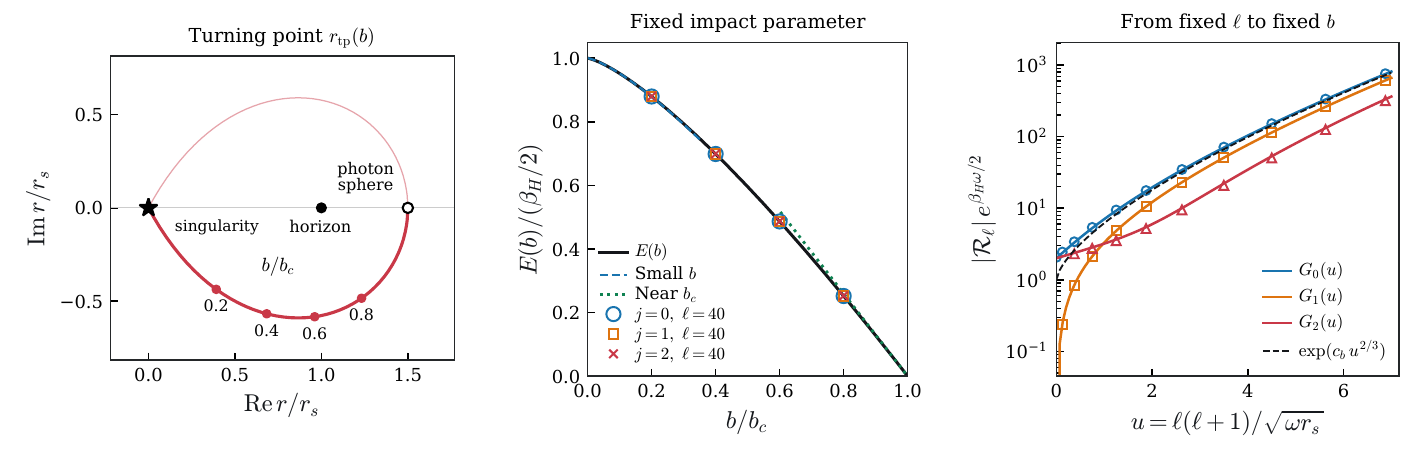}
\caption{Schwarzschild at fixed impact parameter. The left panel shows the turning point $r_{\rm tp}(b)$ in the complex $r$ plane, from the singularity at $b=0$ to the photon sphere at $b=b_c$, with its mirror image (faint). The middle panel compares the exponent \eqref{E-of-b} and its limiting forms \eqref{E-limits} with $-\ln|\mathcal R_\ell|/\omega$ from real-axis integration at $\ell=40$ and $\omega=(\ell+\tfrac12)/b$ for three spins. The right panel shows the functions $G_j(u)$ of \eqref{G-def} (lines) against the real-axis amplitudes at $\omega r_s=256$ for $\ell\le10$ (points). The three spins start at $2$, $0$ and $2$ and merge onto \eqref{G-large} (dashed).}
\label{fig:impact}
\end{figure}

The spin enters at the next order. Expanding the WKB momentum of the Regge-Wheeler equation to first order in the term that depends on the spin gives
\beq
\big|\mathcal R^{(j)}_\ell\big|\simeq e^{-E(b)\,\omega}\ls1+\frac{h_0(b)-j^2\,h(b)}{\omega r_s}+\dots\rs,
\qquad
h(b)=-\,{\rm Im}\int_{r_0}^{r_{\rm tp}(b)}\frac{r_s^2\;\diff r}{r^3\sqrt{1-f\,b^2/r^2}} ,
\label{spin-correction}
\eeq
where $h_0$ does not depend on the spin. The choice $b=(\ell+\tfrac12)/\omega$, rather than $\sqrt L/\omega$, affects only $h_0$. For $b\to0$ the function $h$ grows as $0.747\,(r_s/b)^{4/3}$, so that $h/(\omega r_s)$ is of order $u^{-2/3}$, as in \eqref{G-large}. Table~\ref{tab:impact} compares \eqref{E-of-b} and \eqref{spin-correction} with numerical solutions of the full equations. The product $|\mathcal R_\ell|\,e^{E(b)\omega}$ tends to one for the three spins, like $1/\omega$. The dependence on the spin agrees with $h(b)$ to four digits. At $b=0.2\,b_c$ and $\ell=160$, for example, $-\omega r_s\ln\big(|\mathcal R^{(j)}_\ell|/|\mathcal R^{(0)}_\ell|\big)/j^2$ is $2.4026$ for $j=1$ and $2.4027$ for $j=2$, against $h=2.4026$.

\begin{table}[tbp]
\centering
\begin{tabular}{|c|c|c|ccc|ccc|}
\hline
 & & & \multicolumn{3}{c|}{$\ell=40$} & \multicolumn{3}{c|}{$\ell=160$}\\
$b/b_c$ & $E(b)/(\beta_H/2)$ & $h(b)$ & $j=0$ & $j=1$ & $j=2$ & $j=0$ & $j=1$ & $j=2$ \\
\hline
$0.2$ & $0.8796$ & $2.403$ & $1.0058$ & $0.9753$ & $0.8891$ & $1.0015$ & $0.9937$ & $0.9708$ \\
$0.4$ & $0.6988$ & $1.089$ & $1.0054$ & $0.9777$ & $0.8991$ & $1.0014$ & $0.9943$ & $0.9735$ \\
$0.6$ & $0.4867$ & $0.696$ & $1.0053$ & $0.9787$ & $0.9031$ & $1.0013$ & $0.9946$ & $0.9746$ \\
$0.8$ & $0.2521$ & $0.511$ & $1.0053$ & $0.9792$ & $0.9051$ & $1.0013$ & $0.9947$ & $0.9752$ \\
\hline
\end{tabular}
\caption{The modulus of the reflection amplitude from real-axis integration at fixed impact parameter, multiplied by $e^{E(b)\omega}$, for spins $j=0,1,2$ at $\omega=(\ell+\tfrac12)/b$. The entries approach one like $1/\omega$, and they differ between the spins by $j^2h(b)/(\omega r_s)$.}
\label{tab:impact}
\end{table}

At a given high frequency $E(b)$ decreases as $\ell$ increases. Among modes below the capture threshold, reflection is largest just below $\ell+\tfrac12=b_c\omega$. Within a few partial waves of the threshold the parabolic barrier formula above describes the transition to nearly complete reflection. The modes well above the threshold account for much of the scattering of a plane wave. To isolate the exponentially small reflection discussed in \S\ref{sec:local}, one must project onto a low multipole with $\ell^2\ll\sqrt{\omega r_s}$.

\section{Kerr}
\label{sec:kerr}

In this section, we compute the reflection amplitude for Kerr black holes using the analytically continued wave equation. As we saw in the previous section, for Schwarzschild black hole, the radial contour passes close to the curvature singularity. For Kerr the radial equation is regular at $r=0$. However, the tortoise map has two critical points, $r=\pm\ic a$. As we will see below, at large finite frequency, the turning points of the radial equation approach these points in pairs. For $\omega>0$ at fixed $0<a<M$, the pair near $-\ic a$ controls reflection. The Schwarzschild result is recovered when $a\ll\sqrt{M/\omega}$, the size of the local region in $r$.

As in Schwarzschild, a clockwise turn around the outer horizon shifts the tortoise coordinate by {\(-\ic\beta_H/2\)}, giving a translated copy of the exterior. The presence of the inner horizon, however, changes the region between these two copies. For instance, the line \(\mathrm{Im}\,r_*=-\beta_H/4\) now describes the region between the two horizons. Along this line, \(\mathrm{Re}\,r_*\) runs from \(-\infty\) at the outer horizon to \(+\infty\) at the inner horizon. As we show in \S \ref{sec:kerr-singular}, the same is true of a band of {neighboring} lines. The solution that is purely ingoing at the outer horizon is in general a superposition of both waves near the inner horizon. A winding around the latter multiplies these waves by different factors, and the simple relation \eqref{intro-images} between successive windings no longer follows.

To determine the leading reflection amplitude, however, we need only the local matching argument of \S \ref{sec:method}. Deforming the exterior contour into the lower half plane, the first singular point we encounter in the tortoise coordinate is the image of {\(r=-\ic a\)}. Its distance from the real axis determines the exponential suppression of the reflected wave. We obtain the prefactor by solving the wave equation near this point and matching the solution to the waves at infinity.

\subsection{The turning point at a complex radius}
\label{sec:kerr-singular}

\begin{samepage}
In Boyer-Lindquist coordinates $(t,r,\theta,\phi)$, the Kerr metric for a black hole of mass $M$ and angular momentum $J=Ma$ is
\beq
\begin{aligned}
\diff s^2={}&-\frac{\Delta}{\Sigma}
  \big(\diff t-a\sin^2\theta\,\diff\phi\big)^2
  +\frac{\sin^2\theta}{\Sigma}
  \big[(r^2+a^2)\,\diff\phi-a\,\diff t\big]^2+\frac{\Sigma}{\Delta}\,\diff r^2+\Sigma\,\diff\theta^2,
\end{aligned}
\eeq
where the parameters take the form:
\[
\Sigma=r^2+a^2\cos^2\theta,\qquad
\Delta=r^2-2Mr+a^2=(r-r_+)(r-r_-),\qquad
r_\pm=M\pm\sqrt{M^2-a^2}.
\]
\end{samepage}

A massless scalar on the Kerr background separates as $e^{\ic(m\phi-\omega t)}S_{\ell m}(\theta)R(r)$, with \cite{Teukolsky:1972}
\beq
\frac{\diff}{\diff r}\lc\Delta\frac{\diff R}{\diff r}\rc+\ls\frac{K^2}{\Delta}-\lambda\rs R=0,
\qquad
K=\omega(r^2+a^2)-am,
\qquad
\lambda=A_{\ell m}(a\omega)+a^2\omega^2-2am\omega,
\label{teukolsky-radial}
\eeq
where $A_{\ell m}$ is the eigenvalue of the spheroidal equation
\beq
\frac{1}{\sin\theta}\frac{\diff}{\diff\theta}\lc\sin\theta\frac{\diff S}{\diff\theta}\rc
+\ls a^2\omega^2\cos^2\theta-\frac{m^2}{\sin^2\theta}+A_{\ell m}\rs S=0 .
\label{teukolsky-angular}
\eeq
We take $0<a<M$ throughout, so that the sign of $m$ distinguishes co-rotating modes, $m>0$, from counter-rotating ones. The radial equation is a confluent Heun equation, and its exact connection coefficients can be written in terms of irregular conformal blocks \cite{Bonelli:2021,Bautista:2023}. Here we only need its high-frequency limit.
With $\psi=\sqrt{r^2+a^2}\,R$ and $\diff r_*=(r^2+a^2)\,\diff r/\Delta$, the radial equation takes the form \eqref{general-radial}, with $V(r_*,\omega)=U$ given by
\beq
U=\omega^2-\frac{K^2-\lambda\Delta}{(r^2+a^2)^2}+G^2+\frac{\diff G}{\diff r_*},
\qquad
G=\frac{r\Delta}{(r^2+a^2)^2},
\label{kerr-U}
\eeq
and
\beq
r_*=r+A_+\log\lc\frac r{r_+}-1\rc-A_-\log\lc\frac r{r_-}-1\rc,
\qquad
A_\pm=\frac{r_\pm^2+a^2}{r_+-r_-}=\frac{2Mr_\pm}{r_+-r_-},
\label{kerr-tortoise}
\eeq
with the logarithms continued from the exterior through the lower half $r$ plane. Near the horizon, $\psi\sim e^{\pm\ic(\omega-m\Omega_H)r_*}$, with $\Omega_H=a/(r_+^2+a^2)$. The inverse Hawking temperature is now $\beta_H=4\pi A_+=8\pi Mr_+/(r_+-r_-)$.

We normalize the horizon solution as $f_-\simeq e^{-\ic(\omega-m\Omega_H)r_*}$ and define $A_{\rm in}$ and $A_{\rm out}$ at infinity as in \eqref{Jost-expansion-infinity}. For real $\omega$, the Wronskian of $f_-$ with its complex conjugate gives the flux conservation law
\beq
|A_{\rm in}|^2-|A_{\rm out}|^2=\frac{\omega-m\Omega_H}{\omega},
\qquad\text{that is}\qquad
1-|\mathcal R_{\ell m}|^2=\frac{\omega-m\Omega_H}{\omega}\,|\mathcal T_{\ell m}|^2,
\label{kerr-flux}
\eeq
with $\mathcal T_{\ell m}=1/A_{\rm in}$. For $0<\omega<m\Omega_H$ the right side is negative and the reflected wave is larger than the incident one, which is superradiance \cite{Starobinsky:1973,TeukolskyPress:1974}. At fixed $\ell$ and $m$ the limit $\omega\to\infty$ lies above this range. There the reflection is exponentially small, as for Schwarzschild.

The coefficients of \eqref{teukolsky-radial} are polynomials in $r$, and $\Delta(0)=a^2\neq0$, so $r=0$ is an ordinary point of the radial equation. The singularity does not appear in the radial equation at $r=0$. The points that matter at high frequency are instead
\beq
r=\pm\ic a,\qquad r^2+a^2=0 .
\label{kerr-branch-points}
\eeq
They are ordinary points of \eqref{teukolsky-radial} as well, since $\Delta(\mp\ic a)=\pm2\ic Ma\neq0$, but the leading radial momentum, $\omega\,\diff r_*/\diff r=\omega(r^2+a^2)/\Delta$, vanishes there. Near either zero $r_*-r_*(\mp\ic a)\simeq-(r\pm\ic a)^2/(2M)$, and the inverse map $r(r_*)$ has a square-root branch point. The factor $\sqrt{r^2+a^2}$ that relates $\psi$ to $R$ also vanishes there. The potential $U$ in \eqref{kerr-U} thus has an inverse-square divergence at each of the corresponding values of $r_*$ (see \eqref{kerr-local-U} below). These are singular points of the equation for $\psi(r_*)$. The divergence arises from the change of variables. In the original equation \eqref{teukolsky-radial}, the vanishing of the leading radial momentum already signals the breakdown of geometric optics. We can therefore apply the matching argument of \S\ref{sec:method}. In \S\ref{sec:kerr-local} we derive the equivalent local equation directly in $r$.

The points $r=\pm\ic a$ also have a geometric interpretation.
At large $a\omega$, the spheroidal functions of fixed $(\ell,m)$
concentrate within $\Delta\theta\sim(a\omega)^{-1/2}$ of the
poles (\S\ref{sec:kerr-local}). The leading radial momentum
then agrees with that of null rays along the rotation axis,
where $\Sigma=r^2+a^2\cos^2\theta$ reduces to $r^2+a^2$.
Along this axis one can pass through $r=0$ without encountering
the ring singularity. Upon continuing $r$ to complex values,
however, the curvature becomes singular at $r=\pm\ic a$,
precisely where the leading radial momentum vanishes. The appearance of these two complex radii is also familiar
from the Newman-Janis construction of Kerr from Schwarzschild
\cite{NewmanJanis:1965}. On the rotation axis, the Schwarzschild
mass term $2M/r$ in the metric is replaced by $2Mr/(r^2+a^2)$,
which vanishes at $r=0$ and has poles at $r=\pm\ic a$.
Thus, as in Schwarzschild, the exponential suppression of
reflection is determined by the location of a curvature
singularity of the analytically continued geometry.

\begin{figure}[tbp]
\centering
\begin{minipage}[t]{.495\linewidth}\centering
\includegraphics[width=\linewidth]{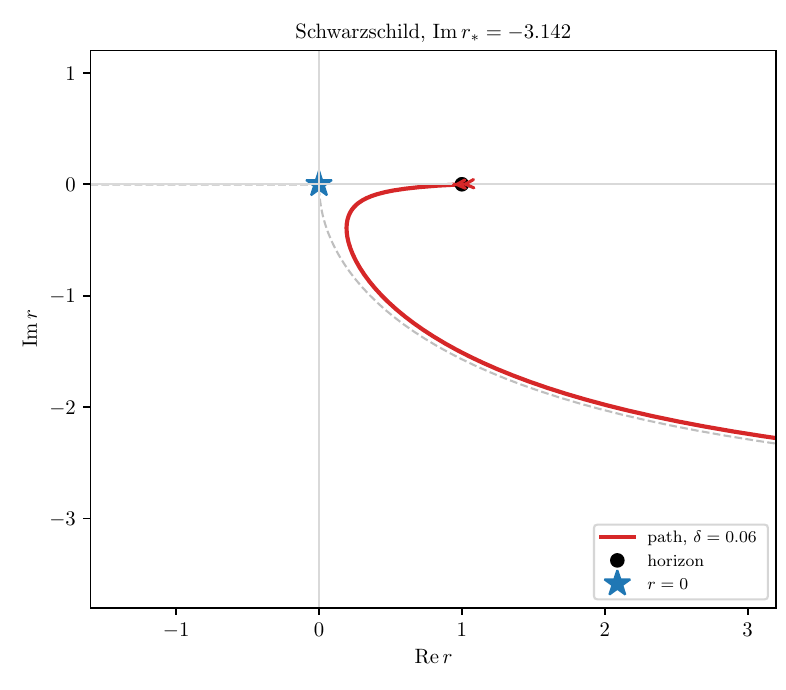}\\[2.2pt]
\small (a) Schwarzschild
\end{minipage}\hfill
\begin{minipage}[t]{.495\linewidth}\centering
\includegraphics[width=\linewidth]{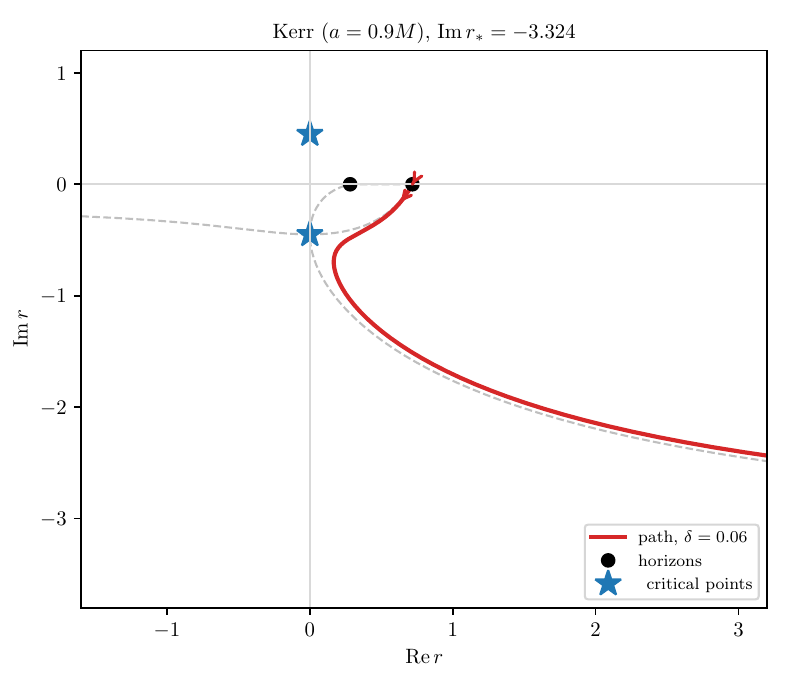}\\[2.2pt]
\small (b) Kerr
\end{minipage}\par\vspace{3.2pt}
\caption{(a) The Schwarzschild contour in the complex $r$ plane for $r_s=1$. The dashed curve at $\mathrm{Im}\,r_*=-\pi$ passes through $r=0$. The gray line to the left of the horizon is the logarithmic cut of $r_*(r)$. (b) The continued path for Kerr ($M=\tfrac12$, $a=0.9M$). Dots mark the horizons and stars the critical points of $r_*(r)$. Of the four dashed arcs of $\mathrm{Im}\,r_*=-E(a)/2$ meeting at $-\ic a$, two connect the outer horizon to infinity through this point. The other two end at $r_-$ and $\mathrm{Re}\,r\to-\infty$. In both panels the red path illustrates the analytic continuation. For clarity we have drawn it a distance $\delta=0.06$ above the dashed level in $\mathrm{Im}\,r_*$. All numerical integrations of the exterior scattering problem follow the real axis. The logarithms in \eqref{kerr-tortoise} are taken with cuts extending to the left from the horizons.}
\label{fig:paths-kerr}
\end{figure}

To determine which of the two points $r=\pm\ic a$ controls
reflection, we follow the deformation of the exterior contour
into the lower half of the complex $r_*$ plane. As explained
in \S\ref{sec:method}, we wish to bring the contour close to
a singular point of the potential while keeping its two ends
at the outer horizon and spatial infinity.
Figure~\ref{fig:paths-kerr}(b) shows how this deformation appears
in the complex $r$ plane.

As we lower the contour from the real $r_*$ axis, the first
singular point we encounter is  $r=-\ic a$.
We denote its distance from the real axis by $E(a)/2$,
so that
\[
{\rm Im}\,r_*(-\ic a)=-\frac{E(a)}{2}.
\]
We evaluate $E(a)$ explicitly in \S\ref{sec:kerr-amplitude}.
The strip $-E(a)/2<{\rm Im}\,r_*<0$ contains no singular
points of the equation for $\psi(r_*)$ on the sheet reached
from the exterior. The point $r=+\ic a$ reached by circling the inner horizon
can lie closer to the real $r_*$ axis, but it belongs to
{another} sheet. We find no evidence of {its} contribution
in the numerical results of \S\ref{sec:kerr-numerics}.

For the matching calculation we choose a horizontal line
slightly above the singular point,
\[
{\rm Im}\,r_*=-\frac{E(a)}{2}+\delta,
\qquad \delta>0.
\]
This corresponds to the red curve in
Figure~\ref{fig:paths-kerr}(b). It passes close to $r=-\ic a$
and continues to spatial infinity. If we lower the contour
past the singular point, the path starting at the outer
horizon ends at the inner horizon instead. This remains
the case until we reach the image of $r=+\ic a$ at
${\rm Im}\,r_*=-(\beta_H-E(a))/2$. It is this change in
the endpoint of the contour that complicates the sum over
windings for Kerr, as discussed at the beginning of this
section.

We now examine the potential near $r=-\ic a$. Writing
$z=r_*-r_*(-\ic a)$ and expanding \eqref{kerr-U}, we obtain
\beq
U=-\frac{3}{16z^2}
+\ls\frac{\ic\lambda}{4a}+\frac{\ic}{8a}
-\frac{m^2}{8M}\rs\frac1z+O\big(z^{-1/2}\big),
\label{kerr-local-U}
\eeq
where the coefficient of the $z^{-1/2}$ term grows at most
linearly with $\omega$ at fixed angular labels.

\subsection{The local problem}
\label{sec:kerr-local}

The new feature of Kerr is the term proportional to $\lambda$ in \eqref{kerr-local-U}. To see its size, we need the spheroidal eigenvalue at large real $a\omega$. At fixed $\ell$ and $m$ the oblate spheroidal functions concentrate near the poles $\theta=0,\pi$. Their eigenvalues have the expansion \cite{Flammer,Breuer:1977,Berti:2005gp}
\beq
A_{\ell m}\simeq-a^2\omega^2+2a\omega\,q-\frac12\big(q^2-m^2+1\big)+O\Big(\frac{1}{a\omega}\Big),
\qquad
q=2q'+|m|+1,
\qquad
q'=\Big\lfloor\frac{\ell-|m|}{2}\Big\rfloor .
\label{oblate-eigenvalue}
\eeq
Modes with $\ell$ and $\ell+1$ of the same $q'$ thus become degenerate. For $\ell=m=0$ the constant term is $-1$. This constant, which we checked by diagonalizing \eqref{teukolsky-angular} numerically, agrees with the high-order expansion of \cite{Casals:2019}, {whereas eq.~(6) of}~\cite{Keshet:2012} {gives $-2$}. The same large-$a\omega$ behavior distinguishes the oblate sector of highly damped Kerr modes from the equatorial one \cite{Keshet:2012}.

In $\lambda$, the term $-a^2\omega^2$ cancels against $a^2\omega^2$, and we are left with
\beq
\lambda\simeq2a\omega\,\Lambda-\frac12\big(q^2-m^2+1\big),
\qquad
\Lambda=q-m=2q'+1+|m|-m\equiv2n+1 .
\label{Lambda}
\eeq
$\Lambda$ is an odd integer, and it is larger for counter-rotating modes, $m<0$. In terms of $\ell$ and $m$, $n=q'+(|m|-m)/2=\lfloor(\ell-m)/2\rfloor$. The term $\ic\lambda/(4az)$ in \eqref{kerr-local-U} is therefore $\ic\omega\Lambda/(2z)$ at leading order. In the local region $|z|\sim1/\omega$ it is as large as $\omega^2$, just like the $1/z^2$ term, so it cannot be treated as a perturbation. A first-order treatment, as in the Born argument of \S\ref{sec:born-comparison}, still gives the exponent, and the growth of the amplitude with $\omega$ that we find below comes from the higher orders (Appendix~\ref{app:born}).

In the variable $y=\omega z$, and keeping the terms of order $\omega^2$, the local equation at $r=-\ic a$ is
\beq
\frac{d^2\psi}{dy^2}+\ls1+\frac{3}{16y^2}-\frac{\ic\Lambda}{2y}\rs\psi=0 .
\label{kerr-local-equation}
\eeq
The remaining terms of \eqref{kerr-local-U} are smaller by at least $\omega^{-1/2}$. Equation \eqref{kerr-local-equation} is Whittaker's equation,
\beq
W_{\kappa,\mu}''+\ls-\frac14+\frac\kappa\zeta+\frac{1/4-\mu^2}{\zeta^2}\rs W_{\kappa,\mu}=0,
\qquad
\zeta=-2\ic y,
\qquad
\kappa=\frac{\Lambda}{4}=\frac{2n+1}{4},
\qquad
\mu=\frac14 .
\label{whittaker-parameters}
\eeq
The term $\kappa/\zeta$ plays the role of a Coulomb potential with an imaginary coupling. Its effect is that the WKB waves acquire real power-law factors, $e^{\pm\ic y}y^{\pm\kappa}$, so that as $|y|$ increases away from the critical point on either ray the outgoing wave grows and the incoming wave decays.

We can also obtain the local equation directly in the original
radial coordinate $r$. As discussed in \S\ref{sec:kerr-singular},
$r=-\ic a$ is an ordinary point of the equation for $R(r)$,
but the leading WKB momentum $\omega(r^2+a^2)/\Delta$ has
a simple zero there. Expanding \eqref{teukolsky-radial} near
this point, with $x=(r+\ic a)\sqrt{\omega/M}$, we obtain
at leading order
\beq
\frac{\diff^2R}{\diff x^2}+\big(x^2+\ic\Lambda\big)R=0,
\label{kerr-weber}
\eeq
which is Weber's equation. Its two turning points,
$x^2=-\ic\Lambda$, lie at a distance of order
$\sqrt{M/\omega}$ from $r=-\ic a$ and approach it as
$\omega\to\infty$.

To see the equivalence with \eqref{kerr-local-equation},
recall that, to leading order, $y=-x^2/2$ and
$\psi\propto x^{1/2}R$. Substituting these relations into
\eqref{kerr-weber} reproduces \eqref{kerr-local-equation}.
In particular, since $\Lambda=2n+1$, the outgoing solution
of Weber's equation is $D_n(\sqrt2\,e^{\ic\pi/4}x)$,
a Hermite polynomial times $e^{-\ic x^2/2}=e^{\ic y}$.
Thus the singularity of the equation for $\psi(r_*)$ and
the pair of turning points of the equation for $R(r)$
describe the same breakdown of geometric optics.
In Appendix~\ref{app:whittaker} we compute the reflection
amplitude using both equations and obtain the same result.
\subsection{The reflection amplitude}
\label{sec:kerr-amplitude}

To determine the reflection amplitude at infinity we must match the local solutions of \eqref{kerr-local-equation} to the WKB waves on either side of $r=-\ic a$. We first need the phase of these waves away from the matching region. Keeping terms through order $\omega^0$ in the phase, we find from \eqref{kerr-U}
\beq
\Theta(r)=\omega r_*-\frac{am}{r_+-r_-}\log\frac{r-r_+}{r-r_-}-\Lambda\arctan\frac ra,
\qquad
\psi_\pm^{\rm WKB}=e^{\pm\ic\Theta(r)}\Big[1+O\big(\omega^{-1/2}\big)\Big].
\label{kerr-wkb}
\eeq
The arctangent comes from the $\lambda$ term,
\beq
\frac1{2\omega}\int\frac{\lambda\,\Delta}{(r^2+a^2)^2}\,\diff r_*=\frac{\lambda}{2\omega}\int\frac{\diff r}{r^2+a^2}\simeq\Lambda\arctan\frac ra,
\eeq
and the $am$ term from the cross term in $K^2$. Both contributions are real for $r>r_+$ and of order one at fixed $r$. We continue the logarithm and the arctangent from there. Near the horizon the logarithmic term in $\Theta$ gives $-m\Omega_Hr_*$ up to a constant, so the ingoing wave has the required frequency $\omega-m\Omega_H$. At infinity the logarithm vanishes and the arctangent tends to $\pi/2$.

The arctangent has a logarithmic branch point at $r=-\ic a$. Its contribution to the phase reproduces the powers $y^{\pm\kappa}$ of the local waves. Indeed, to leading order in the overlap region, $\delta r=r+\ic a=\sqrt{2M/\omega}\,(-y)^{1/2}$ on the principal branch, and
\beq
e^{\pm\ic\Theta}\simeq e^{\pm\ic\Theta_0}\,e^{\pm\ic y}\,(-y)^{\pm\kappa}\,\mathcal N^{\mp2\kappa},
\qquad
\mathcal N=2\ic a\sqrt{\frac{\omega}{2M}},
\label{kerr-local-wkb}
\eeq
where
\beq
\Theta_0=\omega\,r_*(-\ic a)-\frac{am}{r_+-r_-}\log\frac{-\ic a-r_+}{-\ic a-r_-}.
\eeq

We first solve the local connection problem, leaving aside the overall {normalization} of the WKB waves. The factors involving $\Theta_0$ and $\mathcal N$ in \eqref{kerr-local-wkb} are independent of $y$ and will be restored when we match the local solutions to the WKB waves.

On the side leading to infinity we use the following two solutions of Whittaker's equation \eqref{whittaker-parameters}, with $W$ on its principal branch,
\beq
u(y)=W_{\kappa,\mu}(-2\ic y)\sim(-2\ic y)^{\kappa}e^{\ic y},
\qquad
v(y)=W_{-\kappa,\mu}(2\ic y)\sim(2\ic y)^{-\kappa}e^{-\ic y},
\label{whittaker-uv}
\eeq
Here $u$ is outgoing and $v$ is incoming. We need the combination of these two solutions that is purely ingoing at the horizon. To find it, we follow the horizon solution towards infinity along a contour that passes a distance $\delta>0$ above $r_*(-\ic a)$ in the $r_*$ plane. Since $y=\omega[r_*-r_*(-\ic a)]$, the contour in the $y$ plane is a straight line at $\mathrm{Im}\,y=\omega\delta$.

Along this line $y$ moves from left to right. On the horizon side, far to the left of the origin, $\arg y$ is close to $\pi$. It decreases to $\pi/2$ as $y$ passes directly above the origin and tends to zero on the side leading to infinity. The contour itself is straight. It is the direction from the origin to $y$ that turns clockwise through half a circle.

In the $r$ plane we measure the angle about $r=-\ic a$. To leading order,
\[
y\simeq-\frac{\omega}{2M}(r+\ic a)^2 .
\]
The minus sign adds a constant angle of $\pi$, while the square doubles any change in angle. Thus, as $\arg y$ decreases by $\pi$, the argument of $r+\ic a$ decreases by $\pi/2$. On the branch chosen in \eqref{kerr-local-wkb}, $r+\ic a$ goes from the positive real ray to the negative imaginary ray. This quarter-turn in $r$ describes the same path as the half-turn in $y$.

Returning to the $y$ plane, we see that the argument of $-2\ic y$ runs from $\pi/2$ to $-\pi/2$. It stays within the sector $|\arg(-2\ic y)|<3\pi/2$ where the asymptotic form of $u$ holds. Thus $u$ is outgoing on both rays, as we saw for the Hermite solution in \S\ref{sec:kerr-local}.

For the incoming solution the choice of branch matters. On the horizon side, $2\ic y$ lies along the negative imaginary axis in the asymptotic limit, so we start with $\arg(2\ic y)=-\pi/2$. Following this angle continuously through the clockwise half-turn gives $-\pi/2-\pi=-3\pi/2$. On the same ray $v$ in \eqref{whittaker-uv} uses the principal argument $\pi/2$. The two arguments differ by $-2\pi$. The solution that is purely incoming on the horizon side is therefore
\beq
\phi_0(y)=W_{-\kappa,\mu}\big(2\ic y\,e^{-2\pi\ic}\big).
\label{Phi-def}
\eeq
The factor $e^{-2\pi\ic}$ records this difference between branches. The contour does not wind around either horizon.

To find the reflected wave we write $\phi_0=c_{\rm in}\,v+c_{\rm out}\,u$ on the ray leading to infinity. Using the continuation of the Whittaker functions around the origin and their relation to $M_{\kappa,\mu}$ (Appendix~\ref{app:whittaker}), we find
\beq
c_{\rm in}=e^{2\pi\ic\kappa},
\qquad
c_{\rm out}=-\frac{2\pi\ic\,e^{\ic\pi\kappa}}{\Gamma(\frac12+\kappa-\mu)\,\Gamma(\frac12+\kappa+\mu)} .
\label{alpha-beta}
\eeq
The incoming wave again passes the local region with unit modulus, as in \S\ref{sec:local}, now with the phase $e^{2\pi\ic\kappa}$. As a check, setting $\kappa=0$ reduces the Whittaker functions to $\sqrt y\,H^{(1,2)}_\mu(y)$ up to constants. In the Hankel normalization the ratio of outgoing to incoming coefficients then becomes $2\cos(\pi\mu)\,e^{\ic\pi\mu}$, as in \eqref{phi0}.

We can now match the two solutions. Near the horizon $f_-\sim e^{-\ic(\omega-m\Omega_H)r_*}$ agrees with $e^{-\ic\Theta}$ up to a constant phase. Thus $f_-\propto\psi_-^{\rm WKB}$ on the horizon side of the matching contour. By \eqref{kerr-local-wkb}, in the local region this gives
\beq
f_-\propto e^{-\ic\Theta_0}\,\mathcal N^{2\kappa}\,(-2\ic)^{\kappa}\,\phi_0 .
\eeq
On the ray leading to infinity, \eqref{alpha-beta} and \eqref{kerr-local-wkb} then give
\beq
f_-\propto\psi_-^{\rm WKB}+c_{\rm out}\,(-2\ic)^{2\kappa}\,e^{\ic\pi\kappa}\,\mathcal N^{4\kappa}\,e^{-2\ic\Theta_0}\,\psi_+^{\rm WKB}.
\label{kerr-matching}
\eeq
The coefficient of $\psi_-^{\rm WKB}$ is one in this normalization, since
\[
c_{\rm in}\,(-2\ic)^{\kappa}(2\ic)^{-\kappa}e^{-\ic\pi\kappa}=1.
\]
At infinity the two WKB waves approach $e^{\mp\ic\Lambda\pi/2}e^{\pm\ic\omega r_*}$. Dividing the outgoing coefficient by the incoming one cancels the common horizon normalization and gives a relative phase $e^{-\ic\Lambda\pi}=e^{-4\pi\ic\kappa}$. Thus
\beq
\mathcal R_{\ell m}\simeq c_{\rm out}\,2^{2\kappa}\,e^{-4\pi\ic\kappa}\,(2\ic a)^{4\kappa}\lc\frac{\omega}{2M}\rc^{2\kappa}e^{-2\ic\Theta_0}.
\label{kerr-raw}
\eeq
With $\mu=\tfrac14$, the Gamma functions in $c_{\rm out}$ combine by the duplication formula,
\beq
\Gamma\big(\tfrac14+\kappa\big)\,\Gamma\big(\tfrac34+\kappa\big)=2^{\frac12-2\kappa}\sqrt\pi\,\Gamma\big(\tfrac12+2\kappa\big)=2^{-n}\sqrt\pi\,n!,
\eeq
and \eqref{kerr-raw} becomes our result for the scalar on Kerr,
\beq
\mathcal R_{\ell m}(\omega)\simeq
-\ic\,e^{-\ic\pi(2n+1)/4}\,\frac{\sqrt{2\pi}}{n!}
\lc\frac{8a^2\omega}{M}\rc^{n+\frac12}
\exp\ls-2\ic\omega\,r_*(-\ic a)+\frac{2\ic am}{r_+-r_-}\log\frac{-\ic a-r_+}{-\ic a-r_-}\rs ,
\label{kerr-result}
\eeq
with $n=\lfloor(\ell-m)/2\rfloor$ as in \eqref{Lambda}.

The prefactor grows as $\omega^{n+1/2}$. At fixed $m$, $\ell$ enters only through $n$, so successive values of $\ell$ that give the same $n$ have the same leading amplitude. The term proportional to $am$ in the exponential contributes both a constant phase and an $m$-dependent factor in the modulus, which we give in \eqref{kerr-Phi}. With our choice of $r_*$, the phase linear in $\omega$ gives a time delay of $-2\,{\rm Re}\,r_*(-\ic a)$.

We can check the phase as well as the modulus directly in the original radial coordinate. In Appendix~\ref{app:whittaker} we follow the incoming solution of Weber's equation \eqref{kerr-weber} along the same contour in $r$. The outgoing term in \eqref{weber-connection} has coefficient $-\ic\sqrt{2\pi}/n!$. Matching to the WKB waves in $r$ gives the factor $e^{-2\ic\Theta_0}$ and the power of $\omega$ in \eqref{kerr-result}. The phase from the local matching combines with the relative phase at infinity to give
\[
e^{3\ic\pi(2n+1)/4}\,e^{-\ic\pi(2n+1)}=e^{-\ic\pi(2n+1)/4}.
\]
Thus the two turning points that approach $r=-\ic a$ give the same leading complex amplitude \eqref{kerr-result}, even though the equation for $R(r)$ is regular at this point.

The exponential decay rate in \eqref{kerr-result} follows from the imaginary part of the tortoise coordinate at $r=-\ic a$,
\beq
E(a)=2\,|{\rm Im}\,r_*(-\ic a)|=4\pi M+2a-2A_+\arctan\frac{a}{r_+}+2A_-\arctan\frac{a}{r_-}.
\label{kerr-E}
\eeq
As $a\to0$, $A_+\arctan(a/r_+)\sim a$ and $A_-\arctan(a/r_-)\to0$, so $E(0)=4\pi M=\beta_H/2$, the Schwarzschild value. At the other end of the range both $A_+$ and $A_-$ diverge, but the combination that enters $E$ stays finite,
\beq
A_+\arctan\frac{a}{r_+}-A_-\arctan\frac{a}{r_-}\;\longrightarrow\;\Big(\frac\pi2-1\Big)M\qquad(a\to M).
\eeq
Hence $E(a)\to(4+3\pi)M\approx13.42\,M$ as $a\to M$. The Hawking temperature vanishes in this limit, but the decay rate of the reflection remains finite, as in the charged case. Here we first take $\omega\to\infty$ at fixed $a<M$ and then let $a\to M$. The scalar amplitude has the same decay rate $E(a)=1/(2T_\infty)$ as the gravitational amplitude in \cite{Abedi:2026Kerr}, where the reflected energy fraction contains $e^{-\omega/T_\infty}$. For all $0<a<M$ the decay rate lies between the Schwarzschild value and half the inverse Hawking temperature of Kerr, $4\pi M<E(a)<\beta_H/2$%
\footnote{To verify the bounds, write $a=M\sin\alpha$ with $0<\alpha<\pi/2$. Then $r_\pm=M(1\pm\cos\alpha)$, $\arctan(a/r_+)=\alpha/2$ and $\arctan(a/r_-)=(\pi-\alpha)/2$, so \eqref{kerr-E} becomes
\[
E(a)=\frac{M}{\cos\alpha}\Big[\pi\,(1+3\cos\alpha)+\sin2\alpha-2\alpha\Big].
\]
Using $\beta_H/2=2\pi M(1+\cos\alpha)/\cos\alpha$, the upper bound follows from $2\alpha>\sin2\alpha$. For the lower bound, the sign of $E(a)-4\pi M$ is the sign of $\pi(1-\cos\alpha)-2\alpha+\sin2\alpha$. This expression vanishes at both endpoints and its derivative $\sin\alpha\,(\pi-4\sin\alpha)$ changes sign only once, from positive to negative.}, as used in \S\ref{sec:kerr-singular}.

Taking the imaginary part of the logarithm in \eqref{kerr-result} gives the contribution of the $am$ term to the modulus,
\beq
|\mathcal R_{\ell m}|\propto e^{\Phi_m(a)},
\qquad
\Phi_m(a)=\frac{2am}{r_+-r_-}\lc\arctan\frac{a}{r_-}-\arctan\frac{a}{r_+}\rc,
\label{kerr-Phi}
\eeq
This factor is larger for co-rotating modes than for counter-rotating modes of the same $|m|$.

Although $E(a)$ tends to its Schwarzschild value as $a\to0$, we cannot recover the Schwarzschild amplitude by setting $a=0$ in \eqref{kerr-result}. The calculation treated the {neighborhood} of $r=-\ic a$ in isolation. Its size in $r$ is of order $\sqrt{M/\omega}$, so the two critical points are resolved only when $a^2\omega/M\gg1$. For $a<M$ this also implies $a\omega\gg1$.

The same scale follows from the separation of the two singular points in $r_*$. Their imaginary parts are $-E(a)/2$ and $-(\beta_H-E(a))/2$. At small spin, \eqref{kerr-E} gives
\[
\beta_H-2E(a)=\pi a^2/M+O(a^3/M^2).
\]
The two levels are therefore separated by $\pi a^2/(2M)$ to leading order and merge at the Schwarzschild point $-\ic\beta_H/4$ as $a\to0$. The separation becomes comparable to the width $1/\omega$ of the matching region when $a^2\omega/M$ is of order one.

For $a\ll M$ there is a range of high frequencies, $1/M\ll\omega\ll M/a^2$, in which the two points are unresolved. This range disappears when $a$ is of order $M$. To follow the transition at small spin we need a local equation that includes both points. We now take $M\omega\to\infty$ with $\chi=a^2\omega/M$ fixed. To keep both points at finite distance we now scale $r$ about the origin. With $r=\sqrt{M/\omega}\,\tilde x$ they lie at $\tilde x=\pm\ic\sqrt\chi$. At fixed nonzero $\tilde x$ and $\chi>0$ we have $\Delta\simeq-2Mr$ and $\lambda\simeq2a\omega\Lambda$, and \eqref{teukolsky-radial} becomes
\beq
\frac{\diff}{\diff\tilde x}\lc\tilde x\,\frac{\diff R}{\diff\tilde x}\rc+\ls\frac{(\tilde x^2+\chi)^2}{4\tilde x}+\sqrt\chi\,\Lambda\rs R=0 .
\label{crossover-equation}
\eeq
At $\chi=0$ this is Bessel's equation of order zero in $\tilde x^2/4=-y$, as for the Schwarzschild scalar. At large $\chi$, expanding about $\tilde x=-\ic\sqrt\chi$ with $x=\tilde x+\ic\sqrt\chi$ gives Weber's equation \eqref{kerr-weber}. Thus \eqref{crossover-equation} connects the two local problems.

For $\chi>0$ the only finite singular point of \eqref{crossover-equation} is $\tilde x=0$, the limiting position of the inner horizon. The positive real axis corresponds to the region between the horizons. To reach it we continue the ingoing solution below $r=r_+$. In the overlap region it has the phase of $e^{-\ic\omega r_*}$ to leading order. Writing
\[
\vartheta=\tilde x^2/4+(\chi/2)\log\tilde x,
\]
the solution behaves as $\tilde x^{-1}e^{\ic\vartheta}$ for $\tilde x\to+\infty$. We follow it through the fourth quadrant to $\tilde x\to-\ic\infty$, the direction in which the contour leads back to the exterior. On this ray the solution behaves as
\[
\tilde x^{-1}\big(e^{\ic\vartheta}+\varsigma\,e^{-\ic\vartheta}\big).
\]
The coefficient $\varsigma$ of the reflected wave is a Stokes multiplier of \eqref{crossover-equation}. In the overlap region $\omega r_*=-\vartheta$ up to a constant whose imaginary part is $-2\pi M\omega-\pi\chi/2$. Converting the two waves back to the normalization at infinity therefore gives
\beq
|\mathcal R_{\ell m}|\,e^{4\pi M\omega}\;\longrightarrow\;F_n(\chi)=|\varsigma|\,e^{-\pi\chi},
\label{crossover-function}
\eeq
The function $F_n$ depends on the mode only through $n$. We computed it as described in Appendix~\ref{app:numerics}.

The limiting forms of $F_n$ are
\beq
F_n(\chi)\simeq2+\frac{\Gamma(\frac14)^4}{8\pi^{3/2}}\,(2n+1)\sqrt\chi\quad(\chi\to0),
\qquad
F_n(\chi)\simeq\frac{\sqrt{2\pi}}{n!}\,(8\chi)^{n+\frac12}\,e^{-\pi\chi/2}\quad(\chi\to\infty).
\label{crossover-limits}
\eeq
The first follows from the Schwarzschild amplitude and its first correction {(Table~\ref{tab:schw-coefficients})}, with $L$ replaced at leading order by $\lambda\simeq2a\omega\Lambda$. The second follows from \eqref{kerr-result} with $E(a)\simeq4\pi M+\pi a^2/(2M)$.

For $n=0$ the two effects compete. The separation constant grows like $a\omega$ and initially raises the scaled amplitude, much as a centrifugal barrier would. Once the wave resolves the two critical points the extra decay $e^{-\pi\chi/2}$ takes over. The numerical $F_0$ rises from $2$ to $3.018$ at $\chi=0.186$ and then falls, agreeing with the large-$\chi$ expression to within six percent for $\chi\ge1$ (Figure~\ref{fig:kerr}, bottom left).

At the same $M$, $\omega$ and angular labels, the ratio of the Kerr and Schwarzschild reflection moduli tends to $F_0(\chi)/2$ for $n=0$. Its maximum is $1.509$. For equal incident flux the ratio of reflected energies therefore reaches $(3.018/2)^2\simeq2.28$. The peak is in this ratio. The reflected energy in either geometry still contains the factor $e^{-8\pi M\omega}$. The effect occurs even for $m=0$, where there is no superradiance.

For $a\ll M$ there are thus three frequency scales,
\[
1/M\ll1/a\ll M/a^2 .
\]
For $1/M\ll\omega\ll1/a$ the angular functions approach spherical harmonics and the amplitude is that of \S\ref{sec:schw}. For $1/a\ll\omega\ll M/a^2$ the angular functions concentrate at the poles and the separation constant grows like $a\omega$, but the two critical points are still unresolved. The scaled amplitude then rises as in the first limit of \eqref{crossover-limits}. For $\omega\gg M/a^2$ the two critical points are resolved and the scaled amplitude falls towards the large-$\chi$ form in \eqref{crossover-limits}.

The function $F_n$ describes the last two regimes. It assumes $a\omega\gg1$, or equivalently $\chi\gg a/M$. It is the leading term of the limit $M\omega\to\infty$ at fixed $\chi$, with corrections of relative order $(M\omega)^{-1/2}=(a/M)\,\chi^{-1/2}$. We measure them in \S\ref{sec:kerr-numerics}. In \eqref{kerr-result} we instead took $\omega\to\infty$ at fixed $a/M$. The relative corrections in that expansion are of order $M/(a^2\omega)$, so the expansion is not uniform as $a\to0$.

Near extremality the two horizons approach each other and the additional scale $r_+-r_-$ enters the horizon region. We have tested \eqref{kerr-result} up to $a=0.99M$, where it works as well as at smaller spins, but we have not studied the joint limit. The value $E(M)=(4+3\pi)M$ is the limit of the exponent as $a\to M$ taken after $\omega\to\infty$. The two limits need not commute, and this result does not establish the reflection amplitude of an exactly extremal black hole at fixed frequency.
\subsection{Comparison with numerics}
\label{sec:kerr-numerics}

We obtained \eqref{kerr-result} by matching the wave near the complex
radius $r=-\ic a$. To check it, we solved the full radial equation
\eqref{teukolsky-radial} on the real axis outside the outer horizon.
At each frequency we used the eigenvalue computed from
\eqref{teukolsky-angular}. Starting with a purely ingoing wave at
$r_+$, we followed the solution out to large $r$, where the ratio of
the outgoing to the incoming amplitude gives $\mathcal R_{\rm num}$.
We denote the prediction \eqref{kerr-result} by $\mathcal R_{\rm pred}$.
Appendix~\ref{app:numerics} describes how we resolved the exponentially
small reflected wave.

To see how the prefactor depends on the angular mode, we first divide
out the exponential decay. The two slopes in Figure~\ref{fig:kerr}(a)
then have a simple interpretation. The modes $(\ell,m)=(0,0)$ and
$(1,1)$ have $n=0$, so their prefactors grow as $\omega^{1/2}$. For
$(2,0)$ and $(1,-1)$ we have $n=1$ and the growth is $\omega^{3/2}$.
The separation between curves of the same slope comes from the
$m$ dependence in \eqref{kerr-Phi}. The modes paired in \eqref{oblate-eigenvalue}
have the same $m$ and $n$ and share the same large-$a\omega$ expansion
of the angular eigenvalue.
At $a/M=0.9$ and $\omega r_s=32,64,96$ we compared the complex
amplitudes within each of the pairs $(0,0)$ and $(1,0)$, $(2,0)$ and
$(3,0)$, and $(1,-1)$ and $(2,-1)$. In every case the ratio differed
from unity by less than $4\times10^{-7}$.

Figure~\ref{fig:kerr}(b) compares the moduli directly. The ratios
approach one as the frequency increases, although the $(2,0)$ mode
converges more slowly than the monopole. We also compared the phases.
At $\omega r_s=256$ the relative error in the complex amplitude is
below $3\%$ for all four modes.

The approach to the limit is faster than one might expect from the
local equation. Its first perturbation is of order $1/\sqrt{\omega}$
and is odd in $x$. As we show in Appendix~\ref{app:whittaker}, a change
of variable removes this term without changing the connection
coefficient at this order. There is consequently no relative
$1/\sqrt{\omega}$ correction to the reflection amplitude. At fixed
$0<a<M$ we find
\beq
\frac{\mathcal R_{\rm num}}{\mathcal R_{\rm pred}}-1
=O\Big(\frac{1}{\omega r_s}\Big),
\label{kerr-relative-error}
\eeq
in agreement with the numerical test in Figure~\ref{fig:kerr-correction}.
The WKB calculation in the same appendix gives no logarithm at this
order. The first logarithmic contribution is
\beq
\frac{\mathcal R_{\rm num}}{\mathcal R_{\rm pred}}-1
\;\supset\;
\frac{(2n+1)(5n^2+5n+3)}{32}
\lc\frac{M}{a^2\omega}\rc^2\log\frac{8a^2\omega}{M}.
\label{kerr-log}
\eeq

\begin{figure}[tbp]
\centering
\includegraphics[width=0.98\textwidth]{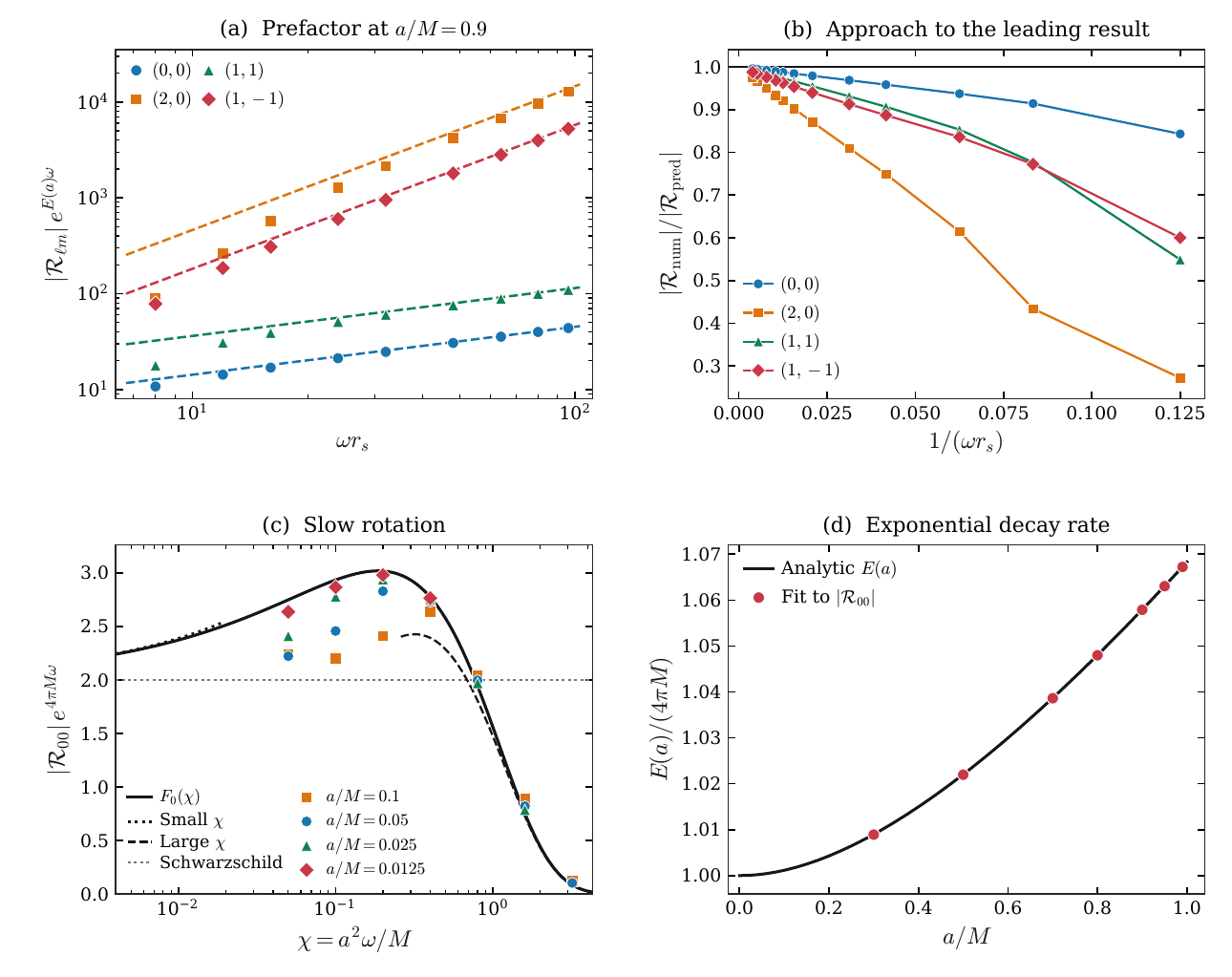}
\caption{Scalar reflection by a Kerr black hole. All numerical
scattering data come from the real exterior, with $r_s=2M$.
In (a) and (b), $a/M=0.9$ and the pairs $(\ell,m)$ give the angular
and azimuthal mode numbers. Circles denote $(0,0)$, squares $(2,0)$,
triangles $(1,1)$ and diamonds $(1,-1)$.
(a) Removing the exponential exposes the prefactor. The dashed
lines give \eqref{kerr-result}.
(b) The ratio of the numerical to the predicted modulus approaches
one towards the left, where the frequency increases.
(c) For the monopole the symbols now distinguish spins. Squares,
circles, triangles and diamonds correspond to $a/M=0.1$, $0.05$,
$0.025$ and $0.0125$, respectively. The solid curve is $F_0(\chi)$,
the dotted and dashed curves are its small- and large-$\chi$ limits,
and the horizontal line gives the Schwarzschild value.
(d) The circles give the decay rates fitted to the monopole at
$a/M=0.3,0.5,0.7,0.8,0.9,0.95,0.99$. The solid curve is \eqref{kerr-E}.}
\label{fig:kerr}
\end{figure}

For small spin the expansion at fixed $a/M$ ceases to be uniform.
In Figure~\ref{fig:kerr}(c) we therefore remove the Schwarzschild
exponential and compare the monopole with the limiting curve
$F_0(\chi)$ of \eqref{crossover-function}. At fixed $\chi=a^2\omega/M$
the points approach the curve as the spin decreases. For the smaller
spins the difference near the peak falls roughly in proportion to
$a/M$, as expected from \S\ref{sec:kerr-amplitude}. Where the curve
rises above $2$, the rotating black hole reflects more energy than
a Schwarzschild black hole of the same mass. The reflected flux
remains exponentially small in both cases.

Finally, Figure~\ref{fig:kerr}(d) tests the decay rate itself.
For the monopole we divide $|\mathcal R_{00}|$ by $\sqrt{\omega r_s}$
to remove the leading power of the frequency. The slope of the
logarithm of this quantity against $\omega$ then gives $-E(a)$ in
the high-frequency limit. The fitted rates agree with \eqref{kerr-E}
to a relative accuracy better than $10^{-4}$ at all seven spins.

\subsection{Photons and gravitons}
\label{sec:kerr-spin}

Electromagnetic and gravitational perturbations of Kerr obey Teukolsky's equation for a field of spin weight $s$, with $s=\pm1$ and $s=\pm2$ \cite{Teukolsky:1972,Teukolsky:1973}. Its radial part is
\beq
\Delta^{-s}\frac{\diff}{\diff r}\lc\Delta^{s+1}\frac{\diff R}{\diff r}\rc+\ls\frac{K^2-2\ic s(r-M)K}{\Delta}+4\ic s\omega r-\lambda\rs R=0,
\label{teukolsky-spin}
\eeq
with $\lambda={}_sA_{\ell m}+a^2\omega^2-2am\omega$, where ${}_sA_{\ell m}$ is the eigenvalue of the spin-weighted spheroidal equation. For $s=0$ this is \eqref{teukolsky-radial}. We work with $s=-|s|$. The solution that is ingoing at the horizon, $R\simeq\Delta^{|s|}e^{-\ic(\omega-m\Omega_H)r_*}$, behaves at infinity as
\beq
R\simeq Z_{\rm in}\,\frac{e^{-\ic\omega r_*}}{r}+Z_{\rm out}\,r^{2|s|-1}\,e^{\ic\omega r_*}.
\label{teukolsky-asymptotics}
\eeq
The two radial waves in \eqref{teukolsky-asymptotics} carry different fluxes for unit coefficient. We must therefore convert $Z_{\rm out}/Z_{\rm in}$ to a flux-normalized amplitude. The ratio of the reflected to the incident energy flux is $|\mathcal R_{\ell m}|^2$, with \cite{TeukolskyPress:1974}
\beq
|\mathcal R_{\ell m}|=\frac{\mathcal B_1}{4\omega^2}\left|\frac{Z_{\rm out}}{Z_{\rm in}}\right|\quad\text{for photons},
\qquad
|\mathcal R_{\ell m}|=\frac{|\mathcal C|}{16\omega^4}\left|\frac{Z_{\rm out}}{Z_{\rm in}}\right|\quad\text{for gravitons},
\label{flux-conversion}
\eeq
where $\mathcal B_1$ and $\mathcal C$ are the constants of the Teukolsky-Starobinsky identities \cite{Starobinsky:1974,TeukolskyPress:1974,Chandrasekhar}. With $\tilde\lambda=\lambda+s(s+1)$,
\begin{align}
\mathcal B_1^2&=\tilde\lambda^2+4am\omega-4a^2\omega^2,
\qquad\qquad
|\mathcal C|^2=\mathcal B_2^2+144M^2\omega^2,
\label{starobinsky-constants}\\
\mathcal B_2^2&=\big(\tilde\lambda^2+4am\omega-4a^2\omega^2\big)\big[(\tilde\lambda-2)^2+36am\omega-36a^2\omega^2\big]\nonumber\\
&\quad+(2\tilde\lambda-1)\big(96a^2\omega^2-48am\omega\big)-144a^2\omega^2 .\nonumber
\end{align}
Here $\tilde\lambda$ is the same for $s$ and $-s$, and $\mathcal B_1$ and $\mathcal B_2$ are the constants of the angular identities, which are real. These relations are exact. As a check of our use of them, for $a\to0$ they reproduce the Regge-Wheeler amplitudes of \S\ref{sec:schw}, and on the real axis they reproduce the superradiant amplification of \cite{TeukolskyPress:1974}. For the amplification of the reflected flux, $|\mathcal R_{\ell m}|^2-1$, we find a maximum of $4.4\%$ for photons with $\ell=m=1$. For gravitons with $\ell=m=2$ we find $125\%$, $133\%$ and $136\%$ at $1-a/M=10^{-4}$, $10^{-5}$ and $10^{-6}$, which approaches their value of $138\%$ at extremality.

At large $a\omega$ the spin-weighted spheroidal functions again concentrate at the poles, and $\lambda\simeq2a\omega\,(q-m)$ as in \eqref{Lambda} \cite{Breuer:1977,Casals:2005,Berti:2005gp}. The set of values of $q$ is different. Functions concentrated at $\theta=0$ have $q=2N+|m+s|+1+s$, and functions concentrated at $\theta=\pi$ have $q=2N+|m-s|+1-s$, with $N=0,1,2,\dots$ For $s=0$ the two sets coincide, which is the degeneracy of \S\ref{sec:kerr-local}. For $s\neq0$ they are shifted against each other. We keep the label $n$ of \eqref{Lambda}, defined by $q-m=2n+1$. For $s\neq0$ it can be negative. For $s=-|s|$ the levels with $n\ge\max(|s|,-m)$ then occur at both poles and are doubly degenerate. Below them, when $m>-|s|$, there are levels that occur only at $\theta=0$, with $n=-\min(m,|s|),\dots,|s|-1$. We call these levels unpaired, and the doubly degenerate ones paired. In terms of $\ell$, the unpaired levels are the lowest modes, $\max(|s|,m)\le\ell\le m+2|s|-1$, with $n=\ell-m-|s|$. For $m\ge|s|$ there are $2|s|$ of them. On the paired levels $n=\lfloor(\ell-m)/2\rfloor$, as for the scalar.

The radial problem is solved as for the scalar. Near $r=-\ic a$ the function $\Delta^{(s+1)/2}R$ obeys Weber's equation \eqref{kerr-weber} with $\Lambda$ replaced by $q-m-2s$. The term $4\ic s\omega r$ in \eqref{teukolsky-spin} is as large as $\lambda$ there, and it shifts the index. For $s=-|s|$ the index of the local problem is therefore $n+|s|$ in place of $n$, and it is a non-negative integer for every mode. Away from the local region the two WKB waves are $(r^2+a^2)^{-s-1/2}e^{\ic\Theta}$ and $\Delta^{-s}(r^2+a^2)^{s-1/2}e^{-\ic\Theta}$, with $\Theta$ as in \eqref{kerr-wkb} and $\Lambda=q-m$. They match \eqref{teukolsky-asymptotics} at infinity, and at $r=-\ic a$ their extra powers of $r^2+a^2$ and $\Delta$ give a constant factor (Appendix~\ref{app:whittaker}). The result is
\beq
\frac{Z_{\rm out}}{Z_{\rm in}}\simeq\lc\frac{\ic M}{8a^3}\rc^{|s|}\,\mathcal K_{n+|s|,\,m}(\omega),
\label{kerr-spin-radial}
\eeq
where $\mathcal K_{n,m}(\omega)$ denotes the right side of \eqref{kerr-result}, regarded as a function of the two integers $n$ and $m$.

It remains to convert \eqref{kerr-spin-radial} into the modulus of the reflection amplitude. On the paired levels we insert $\lambda\simeq2a\omega(2n+1)$ into \eqref{starobinsky-constants}, which gives
\[
\mathcal B_1\simeq4a\omega\sqrt{n(n+1)},
\qquad
\mathcal B_2\simeq16a^2\omega^2\sqrt{(n-1)n(n+1)(n+2)} .
\]
Then \eqref{flux-conversion} becomes, for both spins,
\beq
|\mathcal R_{\ell m}|\simeq\sqrt{\frac{2\pi}{(n+|s|)!\,(n-|s|)!}}\ \lc\frac{8a^2\omega}{M}\rc^{n+\frac12}e^{-E(a)\,\omega+\Phi_m(a)},
\qquad n\ge\max(|s|,-m),
\label{kerr-spin-paired}
\eeq
with $E(a)$ and $\Phi_m(a)$ as in \eqref{kerr-E} and \eqref{kerr-Phi}. For $s=0$ this is the modulus of \eqref{kerr-result}. These modes are therefore reflected like the scalar, with the same exponent and the same power of $\omega$, and the spin enters only through the factorials. The two factorials come from the two signs of the spin weight. The identities behind \eqref{flux-conversion} also imply that $|\mathcal R_{\ell m}|^2$ is the product of the ratios $|Z_{\rm out}/Z_{\rm in}|$ of the equations with $s=-|s|$ and with $s=+|s|$ \cite{TeukolskyPress:1974}, and the local problems of the two have the indices $n+|s|$ and $n-|s|$.

For the unpaired levels $n-|s|$ is a negative integer. The Stokes coefficient of the equation with $s=+|s|$, which is proportional to $1/\Gamma(n-|s|+1)$, then vanishes, and so do the leading terms of $\mathcal B_1$ and $\mathcal B_2$. A vanishing leading term does not by itself make the reflection exponentially smaller, since a correction of relative order $1/\omega$ could take over. The outcome depends on the size of the angular constants, which we determine from the equation with $s=-|s|$, whose local problem is regular.

For photons there are at most two unpaired levels, $n=-1$ and $n=0$, and on them $\mathcal B_1$ is exponentially small. That it falls faster than any power of $a\omega$ was shown for particular modes in \cite{CasalsTeixeira:2021}, together with numerical evidence for an exponential. Its size can be found as follows. For $\mathcal B_1=0$ the angular equation has an elementary solution, which is regular at $\theta=0$ but not at $\theta=\pi$. The eigenfunction differs from it only near $\theta=\pi$, where both are smaller than at $\theta=0$ by a factor of order $e^{-2a\omega}$, and a Wronskian argument (Appendix~\ref{app:whittaker}) gives
\beq
\mathcal B_1\simeq\frac{(4a\omega)^{m+2n+2}}{(m+n)!}\;e^{-2a\omega},
\qquad n=-1,\,0 .
\label{B1-unpaired}
\eeq
With \eqref{flux-conversion} and \eqref{kerr-spin-radial},
\beq
|\mathcal R_{\ell m}|\simeq\frac{\sqrt{2\pi}}{(m+n)!}\,(4a\omega)^{m+2n+1}\lc\frac{8a^2\omega}{M}\rc^{n+\frac12}e^{-[E(a)+2a]\,\omega+\Phi_m(a)},
\qquad n=-1,\,0 .
\label{kerr-photon-unpaired}
\eeq
These are the photon modes $\ell=m$ and $\ell=m+1$, with $\ell\ge1$ and $m\ge0$. Their decay rate is $E(a)+2a$, which is larger than that of all other modes.

For gravitons the leading terms of $\mathcal B_2$ cancel on the unpaired levels as well, and for some of these modes $\mathcal B_2$ is known to fall faster than any power of $a\omega$ \cite{CasalsTeixeira:2021}. The argument used for photons carries over. At $\mathcal B_2=0$ the angular equation with $s=-2$ again has an elementary solution, in which the linear factor of the photon case is replaced by a cubic polynomial in $\cos\theta$, and the same Wronskian argument (Appendix~\ref{app:whittaker}) gives
\beq
\mathcal B_2\simeq\frac{(1-n)!}{(m+n)!}\,(4a\omega)^{m+2n+3}\,e^{-2a\omega},
\qquad n=-2,\dots,1.
\label{B2-unpaired}
\eeq
We compared this with the exact constant for all sixteen unpaired modes with $\ell\le5$. The ratio of the exact constant to \eqref{B2-unpaired} approaches one like $1/(a\omega)$. It lies between $0.83$ and $1.01$ at $a\omega=64$, and between $0.91$ and $1.004$ at $a\omega=128$. The reflection amplitude needs much less, namely $\mathcal B_2\ll12M\omega$. The second term of $|\mathcal C|^2$ in \eqref{starobinsky-constants} does not depend on the angular function, so $|\mathcal C|\simeq12M\omega$ and
\beq
|\mathcal R_{\ell m}|\simeq\frac{6\sqrt{2\pi}}{(n+2)!}\lc\frac{8a^2\omega}{M}\rc^{n-\frac12}e^{-E(a)\,\omega+\Phi_m(a)},
\qquad n=-2,\dots,1 .
\label{kerr-graviton-unpaired}
\eeq
The exponent is that of the other modes, and the power of $\omega$ is $n-\tfrac12$ instead of $n+\tfrac12$. For the quadrupole, $\ell=2$, the modes with $m=2,1,0,-1$ are unpaired, with $n=-2,-1,0,1$, and the mode with $m=-2$ is paired, with $n=2$. Their amplitudes are proportional to $\omega^{-5/2}$, $\omega^{-3/2}$, $\omega^{-1/2}$, $\omega^{1/2}$ and $\omega^{5/2}$, times exponentials with the same decay rate.

For $\ell=m\ge2$ we have $n=-2$. Squaring \eqref{kerr-graviton-unpaired} gives the reflected energy fraction
\[
 |\mathcal R_{\ell\ell}|^2\simeq
 \frac{9\pi}{4096}\left(\frac{M}{a}\right)^{10}(M\omega)^{-5}
 e^{-2E(a)\omega+2\Phi_\ell(a)},
\]
in agreement with eq.~(6) and the expression following it in \cite{Abedi:2026Kerr}. This expression applies for $a^2\omega/M\gg1$, where $(M/a)^{10}(M\omega)^{-5}=(a^2\omega/M)^{-5}\ll1$. The comparison concerns the energy fraction and does not determine the phase of \eqref{kerr-spin-radial}.

These results can be read in terms of helicity. At infinity the incoming wave is carried by the component of spin weight $+|s|$ and the outgoing wave by the component of spin weight $-|s|$, and their angular functions are mirror images of each other, ${}_{+|s|}S_{\ell m}(\theta)\propto{}_{-|s|}S_{\ell m}(\pi-\theta)$. On a paired level both are present at both poles. On an unpaired level the incoming wave arrives near $\theta=\pi$, and an outgoing wave of the same helicity leaves near $\theta=0$. If a wave of the same helicity came back along the axis on which it arrived, its spin along the axis would be reversed, and its orbital angular momentum about the axis would have to change by $2|s|$ units. On an unpaired level there is no such state with the same separation constant. A photon keeps its helicity, so the reflected photon leaves from the opposite pole, and the factor $e^{-2a\omega}=\exp\big(-\int_0^\pi a\omega\sin\theta\,\diff\theta\big)$ in \eqref{B1-unpaired} comes from the overlap through the region where the angular function is evanescent.

A graviton can also reverse its helicity, and the partial-wave amplitudes show how. The two parity combinations of a gravitational mode $(\ell,m)$, which for $a=0$ are the polar and the axial perturbations, are reflected with the amplitudes \cite{Chandrasekhar,Dolan:2008}
\beq
\mathcal R^{(\pm)}_{\ell m}\;\propto\;\frac{\mathcal B_2\pm12\,\ic M\omega}{16\,\omega^4}\;\frac{Z_{\rm out}}{Z_{\rm in}},
\label{parity-amplitudes}
\eeq
with a common factor of unit modulus that depends only on how the two parity states and $r_*$ are normalized \cite[eq.~(30)]{Dolan:2008}. Both amplitudes have the modulus \eqref{flux-conversion}. At $a=0$, where $\mathcal B_2=L(L-2)$, the ratio of the two is the Chandrasekhar relation \eqref{Chandrasekhar-relation}, with the upper sign for the polar perturbations. A wave of definite helicity is the sum or the difference of the two parity states. It is therefore reflected partly with the same helicity, with an amplitude proportional to $\mathcal B_2$, and partly with the opposite helicity, with an amplitude proportional to $12M\omega$, and the reflected flux is shared between the two in the ratio $\mathcal B_2^2:144M^2\omega^2$. This is why $|\mathcal C|^2$ in \eqref{starobinsky-constants} is a sum of two squares. For a circularly polarized plane wave incident along the rotation axis only $|m|=2$ contributes, and these two amplitudes are the reflected parts of the partial-wave terms in the helicity-conserving and the helicity-reversing scattering amplitudes \cite{Dolan:2008}. The helicity-conserving terms also subtract the incident wave, a subtraction that cancels in the helicity-reversing ones. In these sums the helicity-conserving term of the mode $\ell$ carries the angular factor ${}_{-2}S_{\ell2}(0)\,{}_{-2}S_{\ell2}(\theta)$, and the helicity-reversing term the factor ${}_{-2}S_{\ell2}(0)\,{}_{-2}S_{\ell2}(\pi-\theta)$, where $\theta=0$ is the forward direction (the incident wave arrives from $\theta=\pi$).

The same amplitudes connect the Kerr results to Schwarzschild. Photons have no analogue of the term $12\ic M\omega$, and on Schwarzschild their two parities obey the same equation, so a reflected photon always keeps its helicity. For gravitons on Schwarzschild $\mathcal B_2=L(L-2)$, and by \eqref{parity-amplitudes} the parts that keep and reverse the helicity are in the ratio $L(L-2):6\omega r_s$ at every frequency. At high frequency the reflected graviton therefore has the reversed helicity, which is why the axial and polar coefficients in \eqref{intro-schw} are opposite. Since the reflection itself has modulus $2e^{-\beta_H\omega/2}$ at leading order, the part that keeps the helicity, $\tfrac12(\mathcal R^Z_\ell+\mathcal R^{RW}_\ell)$, has modulus $L(L-2)\,e^{-\beta_H\omega/2}/(3\omega r_s)$, which is smaller even than the Maxwell amplitude \eqref{result-Maxwell}. On a paired level of Kerr, $\mathcal B_2/(12M\omega)\simeq\tfrac43(a^2\omega/M)\sqrt{(n-1)n(n+1)(n+2)}$ is large, and the reflected graviton mostly keeps its helicity. On an unpaired level $\mathcal B_2$ is negligible, and the reflected graviton has the reversed helicity, as on Schwarzschild. On these levels ${}_{-2}S_{\ell2}$ is concentrated near $\theta=0$, so this part of the amplitude is concentrated near $\theta=\pi$. The graviton comes back along the axis on which it arrived, without crossing between the poles, at the cost of one power of $a^2\omega/M$. The part that keeps its helicity goes out near $\theta=0$, and by \eqref{B2-unpaired} it is suppressed by the same factor $e^{-2a\omega}$ as for photons. These are statements about single partial waves. In the scattering of a plane wave of high frequency they are hidden under the partial waves that are not captured, as for Schwarzschild.

\begin{table}[tbp]
\centering
\begin{tabular}{|c|c|c|c|ccc|}
\hline
field & $(\ell,m)$ & $n$ & formula & $\omega r_s=32$ & $64$ & $128$ \\
\hline
photon & $(1,1)$ & $-1$ & \eqref{kerr-photon-unpaired} & $1.041$ & $1.020$ & $1.010$ \\
photon & $(2,2)$ & $-1$ & \eqref{kerr-photon-unpaired} & $1.082$ & $1.038$ & $1.019$ \\
photon & $(1,0)$ & $0$ & \eqref{kerr-photon-unpaired} & $0.967$ & $0.984$ & $0.992$ \\
photon & $(2,1)$ & $0$ & \eqref{kerr-photon-unpaired} & $0.865$ & $0.932$ & $0.966$ \\
photon & $(1,-1)$ & $1$ & \eqref{kerr-spin-paired} & $0.926$ & $0.961$ & $0.980$ \\
photon & $(2,0)$ & $1$ & \eqref{kerr-spin-paired} & $0.823$ & $0.910$ & $0.954$ \\
\hline
graviton & $(2,2)$ & $-2$ & \eqref{kerr-graviton-unpaired} & $1.122$ & $1.057$ & $1.028$ \\
graviton & $(3,3)$ & $-2$ & \eqref{kerr-graviton-unpaired} & $1.349$ & $1.156$ & $1.074$ \\
graviton & $(2,1)$ & $-1$ & \eqref{kerr-graviton-unpaired} & $1.120$ & $1.057$ & $1.028$ \\
graviton & $(2,0)$ & $0$ & \eqref{kerr-graviton-unpaired} & $1.072$ & $1.036$ & $1.018$ \\
graviton & $(2,-1)$ & $1$ & \eqref{kerr-graviton-unpaired} & $1.005$ & $1.002$ & $1.001$ \\
graviton & $(2,-2)$ & $2$ & \eqref{kerr-spin-paired} & $0.897$ & $0.943$ & $0.970$ \\
\hline
\end{tabular}
\caption{For photons and gravitons on Kerr at $a=0.9M$ we give the ratio of the numerical $|\mathcal R_{\ell m}|$ to the formula indicated, in units $r_s=2M=1$. For each field the unpaired modes come first. The real-axis results are stable in the digits shown under the changes of precision, matching radius and angular basis described in Appendix~\ref{app:numerics}.}
\label{tab:kerr-spin}
\end{table}

Table~\ref{tab:kerr-spin} compares the flux-normalized moduli with numerical solutions of \eqref{teukolsky-spin} at $a=0.9M$. The ratio $Z_{\rm out}/Z_{\rm in}$ was computed on the real axis outside the outer horizon, as in \S\ref{sec:kerr-numerics}, and it agrees with \eqref{kerr-spin-radial} in modulus and phase, up to corrections of order $1/\omega$. We evaluated \eqref{starobinsky-constants} with spheroidal eigenvalues computed in multiple precision because on the unpaired levels $\mathcal B_1^2$ is a difference of terms that cancel down to $e^{-4a\omega}$. In all cases the ratio in the table approaches one linearly in $1/\omega$. 

At $\omega r_s=64$ the unpaired photon mode $(1,1)$ has $|\mathcal R|\approx10^{-210}$, against $10^{-181}$ for the paired mode $(1,-1)$, and most of the difference is the factor $e^{-2a\omega}\approx10^{-25}$. We repeated the comparison for six of these modes at $a=0.5M$, with the same outcome. For $a^2\omega/M\gg1$ the paired photon modes have a nonzero leading coefficient. Their Schwarzschild limit lies outside this regime.

\section{Generalizations}
\label{sec:charged}

We can use the same matching argument when the singularity at $r=0$ is timelike. We first work out the reflection of {an} uncharged scalar on Reissner-Nordstr\"om and then ask which properties of a power-law singularity determine the local coefficient.

\subsection{Reissner-Nordstr\"om}
\label{sec:RN}

The Reissner-Nordstr\"om black hole of mass $M$ and charge $0<Q<M$ has $f=1-2M/r+Q^2/r^2$, two horizons $r_\pm$, and a timelike singularity at $r=0$. Near the singularity $f\simeq Q^2/r^2$, so that $z=r_*-r_{*,s}\simeq r^3/(3Q^2)$, and the potential of a massless scalar is $V\simeq-2/(9z^2)$ (Appendix~\ref{app:corrections}). The index is therefore $\nu=1/6$, in place of $\nu=0$ for Schwarzschild. The same scalar index appears in the calculation of highly damped quasinormal modes in \cite{MotlNeitzke}, where $j=2\nu=1/3$. For the coupled electromagnetic and gravitational perturbations, see also the phase-integral analysis of \cite{AnderssonHowls:2004}. We normalize the tortoise coordinate as $r_*=r+B_+\log(r/r_+-1)-B_-\log(r/r_--1)$, with $B_\pm=r_\pm^2/(r_+-r_-)$ and no additive constant, as in \eqref{RW-equation}. Passing below both horizons gives $\log(-1-\ic 0)=-\ic\pi$ in each logarithm at $r=0$, so $r_{*,s}=-\ic\pi(B_+-B_-)=-2\pi\ic M$. 

Since $z\propto r^3$, the half-turn of \S\ref{sec:local} is a sixth of a turn in the $r$ plane. The level curve $\mathrm{Im}\,r_*=-2\pi M$ leaves $r_+$ into the lower half plane, where $\diff r_*/\diff r=r^2/[(r-r_+)(r-r_-)]$ has no zeros. It avoids the interval between the horizons, where $\mathrm{Im}\,r_*=-\pi B_+<-2\pi M$. It approaches $r=0$ along $\arg r=-\pi/3$ and leaves along $\arg r=-2\pi/3$ towards infinity. The real region $0<r<r_-$ lies on the other side of the cut. Matching the Bessel solutions as in \S\ref{sec:local} gives
\beq
\mathcal R_\ell(\omega)\simeq-\ic\sqrt3\;e^{-4\pi M\omega}\ls1+\frac{\Gamma(\frac13)^5}{2^{5/3}\,3^{1/3}\,\pi^2}\lc\frac L2+\frac15-\frac{M^2}{20\,Q^2}\rc\frac{1}{(Q\omega)^{2/3}}+\dots\rs .
\label{RN-result}
\eeq
The leading coefficient $-2\ic\cos(\pi/6)$ reflects the change in the local index. The decay rate remains independent of charge as $Q$ approaches $M$. The exponent was found in the Born approximation in \cite{Basha:2018pvt}, and the coefficient and the correction are new. The correction is computed as for Schwarzschild (Appendix~\ref{app:corrections}). The term of relative order $r$ in the local potential cancels, so the correction starts at order $\omega^{-2/3}$. The holographic counterpart, for charged black branes in AdS, is studied in \cite{Chakravarty:2026fdm}.

The expansion requires $\omega\gg M^3/Q^4$, so that the charge term dominates $f$ over the local region $r\lesssim(Q^2/\omega)^{1/3}$. Equation~\eqref{RN-result} thus breaks down as $Q\to0$ at fixed frequency. For a small charge there is a range $1/M\ll\omega\ll M^3/Q^4$ in which the amplitude is still the Schwarzschild one. We expect the two to be connected by a function of $Q^4\omega/M^3$, as for slow rotation, but we have not computed it. We also take $\omega\to\infty$ at fixed $Q<M$ before letting $Q\to M$. At extremality the two horizons coalesce and the tortoise coordinate develops a pole, so this calculation does not establish uniformity in that limit. As for Kerr, the subextremal black hole has two horizons, and \eqref{RN-result} is the single reflection only.

We checked \eqref{RN-result} against numerical solutions of the exterior problem. For $Q=0.8M$ and $\ell=0$ we find $e^{4\pi M\omega}\mathcal R_0=-0.013-1.854\,\ic$, $-0.003-1.779\,\ic$ and $-0.001-1.751\,\ic$ at $\omega r_s=32$, $128$ and $512$, with $r_s=2M$, where \eqref{RN-result} gives $-1.850\,\ic$, $-1.779\,\ic$ and $-1.751\,\ic$. The small real part comes from a phase of order $1/\omega$, which \eqref{RN-result} does not contain. The difference between the scaled numerical modulus and $\sqrt3$ approaches the correction in \eqref{RN-result} for $\ell=0,1,2$ and for $Q/M=0.8$, $0.95$ and $0.999$. At $\omega r_s=512$ their ratio is between $1.004$ and $1.005$ for $\ell=0$, $1.04$ for $\ell=1$ and $1.11$ for $\ell=2$, and in each case it decreases with the frequency.

At fixed $0<Q<M$ and $\omega\gg M^3/Q^4$, the first correction to $e^{4\pi M\omega}|\mathcal R_\ell|$ changes sign at $Q/M=1/\sqrt{10L+4}$. Below this charge the scaled modulus approaches $\sqrt3$ from below. At larger charges it approaches $\sqrt3$ from above.

For the monopole the cancellation occurs at $Q=M/2$. The cubic term in \eqref{RN-local} vanishes there as well, so the first possible correction to $e^{4\pi M\omega}|\mathcal R_0|$ is of order $(\omega r_s)^{-4/3}$. The exterior WKB phase leaves the modulus unchanged. At this charge $\int_{r}^{\infty}(V/f)\,\diff r=M/r^2-2Q^2/(3r^3)=-2/(9z)-4/(3M)+o(1)$ as $z\to0$. The first term is already included in the local solution, leaving the finite part $-4/(3M)$ in the phase integral. Hence $(\omega r_s)\,\mathrm{Re}(e^{4\pi M\omega}\mathcal R_0)\to 8/\sqrt3\simeq4.619$. At $\omega r_s=128,256,512,1024$ we find $4.92$, $4.69$, $4.64$ and $4.62$, respectively.

\subsection{Kasner singularities}
\label{sec:kasner}

For a power-law singularity the index $\nu$ of the local potential is fixed by its Kasner exponents. Consider a minimally coupled scalar and a metric $-f\,\diff t^2+\diff r^2/f+R^2\diff\Sigma_{D-2}^2$ whose singularity is of Kasner form, $|f|\propto\tau^{2p_t}$ and $R\propto\tau^{p_x}$, where $\tau$ is the proper time, or the proper distance, to the singularity. For $p_t<1$, which puts the singularity at a finite value of $r_*$, and $p_x<1$, which makes the angular term subleading, we have $|z|\propto\tau^{1-p_t}$ and $R^{(D-2)/2}\propto |z|^p$ with $p=(D-2)p_x/[2(1-p_t)]$. The radial potential contains $(R^{(D-2)/2})^{\prime\prime}/R^{(D-2)/2}\simeq p(p-1)/z^2$, with primes denoting derivatives in $r_*$. Hence $\nu=|p-\tfrac12|=|1-p_t-(D-2)p_x|/(2|1-p_t|)$. Schwarzschild has $p_t=-1/3$ and $p_x=2/3$, which gives $\nu=0$, and Reissner-Nordstr\"om has $p_t=-1/2$ and $p_x=1/2$, which gives $\nu=1/6$.

The index vanishes when $p_t+(D-2)p_x=1$, the first Kasner condition \cite{Kasner:1921}, and then the local reflection coefficient of the scalar is $-2\ic$. The condition holds for vacuum singularities, but also when a minimally coupled scalar field is present at the singularity, as in the Kasner interiors of hairy black holes \cite{Frenkel:2020,Ceplak:2026,Hartnoll:2026}, because the scalar only changes the second Kasner condition. The leading coefficient therefore depends on only one combination of the exponents. The same value occurs for different matter contents, and a coefficient $-2\ic$ is not evidence that matter is absent. For matter that violates the first condition, such as the Maxwell field of the charged black hole with $p_t+2p_x=1/2$, the coefficient differs from $-2\ic$, unless $\nu$ happens to be an even integer.

The exponents also enter the corrections. A correction of relative order $\tau^{\alpha}$ in the local potential enters the scaled equation at order $\omega^{-\alpha/(1-p_t)}$ for fixed $y$. Whether it contributes to reflection at this order depends on the connection coefficient. When present, the angular term gives $\alpha=2(1-p_x)$. For Schwarzschild this is $\alpha=2/3$, which gives the power $\omega^{-1/2}$ of \eqref{intro-schw}, and for Reissner-Nordstr\"om it is $\alpha=1$, which gives the power $\omega^{-2/3}$ of \eqref{RN-result}.

These statements are conditional, because the exterior amplitude sees only the analytic continuation of the exterior equation. They assume that this continuation is the geometry at the singularity, that the field obeys the minimally coupled wave equation there, and that no other term of the equation competes with those kept. Under these assumptions the exterior amplitude depends on the exponents of the singularity in the way just described, which is in the spirit of recent work in AdS \cite{Ceplak:2026,Hartnoll:2026}. The phase with which the coefficient enters the amplitude depends on the global form of $r_*$. Kerr does not fit this pattern. Its radial reflection comes from the neighborhood of a critical point of the tortoise map, where the index is $\tfrac14$ for every field, and its coefficient carries a power of $\omega$, which is positive for the scalar and on the paired levels. On the unpaired levels the power is negative only for the photon mode $(\ell,m)=(1,1)$ and for gravitons with $n=-2,-1,0$.

\section{Discussion}
\label{sec:discussion}

A distant observer can determine the reflection amplitude of a black hole by
sending in a wave and measuring the fraction that returns, together with its
phase. At high frequencies, geometric optics predicts that a wave of fixed
angular momentum falls into the black hole. We computed the exponentially
small amplitude of the wave that returns by analytically continuing the
exterior solution.

For Schwarzschild, the exponential suppression of reflection is determined
by the distance to the curvature singularity in the complex tortoise plane.
The coefficient multiplying this exponential depends on the {behavior} of
the wave equation near the singularity. The distinction between these two
contributions is particularly clear when comparing Schwarzschild and
Reissner-Nordstr\"om black holes of the same mass. For an uncharged scalar,
the reflection amplitude in both cases decays as $e^{-4\pi M\omega}$,
despite their different Hawking temperatures and interior geometries.
The leading prefactor, however, changes from $2$ to $\sqrt{3}$ in modulus.
More generally, for the class of Kasner singularities considered in
\S\ref{sec:kasner}, this coefficient depends on a particular combination
of the Kasner exponents. Different singularities can therefore give the
same leading coefficient. It would be interesting to determine how much
more of the geometry can be recovered from the frequency and angular
dependence of the subleading corrections.

Rotation changes this picture. For Kerr, the relevant point lies at a
complex radius where the analytically continued curvature singularity
meets the rotation axis. Its position determines the exponential
suppression, while the angular eigenvalue enters the leading local
equation and gives rise to a frequency-dependent prefactor. One
consequence is that the high-frequency decay rate remains finite as we
approach extremality, even though the Hawking temperature vanishes.
The dependence on rotation is also more subtle than the asymptotic
decay rate alone would suggest. At small rotation, a Kerr black hole can
reflect more energy than a Schwarzschild black hole of the same mass
before the faster exponential decay takes over.

Throughout this work we have obtained the reflection amplitude by
analytically continuing the exterior wave equation. The agreement with
numerical solutions of the exterior scattering problem illustrates how
information about the continued geometry is encoded in an observable at
infinity. There is an important qualification to this interpretation.
Two black holes with identical exterior scattering problems would give
identical reflection amplitudes, irrespective of how their interiors
differ. The sensitivity to the singularity arises through the analytic
continuation of the exterior equation. Since reflection is exponentially
suppressed, even small corrections to this equation can have a large
relative effect on the reflected wave.

String theory provides an interesting setting in which to investigate
this sensitivity. For the two-dimensional black hole, the exact reflection
amplitude is known, including effects nonperturbative in $\alpha'$.
These effects introduce a phase that grows faster than linearly with
the energy \cite{Giveon:2015cma}. Reconstructing the effective
potential from the reflection amplitude suggests substantial modifications
to the geometry just behind the horizon \cite{BenIsrael:2017,Itzhaki:2018}.
The smoothing of a bouncing singularity in a thermal two-point function
was studied in \cite{Dodelson:2025}. For near-extremal NS5-branes,
finite string length resolves the corresponding singularity in the
analytically continued time-domain reflection amplitude
\cite{Buric:2026}. An interesting
question is how such a resolution would manifest itself in the frequency
dependence of the reflected wave in higher dimensions. In particular,
would it change the exponential suppression, the local reflection
coefficient, or both?

A complementary way to explore the geometry is to vary the angular
momentum of the incident wave. For Schwarzschild, increasing the angular
momentum at fixed large frequency moves the relevant turning point away
from the singularity and towards the photon sphere. This provides a
continuous connection between the regime studied here and the more
familiar scattering of rays near unstable photon orbits. Extending this
analysis to Kerr would allow us to follow how different regions of the
complexified geometry contribute to scattering as we vary the direction
and impact parameter of the incident wave. Two other limits deserve
further study. The first is scattering directly from an extremal black
hole, since we have taken the high-frequency limit before the extremal
limit. The second is the limit of slow rotation for photons and gravitons,
where the Kerr results must recover the distinct high-frequency {behavior}
of the Schwarzschild fields.

Finally, our calculation raises a question about the extent to which
the leading reflection determines the full scattering amplitude. For
Schwarzschild, the imaginary periodicity of the potential allows us to
relate successive images of the singularity. For Kerr and
Reissner-Nordstr\"om, the presence of an inner horizon obstructs this
construction. A wave that is purely ingoing at the outer horizon
generally becomes a superposition of two waves near the inner horizon.
Continuing around the inner horizon multiplies these waves by different
factors, and successive contributions can no longer be related by a
common multiplicative factor \cite{Castro:2013}. We have computed the
contribution from the contour connected to the exterior. Establishing
the relative importance of the remaining contours requires further
control of the analytically continued solutions.

A related question concerns the connection between high-frequency
reflection and highly damped quasinormal modes. For Schwarzschild, the
same local wave equation that determines the leading reflection
coefficient also enters the calculation of the asymptotic quasinormal
frequencies \cite{MotlNeitzke}. The two calculations probe different
directions in the complex frequency plane
\cite{Neitzke:2003,Harmark:2007,KeshetNeitzke:2008,Keshet:2012}.%
\footnote{For analytic solutions of the radial equation, see
Refs.~\cite{Mano:1996,Bonelli:2021,Bautista:2023}.}
Understanding how one passes between these regimes may provide a common
description of scattering and black hole resonances, and clarify which
features of both observables can be traced to the same underlying geometry.

\section*{Acknowledgements}
We thank Nima Afkhami-Jeddi, Simon Caron-Huot, Miguel Correia, Matthew Dodelson, Alex Maloney, Shivam Kumar Sharma, and Yoav Zigdon for helpful discussions. We utilized Claude, ChatGPT and Google Antigravity for assistance with numerics and writing. JC is presently supported by J.~Cotler's Alfred P.~Sloan Research Fellowship, and was earlier supported by the Natural Sciences and Engineering Research Council of Canada (NSERC) and the Canada Research Chair program, reference number CRC-2022-00421. DJ is supported by the Simons Collaboration for Celestial Holography.

\appendix

\section{The Born approximation}
\label{app:born}

In this appendix we spell out the first-order form of \eqref{image-formula}, which is the argument of \cite{Basha:2018pvt}, and use it to explain which of their results agree with ours and why.

The solution that falls into the horizon obeys the integral equation
\beq
f_-(r_*)=e^{-\ic\omega r_*}+\int_{-\infty}^{r_*}\diff r_*'\,\frac{\sin\omega(r_*-r_*')}{\omega}\,V(r_*')\,f_-(r_*') .
\eeq
Replacing $f_-$ by $e^{-\ic\omega r_*'}$ inside the integral and reading off the coefficients of $e^{\mp\ic\omega r_*}$ at $r_*\to\infty$ gives $A^{\rm Born}_{\rm out}$ in \eqref{Born-identity}, together with
\beq
A^{\rm Born}_{\rm in}=1-\frac{1}{2\ic\omega}\int_{-\infty}^{\infty}V\,\diff r_* .
\eeq
Hence at this order $\mathcal R_\ell=A_{\rm out}+O(V^2)$, and the distinction between $A_{\rm out}$ and $\mathcal R_\ell$ made in \S\ref{sec:identity} does not arise yet.

The second relation in \eqref{Born-identity} is eq.~(2.10) of \cite{Basha:2018pvt}. To obtain it, integrate $V e^{-2\ic\omega r_*}$ around the boundary of the strip of Figure~\ref{fig:strip}, cut off at ${\rm Re}\,r_*=\pm X$ with $X\to\infty$. The vertical sides do not contribute, because $V$ vanishes at both ends. On the lower side $V(r_*-\ic\beta_H/2)=V(r_*)$, so the integrand is the one on the real axis times $e^{-2\ic\omega(-\ic\beta_H/2)}=e^{-\beta_H\omega}$. Only the clockwise integral around the singular point and its cut remains. The only property of the solution used here is that the free wave $e^{-\ic\omega r_*}$ is multiplied by $e^{\beta_H\omega/2}$ under the shift $r_*\to r_*+\ic\beta_H/2$. This is the first-order form of the image relation \eqref{image}. The exact identity needs the same relation for the full solution, and that follows from the horizon boundary condition alone. So \eqref{Born-identity} is \eqref{image-formula} at first order in the potential.

The images can also be seen directly. If the real axis is pushed further down, instead of being mapped back by the periodicity, the contour picks up the singular point and all its images $r_{*,s}-\ic k\beta_H/2$. Near each of them $V\simeq-g/z^2$, and the $k$-th one contributes $-2\pi\ic g\,e^{-2\ic\omega r_{*,s}}\,e^{-k\beta_H\omega}$. The sum over $k$ is the factor $1/(1-e^{-\beta_H\omega})$ in \eqref{Born-identity}, and keeping its first term gives \eqref{Born-leading}, the leading Born estimate of \cite{Basha:2018pvt}.

The first relation in \eqref{Born-identity} can also be written in time. With the convention \eqref{time-domain-def},
\beq
\del_t\widetilde{\mathcal R}^{\rm Born}_\ell(t)=-\frac14\,V\Big(r_*=-\frac t2\Big).
\label{Born-time}
\eeq
At this order the time derivative of the response samples the potential at $r_*=-t/2$. The cuts of the potential therefore map to cuts of $\widetilde{\mathcal R}_\ell(t)$ starting at $t=\pm\ic(2k+1)\beta_H/2$ for $k=0,1,\ldots$ and running to $\mathrm{Re}\,t\to-\infty$, as in Figure~\ref{fig:images}(b).

On the P\"oschl-Teller barrier of \S\ref{sec:images} every step is explicit. The Born integral is elementary,
\beq
A^{\rm Born}_{\rm out}=-\frac{\ic\pi U_0}{\sinh\pi\omega}=\frac{-2\pi\ic\,U_0\,e^{-\pi\omega}}{1-e^{-2\pi\omega}},
\label{PT-Born}
\eeq
and the double pole at $r_*=-\ic\pi/2-\ic\pi k$ gives the term with $e^{-(2k+1)\pi\omega}$. Compared with the exact result \eqref{PT-images}, the exponent and the factor $1/(1-e^{-2\pi\omega})$ are the same, and the ratio $A_{\rm out}/A^{\rm Born}_{\rm out}=\cos(\pi\nu)/(\pi U_0)$ does not depend on $\omega$. Since the exact $A_{\rm out}$ is a function of $U_0$ times a function of $\omega$, every order of the Born series has the frequency dependence of \eqref{PT-Born}. The higher orders only correct the number in front, as in \eqref{Born-local} with $g=U_0$, and summing them is the same as solving the local problem.

For Schwarzschild $g=(1-j^2)/4$ in the Regge-Wheeler potential. For axial gravitational waves the Born coefficient is $3\pi\ic/2$ instead of $2\ic$, and for the Maxwell field both vanish. A numerical evaluation of the Born integral for the scalar with $\ell=0$ gives $e^{\beta_H\omega/2}\mathcal R^{\rm Born}_0=-0.052-1.623\,\ic$ at $\omega r_s=64$, approaching $-\ic\pi/2$, while the exterior amplitude approaches $-2\ic$. The first correction follows the same pattern. In the Born approximation the term $\epsilon(-y)^{-3/2}$ of \eqref{perturbed-scaling-equation} acts on plane waves instead of on the local Bessel solutions of \eqref{delta-rho-integral}, and it gives
\beq
e^{\beta_H\omega/2}\mathcal R^{\rm Born}_\ell\simeq-2\pi\ic g-\sqrt{\frac\pi2}\,(1+\ic)\,\frac{c_3}{\sqrt{\omega r_s}}
\label{Born-C1}
\eeq
for every field, with $c_3$ from \eqref{nu-and-c3}. For the scalar the exact coefficient in {Table~\ref{tab:schw-coefficients}} is $-2\ic\gamma c_3=-2.743\,(1+\ic)\,c_3$, so the phase agrees but the modulus does not. For the Maxwell field $\nu=1/2$, the local problem is free at leading order, and the Born term gives the first nonzero coefficient exactly. Equation~\eqref{Born-C1} with $g=0$ and $c_3=L$ is \eqref{result-Maxwell}.

At first order only the potential enters, and for a black hole with two horizons a clockwise winding around the outer horizon returns $V$ to its exterior value and multiplies the Fourier factor in \eqref{Born-identity} by $e^{-\beta_+\omega}$, where $\beta_+$ is the inverse temperature of the outer horizon. The content of the strip is different. For Reissner-Nordstr\"om, with horizons $r_\pm$ and inverse temperatures $\beta_\pm=4\pi r_\pm^2/(r_+-r_-)$, both positive, the point $r=0$ sits at ${\rm Im}\,r_*=-\pi(r_++r_-)=-(\beta_+-\beta_-)/4$. Its mirror image about the middle of the strip, at $-(\beta_++\beta_-)/4$, is a second singular point. The horizontal lines between the two end at the inner horizon, at ${\rm Re}\,r_*\to+\infty$, rather than at infinity, and the middle line is the real section between the horizons. Since $V$ vanishes at the inner horizon, this band adds nothing of its own to the contour integral, which reduces to the two singular points and their cuts. They give $e^{-(\beta_+-\beta_-)\omega/2}=e^{-2\pi(r_++r_-)\omega}$ from $r=0$, which is the exponent of \cite{Basha:2018pvt}, and a term smaller by $e^{-\beta_-\omega}$ from its mirror. Accordingly, the integral of $V e^{-2\ic\omega r_*}$ along the real section between the horizons decays like $\omega\,e^{-(\beta_++\beta_-)\omega/2}$, which we have also checked numerically. Beyond first order the solution itself enters. It does not vanish at the inner horizon and has a nontrivial monodromy around it, so the terms with $k\ge1$, whose paths pass between the horizons, are no longer related to the first one by a number, as discussed in \S\ref{sec:kerr} and \S\ref{sec:discussion}. The single reflection off $r=0$ is not affected by this, and beyond first order it is given by \eqref{RN-result}.

The authors of \cite{Basha:2018pvt} also argue that the exponent never exceeds $\beta_H/2$. In the present language this is a statement about the strip. For a scalar with real frequency the potential is real between the two horizons. Schwarz reflection across this interval pairs singular points on the two continuations about the midline $\mathrm{Im}\,r_*=-\beta_H/4$. At least one member of a pair in the strip is within $\beta_H/4$ of the real axis. This argument applies to the Born integral. For the full amplitude, an image on another sheet need not contribute. The Schwarzschild singular point lies on this midline. For Kerr the pair sits at $-E(a)/2$ and $-(\beta_H-E(a))/2$, and $E(a)<\beta_H/2$, as shown in {\S\ref{sec:kerr-amplitude}}.

\begin{table}[tbp]
\centering
\renewcommand{\arraystretch}{1.25}
\begin{tabular}{ccc}
\hline
$\omega r_s$ & Born, $e^{2\ic\omega r_*(-\ic a)}\mathcal R^{\rm Born}_{00}$ & exact, $|e^{2\ic\omega r_*(-\ic a)}\mathcal R_{00}|$ \\
\hline
$8$ & $-0.010-2.397\,\ic$ & $10.8$ \\
$16$ & $-0.008-2.541\,\ic$ & $16.9$ \\
$32$ & $-0.006-2.613\,\ic$ & $24.7$ \\
$64$ & $-0.004-2.658\,\ic$ & $35.5$ \\
$128$ & $-0.003-2.687\,\ic$ & $50.6$ \\
\hline
\end{tabular}
\caption{Kerr, $(\ell,m)=(0,0)$ at $a=0.9M$, with the common exponential removed, in units $r_s=2M=1$. Both the Born integral and the full radial equation were evaluated on the real exterior. The Born prefactor stays of order one and tends to $-7\pi\ic/8\approx-2.749\,\ic$. The modulus of the exact one grows like $\sqrt{\omega}$ and approaches $\sqrt{2\pi}\,(8a^2\omega/M)^{1/2}$, which is \eqref{kerr-result} with $n=0$.}
\label{tab:born-kerr}
\end{table}

For Kerr with $m=0$, the potential vanishes at the horizon and the first integral in \eqref{Born-identity} applies. The reduction to a single cut in that equation uses the Schwarzschild strip and does not carry over to Kerr. A numerical evaluation of the Born integral for $(\ell,m)=(0,0)$ at $a=0.9M$ finds the exponent $E(a)$, but its prefactor stays of order one, while the exact prefactor grows like $(8a^2\omega/M)^{n+1/2}$, as Table~\ref{tab:born-kerr} shows. The reason is the $1/z$ term in \eqref{kerr-local-U}, whose coefficient grows like $\omega$. At first order the two leading terms of \eqref{kerr-local-U} each contribute a number. The $1/z^2$ term gives $-3\pi\ic/8$, which is \eqref{Born-leading} with $g=3/16$, and the $1/z$ term gives $-\ic\pi\Lambda/2$. So the Born prefactor tends to $-\ic\pi(3/8+\Lambda/2)$, which is $-7\pi\ic/8\approx-2.749\,\ic$ for $(0,0)$, and the table approaches this value. Only the sum of all orders turns the $1/z$ term into the power $\omega^{n+1/2}$, much as a Coulomb phase builds up from logarithms. The first-order argument thus finds the Kerr exponent, but the prefactor needs the Whittaker problem of \S\ref{sec:kerr-local}.

The earlier work on the two-dimensional black hole of string theory \cite{BenIsrael:2017,Itzhaki:2018} runs the same logic in the other direction. There the exact reflection coefficient is known, including effects that are nonperturbative in $\alpha'$. One reads off the potential from it, including the region behind the horizon, by continuing the tortoise coordinate across the horizon, and at the classical level the high-energy decay comes from a pole at the center of the strip. At first order this is \eqref{Born-identity} read backwards. Since $A^{\rm Born}_{\rm out}$ is a Fourier transform of $V$, its rate of decay fixes the distance of the nearest singular point of $V$ from the real axis, and its phase fixes the real part of that position. In this example the exact amplitude, which is an exterior quantity, differs from the classical one. In the bosonic theory, perturbative corrections in $\alpha'$ split the singular point of the potential, and the amplitude decays more slowly \cite{Itzhaki:2018}. An effect nonperturbative in $\alpha'$ multiplies the amplitude by a phase that grows faster than linearly with the energy and leaves its modulus unchanged. Read backwards, this phase moves the singularity of the continued potential towards the horizon \cite{BenIsrael:2017,Itzhaki:2018}. In both directions the interior enters only through the continuation of the exterior equation.

\section{Corrections for Schwarzschild}
\label{app:corrections}

In this appendix we derive the corrections quoted in \S\ref{sec:corrections}. For $\nu=0$ one can write $\phi_0(y)=v(e^{-2\pi\ic}y)$, so at leading order a full clockwise circuit around $y=0$ gives the same answer as the half turn. This works only because the leading equation is unchanged under $y\to e^{-2\pi\ic}y$. It fails at the next order, because the perturbation $(-y)^{-3/2}$ comes from a term that is odd in $r$, and a full turn in $y$ maps $r$ to $-r$. The corrections must therefore be computed along the half turn.

We now include the perturbation in \eqref{perturbed-scaling-equation} to first order in $\epsilon$. We write the solution as $\phi=a(y)\,u+b(y)\,v$, with the usual condition $a'u+b'v=0$. The equation then gives
\beq
a'=\frac{\epsilon\,(-y)^{-3/2}\,\phi\,v}{W[u,v]},
\qquad
b'=-\frac{\epsilon\,(-y)^{-3/2}\,\phi\,u}{W[u,v]}.
\eeq
We start on the interior ray with the purely incoming solution, $a=c_1$ and $b=1$, where $c_1=2\cos(\pi\nu)\,e^{\ic\pi\nu}$. We then integrate along the half turn $\mathcal C_{1/2}$, which runs from $\infty e^{\ic\pi}$ to $\infty e^{\ic0}$ through the upper half plane. To first order we may set $\phi=\phi_0$ inside the integrals. Using $v+c_1u=\phi_0$, the ratio $a/b$ at the end of $\mathcal C_{1/2}$ is $c_1+\epsilon\,I_\nu$, with
\beq
I_\nu=\frac{1}{W[u,v]}\int_{\mathcal C_{1/2}}\diff y\,(-y)^{-3/2}\,\phi_0(y)^2 .
\label{delta-rho-integral}
\eeq
The branch of $(-y)^{-3/2}$ is the one that is positive on $\arg y=\pi$, where $r>0$. The integral converges at both ends. On the interior ray $\phi_0^2\propto e^{-2\ic y}$, and on the exterior ray the non-oscillating part of $\phi_0^2$ is a constant, which the factor $(-y)^{-3/2}$ makes integrable.

For $\nu<1/4$ the integrand is integrable at $y=0$, and $\mathcal C_{1/2}$ can be collapsed onto the two rays. On the interior ray $y=e^{\ic\pi}s$ and $\phi_0=\ic\,e^{\ic\pi\nu}\sqrt s\,H^{(1)}_\nu(s)$, with $s>0$. On the exterior ray $y=s$ and $(-y)^{-3/2}=-\ic\,s^{-3/2}$. Hence
\beq
W[u,v]\;I_\nu=-e^{2\pi\ic\nu}\int_0^\infty\frac{\diff s}{\sqrt s}\,\big[H^{(1)}_\nu(s)\big]^2-\ic\int_0^\infty\frac{\diff s}{\sqrt s}\,\big[H^{(2)}_\nu(s)+c_1H^{(1)}_\nu(s)\big]^2 .
\label{delta-rho-collapsed}
\eeq
These are Mellin transforms of products of two Bessel functions \cite{DLMF}, and they give
\beq
I_\nu=\frac{(1-\ic)\,\pi^{5/2}\,e^{\ic\pi\nu}}{\Gamma(\frac34)^2\,\Gamma(\frac34-\nu)\,\Gamma(\frac34+\nu)} .
\label{delta-rho-general}
\eeq
The integral \eqref{delta-rho-integral} is taken along $\mathcal C_{1/2}$, which stays away from $y=0$, so it is analytic in $\nu$, and so is the right side of \eqref{delta-rho-general}. The formula therefore holds for all $\nu$, and in particular for $\nu=\tfrac12$ and $\nu=1$, where the collapsed form \eqref{delta-rho-collapsed} would diverge at $s=0$. We also checked it by solving the local equation numerically along $\mathcal C_{1/2}$ for $\nu=0.3$, $0.8$ and $1$.
For the three cases we need, this gives
\beq
I_0=\frac{(1-\ic)\,\Gamma(\frac14)^4}{4\pi^{3/2}},
\qquad
I_{1/2}=2\sqrt\pi\,(1+\ic),
\qquad
I_1=\frac{I_0}{3}.
\label{delta-rho-values}
\eeq

The ratio of the normalizations in \eqref{Hankel-asymptotics} is $e^{-2\ic(\pi\nu/2+\pi/4)}=-\ic\,e^{-\ic\pi\nu}$. Multiplying by it converts the ratio $a/b$ to plane waves, and we find
\beq
\mathcal R_\ell\simeq e^{\ic\omega\Delta t}\ls-2\ic\cos\pi\nu-\ic\,e^{-\ic\pi\nu}\,\epsilon\,I_\nu\rs .
\eeq

Inserting the values \eqref{delta-rho-values} gives {the values of $C_1$ in Table~\ref{tab:schw-coefficients}} of \S\ref{sec:corrections}, with $\gamma=I_0/2^{5/2}$.

The same steps apply to a perturbation with another power. If the right side of \eqref{perturbed-scaling-equation} is $-\epsilon\,(-y)^{-p}\psi$, with $1<p<2-2\nu$, the integral \eqref{delta-rho-integral} becomes
\beq
I^{(p)}_\nu=\frac{\pi^2\,2^{2-p}\,\Gamma(p-1)\,e^{\ic\pi(p-2)/2}\,e^{\ic\pi\nu}}{\Gamma(\frac p2)^2\,\Gamma(\frac p2-\nu)\,\Gamma(\frac p2+\nu)},
\label{delta-rho-p}
\eeq
which is \eqref{delta-rho-general} for $p=3/2$. We use it for the Reissner-Nordstr\"om black hole in \S\ref{sec:RN}. There $z=r_*-r_{*,s}=\frac{r^3}{3Q^2}\big[1+\frac{3M}{2Q^2}\,r+\dots\big]$, and the potential of a massless scalar is
\beq
V=-\frac{2}{9z^2}\Big[1+k_2\,r^2+\frac{M}{Q^2}k_2\,r^3+O(r^4)\Big],
\qquad
k_2=\frac{M^2}{20\,Q^4}-\frac{1}{5\,Q^2}-\frac{L}{2\,Q^2}.
\label{RN-local}
\eeq
The term of relative order $r$ cancels. On the interior ray $r^2=(3Q^2)^{2/3}e^{-2\pi\ic/3}(-z)^{2/3}$, so the perturbation has $p=4/3$ and $\epsilon=\tfrac29\,k_2\,(3Q^2/\omega)^{2/3}e^{-2\pi\ic/3}$, with $\nu=1/6$. The correction $-\ic\,e^{-\ic\pi\nu}\epsilon\,I^{(4/3)}_{1/6}$ is then real relative to the leading term, and it gives \eqref{RN-result}.

The coefficients calculated in \eqref{transseries} suggest that $C_k$ is $-\ic\,e^{-\ic k\pi/4}$ times a real number. For $C_1$ this is visible in {Table~\ref{tab:schw-coefficients}}, since $\gamma\propto e^{-\ic\pi/4}$, and for the Maxwell field in \eqref{result-Maxwell}, since $-e^{\ic\pi/4}=-\ic\,e^{-\ic\pi/4}$. The rule has a meaning in the time domain. A term $C_k(\omega r_s)^{-k/2}e^{-\beta_H\omega/2}$ at $\omega>0$, together with its complex conjugate at $\omega<0$, produces near $t=\ic\beta_H/2$ a singularity
\beq
\widetilde{\mathcal R}_\ell(t)\supset\frac{C_k\,\Gamma\big(1-\tfrac k2\big)}{2\pi\,r_s^{k/2}}\,\big(\ic\,\delta t\big)^{\frac k2-1},
\qquad \delta t=t-\frac{\ic\beta_H}{2},
\eeq
where for even $k\ge2$ the factor $\Gamma(1-\tfrac k2)\,(\ic\,\delta t)^{\frac k2-1}$ is replaced by $(-1)^{k/2}\,(\ic\,\delta t)^{\frac k2-1}\log(\ic\,\delta t)/(\tfrac k2-1)!$, up to terms that are regular at $\delta t=0$. If this pattern persists, the singular part of $\widetilde{\mathcal R}_\ell(t)$ near $\delta t=0$ is a series in powers of $(\delta t)^{1/2}$, with logarithms at the integer powers, whose coefficients are real, the leading term being $-\cos(\pi\nu)/(\pi\,\delta t)$. This is consistent with the local problem. Near the singularity $(\delta t)^{1/2}$ is proportional to $r$, and the potential has a real expansion in $r$. We have not proved this to all orders. It holds for the two coefficients we compute analytically, $C_1$ and $C_2$, and for the next one, which we only fit numerically (\S\ref{sec:schw-numerics}).

The Regge-Wheeler and Zerilli equations for gravitational waves are related by Chandrasekhar's transformation \cite{Chandrasekhar}. In our conventions it gives the exact relation
\beq
\frac{\mathcal R^{Z}_\ell}{\mathcal R^{RW}_\ell}
=\frac{L(L-2)+6\ic\omega r_s}{L(L-2)-6\ic\omega r_s}
=-1+\frac{\ic L(L-2)}{3\omega r_s}+O\big((\omega r_s)^{-2}\big).
\label{Chandrasekhar-relation}
\eeq
The ratio has no $(\omega r_s)^{-1/2}$ term. The local analysis reproduces this. The leading coefficients are opposite, since $\nu=1$ for Regge-Wheeler and $\nu=0$ for Zerilli. The relative corrections $C_1/C_0$ {in the Regge-Wheeler and Zerilli rows of Table~\ref{tab:schw-coefficients}} are equal, because $I_1=I_0/3$ while the values of $c_3$ differ by a factor of three. In the first Born approximation the leading coefficients for Zerilli and Regge-Wheeler are $-\ic\pi/2$ and $3\ic\pi/2$, respectively. The leading ratio $\mathcal R^Z_\ell/\mathcal R^{RW}_\ell$ would thus be $-1/3$.

At order $1/\omega$ the local problem enters at second order, and the WKB phase along the matching contour contributes as well. For $\nu=0$ we can compute the second-order term exactly by mapping the local problem to a sextic oscillator. With $-y=\xi^4/4$ and $\psi=\xi^{3/2}\Psi$, equation \eqref{perturbed-scaling-equation} becomes $\Psi''+\big(\xi^6+\tfrac1{4\xi^2}+8\epsilon\big)\Psi=0$, and after the rotation $\xi=e^{\ic\pi/8}x$ it is the Schr\"odinger equation of a sextic oscillator,
\beq
-\frac{\diff^2\Psi}{\diff x^2}+\lc x^6-\frac{1}{4x^2}\rc\Psi=\mathcal E\,\Psi,
\qquad
\mathcal E=8\,e^{\ic\pi/4}\,\epsilon .
\label{sextic}
\eeq
This equation is unchanged under $x\to e^{-\ic\pi/4}x$, $\mathcal E\to\ic\mathcal E$. If $Y(x,\mathcal E)\simeq x^{-3/2}e^{-x^4/4}$ is the solution that decays as $x\to+\infty$, the functions $Y_k(x,\mathcal E)=e^{\ic\pi k/8}\,Y\big(e^{-\ic\pi k/4}x,\ic^k\mathcal E\big)$ are therefore solutions that decay along $\arg x=k\pi/4$, and three consecutive ones are related by
\beq
Y_{k-1}+Y_{k+1}=S\big(\ic^k\mathcal E\big)\,Y_k ,
\label{sextic-stokes}
\eeq
where $S(\mathcal E)$ is a Stokes multiplier of \eqref{sextic} in the convention of \cite{Dorey:2007}. In these terms the solution $\phi_0$ that is incoming on the interior ray is $Y_0$, and on the exterior ray the incoming and outgoing waves are $Y_{-2}$ and $Y_{-1}$. By \eqref{sextic-stokes} with $k=-1$, the local reflection coefficient divided by its value at $\epsilon=0$ is $S(-\ic\mathcal E)/S(0)$, with $S(0)=2$. It is an entire function of $-\ic\mathcal E=8\,e^{-\ic\pi/4}\epsilon$.

Let $\Psi_0=x^{1/2}(1+\dots)$ be the solution of \eqref{sextic} without a logarithm at $x=0$, and let $D(\mathcal E)=W[Y,\Psi_0]$. The zeros of $D$ are the eigenvalues $\mathcal E_k>0$ of \eqref{sextic} on the half line. At this value of the inverse-square coupling both $x^{1/2}$ and $x^{1/2}\log x$ are square integrable at the origin, and the eigenfunctions are those without the logarithm, which is the Friedrichs extension. The Green's function used below obeys the same condition. Since $\Psi_0$ is mapped to itself by the rotation, the Wronskian of \eqref{sextic-stokes} with $\Psi_0$ gives
\beq
S(\mathcal E)\,D(\mathcal E)=D(\ic\mathcal E)+D(-\ic\mathcal E) .
\label{sextic-CD}
\eeq
The function $D$ is entire of order $2/3$, so that $\log[D(\mathcal E)/D(0)]=-\sum_{n\ge1}Z_n\,\mathcal E^n/n$ with $Z_n=\sum_k\mathcal E_k^{-n}$. Only this ratio enters, so the normalization of $D$ plays no role, and since the order is less than one the sums converge without subtractions. Equation \eqref{sextic-CD} then gives
\beq
\frac{S(\mathcal E)}{S(0)}=1+Z_1\,\mathcal E+Z_2\,\mathcal E^2+O\big(\mathcal E^3\big) .
\label{sextic-expansion}
\eeq
The sums $Z_1$ and $Z_2$ are the traces of the first two powers of the Green's function of \eqref{sextic} at $\mathcal E=0$, which is $\tfrac14\sqrt{xx'}\,I_0(x_<^4/4)\,K_0(x_>^4/4)$. With $s=x^4/4$,
\begin{align}
Z_1&=\frac18\int_0^\infty\frac{\diff s}{\sqrt s}\,I_0(s)K_0(s)=\frac{\Gamma(\frac14)^4}{2^{11/2}\,\pi^{3/2}},
\nonumber\\
Z_2&=\frac1{32}\int_0^\infty\frac{\diff s}{\sqrt s}\,K_0(s)^2\int_0^s\frac{\diff s'}{\sqrt{s'}}\,I_0(s')^2
=\frac{\pi^2}{64}\sum_{k=0}^\infty\frac{(\frac12)_k^4}{k!^4\,(4k+1)} ,
\label{sextic-sums}
\end{align}
where the last form follows by expanding $I_0(s')^2$ in powers of $s'$ and integrating term by term. The first-order term $Z_1\cdot8e^{-\ic\pi/4}\epsilon$ is $A\equiv\gamma c_3/\sqrt{\omega r_s}$, in agreement with \eqref{delta-rho-values}. The sum in $Z_2$ can be evaluated in closed form,
\beq
\sum_{k=0}^\infty\frac{(\frac12)_k^4}{k!^4\,(4k+1)}=\frac{4}{\pi^3}\int_0^1K(\sigma)^2\,K(1-\sigma)\,\diff\sigma=\frac{\Gamma(\frac14)^8}{96\,\pi^5},
\label{sextic-identity}
\eeq
where $K(\sigma)=\int_0^{\pi/2}(1-\sigma\sin^2\theta)^{-1/2}\diff\theta$ is the complete elliptic integral. The first equality follows from the Fourier-Legendre expansions $K(\sigma)=\sum_n\frac{2}{2n+1}P_n(2\sigma-1)$ and $K(\sigma)K(1-\sigma)=\frac{\pi^3}{8}\sum_n(4n+1)\frac{(1/2)_n^4}{n!^4}P_{2n}(2\sigma-1)$ \cite{Cantarini:2021}. The second is a theorem of Zhou \cite{Zhou:2014}, conjectured by Wan \cite{Wan:2012}. Hence $Z_2=Z_1^2/3$, and the local ratio for $\nu=0$ is
\beq
1+A+\tfrac13A^2+O(A^3) .
\eeq
We checked \eqref{sextic-identity} to forty digits. We also solved the local equation numerically along $\mathcal C_{1/2}$ for small complex $\epsilon$, which gives $0.33333333334$ for the coefficient of $A^2$.

At the self-dual point $\alpha=0$, $l=-1/2$ of \cite[eqs.~(5.2), (7.10)]{Dorey:2001}, the spectral equivalence gives $S(-\mathcal E)/S(0)=D(\mathcal E)/D(0)$. To remove the singular normalization, divide the relation at general parameters by its value at zero energy before taking $l\to-1/2$. The solution behaving as $x^{l+1}$ then tends to the solution without a logarithm used in \eqref{sextic-CD}. At order $\mathcal E^2$ the equivalence gives $Z_2=Z_1^2/3$. Substituting it into \eqref{sextic-CD} gives $S(\mathcal E)\,S(-\mathcal E)=S(\ic\mathcal E)+S(-\ic\mathcal E)$, which the numerical solution satisfies to $10^{-12}$. The normalized local reflection function is $S(-\ic\mathcal E)/S(0)=D(\ic\mathcal E)/D(0)$, and it vanishes at $\ic\mathcal E=\mathcal E_k$, which we confirmed for the two lowest eigenvalues, $\mathcal E_0=2.60939$ and $\mathcal E_1=11.9469$. For the function $G_0$ of \S\ref{sec:impact} it gives $G_0(u)=2\prod_k\big|1+2\sqrt2\,e^{-\ic\pi/4}u/\mathcal E_k\big|$, which grows like $\exp(c_b\,u^{2/3})$ because the eigenvalues grow like $k^{3/2}$.

The phase that each WKB wave accumulates along the matching contour gives the rest. Away from the local region the waves are $e^{\pm\ic\Theta}$, with $\Theta=\int\sqrt{\omega^2-V}\,\diff r_*\simeq\omega r_*-\frac1{2\omega}\int V\,\diff r_*$. The phase accumulated on the interior part of the matching contour multiplies the incoming wave before it reaches the local region. After the connection it therefore multiplies both the incoming and the outgoing parts, and it cancels in their ratio. The phase on the exterior part does not cancel. Between the local region and infinity the incoming wave accumulates $-\delta\Theta$ and the outgoing one $+\delta\Theta$, where
\beq
\delta\Theta=-\frac1{2\omega}\int_{r_{*m}}^{\infty}V\,\diff r_*=-\frac1{2\omega}\int_{r_m}^\infty\frac{V}{f}\,\diff r,
\eeq
and $r_m$ is the matching point. Expanding $r_m$ in $\rho$ with \eqref{inverse-r-series}, the $\rho^{-2}$ and $\rho^{-1}$ terms of $\delta\Theta$ are those already contained in the Hankel asymptotics and in the first-order local term. The finite part that remains is $\delta\Theta_{\rm fin}=-F/(2\omega r_s)$, with $F$ given in \eqref{C2}. The factor $e^{2\ic\delta\Theta_{\rm fin}}$ multiplies the local ratio, giving the term $-\ic F$ in \eqref{C2}. {For $\nu=0$ the two contributions combine into
\beq
\frac{C_2}{C_0}=\frac{(\gamma c_3)^2}{3}-\ic F,
\qquad
F_{RW}=\frac{L}{3}+\frac{5(1-j^2)}{36},
\qquad
F_Z=\frac{8L^2-4L-19}{36},
\label{C2}
\eeq
which gives the scalar and Zerilli entries of Table~\ref{tab:schw-coefficients}.} Since $\gamma^2=-\ic|\gamma|^2$, the ratio $C_2/C_0$ is purely imaginary. Thus $C_2$ itself is real.

For Regge-Wheeler gravitational waves ($\nu=1$), the exact relation \eqref{Chandrasekhar-relation} fixes the coefficient from the Zerilli one, $C_2^{RW}/C_0^{RW}=C_2^{Z}/C_0^{Z}+\ic L(L-2)/3$, which {gives the Regge-Wheeler entry of Table~\ref{tab:schw-coefficients}}. Read as a statement about the $\nu=1$ local problem, this says that its second-order coefficient is $\tfrac13-|\gamma|^{-2}=0.0674807$ instead of $\tfrac13$. Solving the $\nu=1$ local problem directly, in the same way as for $\nu=0$, gives $0.0674807$. So {this entry} follows both from the Chandrasekhar relation and from the local problem.

The change of variables that led to \eqref{sextic} works for any index. The term $-\tfrac1{4x^2}$ in \eqref{sextic} becomes $(16\nu^2-\tfrac14)/x^2$, the solution that is regular at the origin behaves as $\Psi_0\simeq x^{1/2+4\nu}$, and the $k$-th rotation multiplies it by a phase, so that $W[Y_k,\Psi_0]=e^{\ic\pi\nu k}D(\ic^k\mathcal E)$ and \eqref{sextic-CD} is replaced by
\beq
S(\mathcal E)\,D(\mathcal E)=e^{\ic\pi\nu}D(\ic\mathcal E)+e^{-\ic\pi\nu}D(-\ic\mathcal E) .
\label{sextic-CD-nu}
\eeq
The normalization of the waves on the two rays does not depend on $\nu$, so the local reflection coefficient is $-\ic\,S(-\ic\mathcal E)$ in all cases. At $\mathcal E=0$ this is $-2\ic\cos\pi\nu$, which is \eqref{R-loc}. For $\nu=1$ the expansion \eqref{sextic-expansion} holds again, with the sums $Z_n$ of the corresponding oscillator. Evaluating them numerically, we find that $Z_1$ is one third of its value at $\nu=0$ and that $Z_2/Z_1^2=0.06748069$, which are the two Regge-Wheeler values found above. For the Maxwell field, $\nu=\tfrac12$, the two terms of \eqref{sextic-CD-nu} cancel at $\mathcal E=0$, and
\beq
S(\mathcal E)=\frac{\ic\,\big[D(\ic\mathcal E)-D(-\ic\mathcal E)\big]}{D(\mathcal E)}=2Z_1\mathcal E+2Z_1^2\mathcal E^2+O\big(\mathcal E^3\big),
\eeq
where now $Z_1=\tfrac18\int_0^\infty s^{-1/2}I_{1/2}(s)K_{1/2}(s)\,\diff s=\sqrt{2\pi}/8$. The first term is \eqref{result-Maxwell}. The second needs no further input, and it gives $C_2=\tfrac{\ic}{2}C_1^2=-\tfrac\pi2L^2$. The exterior WKB phase multiplies a term that is already of order $(\omega r_s)^{-1/2}$, so it first enters $C_3$. Solving the local equation numerically for $\nu=\tfrac12$ gives $-12.566372$ for the coefficient of $\epsilon^2$ in the reflection coefficient, against $-4\pi=-12.566371$.

\section{Connection formulas for Kerr}
\label{app:whittaker}

We derive \eqref{alpha-beta} from the Whittaker solutions and check the normalization by working with Weber's equation in the original radial coordinate. The WKB expansion then determines the logarithm in \eqref{kerr-log}. For nonzero spin we give the derivations of \eqref{kerr-spin-radial} and of the angular constants \eqref{B1-unpaired} and \eqref{B2-unpaired}. We use
\beq
W_{\kappa,\mu}(\zeta)=e^{-\zeta/2}\zeta^{\mu+1/2}\,U(\hat a,\hat b,\zeta),
\qquad
M_{\kappa,\mu}(\zeta)=e^{-\zeta/2}\zeta^{\mu+1/2}\,{}_1F_1(\hat a;\hat b;\zeta),
\eeq
with $\hat a=\tfrac12+\mu-\kappa$ and $\hat b=1+2\mu$.
The continuation of $U$ around the origin \cite[eq.~13.14.12]{DLMF} gives
\beq
W_{\kappa,\mu}\big(\zeta e^{-2\pi\ic}\big)
=-e^{2\pi\ic\mu}\,W_{\kappa,\mu}(\zeta)
+2\ic\sin(2\pi\mu)\,\frac{\Gamma(-2\mu)}{\Gamma(\frac12-\mu-\kappa)}\,M_{\kappa,\mu}(\zeta),
\label{W-monodromy}
\eeq
and the connection between ${}_1F_1$ and $U$ \cite[eq.~13.14.32]{DLMF} gives
\beq
M_{\kappa,\mu}(\zeta)=\Gamma(1+2\mu)\ls
\frac{e^{\ic\pi(\frac12+\mu-\kappa)}}{\Gamma(\frac12+\mu+\kappa)}\,W_{\kappa,\mu}(\zeta)
+\frac{e^{-\ic\pi\kappa}}{\Gamma(\frac12+\mu-\kappa)}\,W_{-\kappa,\mu}\big(\zeta e^{-\ic\pi}\big)\rs .
\label{M-connection}
\eeq

Now apply \eqref{W-monodromy}, with $\kappa\to-\kappa$, to $\phi_0=W_{-\kappa,\mu}(\zeta'e^{-2\pi\ic})$ with $\zeta'=2\ic y$:
\beq
\phi_0=-e^{2\pi\ic\mu}\,v+2\ic\sin(2\pi\mu)\,\frac{\Gamma(-2\mu)}{\Gamma(\frac12-\mu+\kappa)}\,M_{-\kappa,\mu}(\zeta').
\eeq
For the second term we use \eqref{M-connection} with $\kappa\to-\kappa$, noting that $\zeta'e^{-\ic\pi}=-2\ic y$:
\beq
M_{-\kappa,\mu}(\zeta')=\Gamma(1+2\mu)\ls\frac{e^{\ic\pi(\frac12+\mu+\kappa)}}{\Gamma(\frac12+\mu-\kappa)}\,v+\frac{e^{\ic\pi\kappa}}{\Gamma(\frac12+\mu+\kappa)}\,u\rs .
\eeq
Collecting the coefficients of $v$ and $u$, and using $\Gamma(-2\mu)\Gamma(1+2\mu)=-\pi/\sin(2\pi\mu)$ together with the reflection formula, we find
\begin{align}
c_{\rm in}&=-e^{2\pi\ic\mu}-\frac{2\pi\ic\,e^{\ic\pi(\frac12+\mu+\kappa)}}{\Gamma(\frac12-\mu+\kappa)\,\Gamma(\frac12+\mu-\kappa)}
=-e^{2\pi\ic\mu}+2e^{\ic\pi(\mu+\kappa)}\cos\pi(\mu-\kappa)=e^{2\pi\ic\kappa},\\
c_{\rm out}&=-\frac{2\pi\ic\,e^{\ic\pi\kappa}}{\Gamma(\frac12+\kappa-\mu)\,\Gamma(\frac12+\kappa+\mu)} ,
\end{align}
which is \eqref{alpha-beta}.

As a check, consider $\kappa=0$. Using $W_{0,\mu}(\zeta)=\sqrt{\zeta/\pi}\,K_\mu(\zeta/2)$ and the relations between $K_\mu$ and the Hankel functions, on the exterior ray
\beq
u=\sqrt{\tfrac\pi2}\,e^{\ic\pi/4}e^{\ic\pi\mu/2}\sqrt y\,H^{(1)}_\mu(y),
\qquad
v=\sqrt{\tfrac\pi2}\,e^{-\ic\pi/4}e^{-\ic\pi\mu/2}\sqrt y\,H^{(2)}_\mu(y).
\eeq
With $c_{\rm in}=1$ and $c_{\rm out}=-2\ic\cos(\pi\mu)$, the ratio of the coefficients of $\sqrt y\,H^{(1)}_\mu$ and $\sqrt y\,H^{(2)}_\mu$ in $\phi_0$ is $-2\ic\cos(\pi\mu)\,e^{\ic\pi/2}e^{\ic\pi\mu}=2\cos(\pi\mu)\,e^{\ic\pi\mu}$, which is \eqref{phi0}.

The same amplitude follows in the variable $r$, in which $r=-\ic a$ is an ordinary point. With $\tau=\sqrt2\,e^{\ic\pi/4}x$, equation \eqref{kerr-weber} becomes $R_{\tau\tau}+\big(n+\tfrac12-\tfrac14\tau^2\big)R=0$, whose solutions are the parabolic cylinder functions $D_n(\tau)$ and $D_{-n-1}(\pm\ic\tau)$. The interior ray is $\arg\tau=\pi/4$ and the exterior ray is $\arg\tau=-\pi/4$. Since $e^{\tau^2/4}=e^{-\ic y}$, the solution that is incoming on the interior ray is $D_{-n-1}(-\ic\tau)\simeq(-\ic\tau)^{-n-1}e^{\tau^2/4}$. The connection formula $\sqrt{2\pi}\,D_n(\tau)=n!\,\big[e^{\ic\pi n/2}D_{-n-1}(\ic\tau)+e^{-\ic\pi n/2}D_{-n-1}(-\ic\tau)\big]$ \cite[eq.~12.2.18]{DLMF} then gives, on the exterior ray,
\begin{align}
D_{-n-1}(-\ic\tau)&=-e^{\ic\pi n}\,D_{-n-1}(\ic\tau)+\frac{\sqrt{2\pi}}{n!}\,e^{\ic\pi n/2}\,D_n(\tau)
\nonumber\\
&\simeq(-\ic\tau)^{-n-1}e^{\tau^2/4}\ls1-\ic\,\frac{\sqrt{2\pi}}{n!}\;\tau^{2n+1}e^{-\tau^2/2}\rs .
\label{weber-connection}
\end{align}
The incoming wave continues with unit coefficient, and the outgoing wave appears with the coefficient $-\ic\sqrt{2\pi}/n!$. It remains to normalize the two waves. The WKB waves of \eqref{teukolsky-radial} are $R_\pm=(r^2+a^2)^{-1/2}e^{\pm\ic\Theta}$, and by \eqref{kerr-local-wkb}, with $-y=x^2/2$, their ratio in the local region is
\beq
\frac{R_+}{R_-}=e^{2\ic\Theta_0}\,e^{-3\ic\pi(2n+1)/4}\lc\frac{8a^2\omega}{M}\rc^{-(n+\frac12)}\tau^{2n+1}e^{-\tau^2/2} .
\eeq
So $f_-\propto R_--\ic\,\frac{\sqrt{2\pi}}{n!}\,e^{3\ic\pi(2n+1)/4}\,(8a^2\omega/M)^{n+\frac12}\,e^{-2\ic\Theta_0}\,R_+$. At infinity $e^{\pm\ic\Theta}\to e^{\mp\ic\pi(2n+1)/2}e^{\pm\ic\omega r_*}$, which multiplies the ratio by $e^{-\ic\pi(2n+1)}$, and the result is \eqref{kerr-result}. The exponent, the power of $\omega$ and the constant are therefore the same in the two forms of the equation.

We now examine the first correction to this matching. In obtaining
\eqref{kerr-weber} we dropped the term containing the first derivative
of $R$. It contributes at the next order. To keep track of it while
working in $r$, we set $w=\sqrt{\Delta}\,R$. This removes the first
derivative in $r$, just as $\psi=\sqrt{r^2+a^2}\,R$ removes it in
$r_*$. The advantage here is that $\Delta(-\ic a)=2\ic Ma$ is nonzero,
so the change from $R$ to $w$ is regular at the point about which we
expand.

With primes denoting derivatives in $r$, \eqref{teukolsky-radial} becomes
\[
 w''+\left[\frac{K^2}{\Delta^2}-\frac{\lambda}{\Delta}
 -\frac{\Delta''}{2\Delta}+\frac{(\Delta')^2}{4\Delta^2}\right]w=0 .
\]
Expanding at fixed $x=(r+\ic a)\sqrt{\omega/M}$ gives
\[
 w_{xx}+\left[x^2+\ic\Lambda+
 \omega^{-1/2}(v_3x^3+v_1x)+O(\omega^{-1})\right]w=0 ,
\]
where $v_3=(2-\ic M/a)/\sqrt M$ and
$v_1=[\Lambda M/a+\ic(\Lambda-m)]/\sqrt M$.
The perturbation is odd in $x$. We can absorb it into the argument of
the Weber functions by writing
\[
 \xi=x+\omega^{-1/2}\sigma(x),\qquad
 w(x)=\left(\frac{\diff\xi}{\diff x}\right)^{-1/2}\tilde w(\xi),
 \qquad
 \sigma(x)=\frac{v_3}{6}x^2+\frac{v_1}{2}
             -\frac{\ic\Lambda v_3}{3}.
\]
Indeed, $2(x^2+\ic\Lambda)\,\diff\sigma/\diff x+2x\sigma=v_3x^3+v_1x$,
so $(\xi^2+\ic\Lambda)(\diff\xi/\diff x)^2$ reproduces the potential
through order $\omega^{-1/2}$. The change of variable is regular at
both turning points. Since $\sigma$ is quadratic, the Schwarzian
derivative of $\xi$ first contributes at order $\omega^{-1}$.

Thus $\tilde w$ obeys Weber's equation with the same index through
order $\omega^{-1/2}$. In the overlap region the change in the Weber
phase at this order contains terms proportional to $x^3$ and $x$,
but no constant term. The growing terms are already present in the
expansion of $\Theta$ in \eqref{kerr-wkb}, and the Jacobian multiplies
both waves by the same factor. Matching therefore gives no relative
correction of order $\omega^{-1/2}$ to the reflection amplitude.

We can test the order of this correction using the same exterior
solutions as in \S\ref{sec:kerr-numerics}. If the relative correction
is proportional to $1/\omega$, multiplying the difference in
\eqref{kerr-relative-error} by $\omega r_s$ should give a finite
limit. A nonzero term of order $1/\sqrt{\omega}$ would make at least
one of its two components grow as $\sqrt{\omega r_s}$. Both appear
to approach constants in Figure~\ref{fig:kerr-correction}.

\begin{figure}[tbp]
\centering
\includegraphics[width=0.96\textwidth]{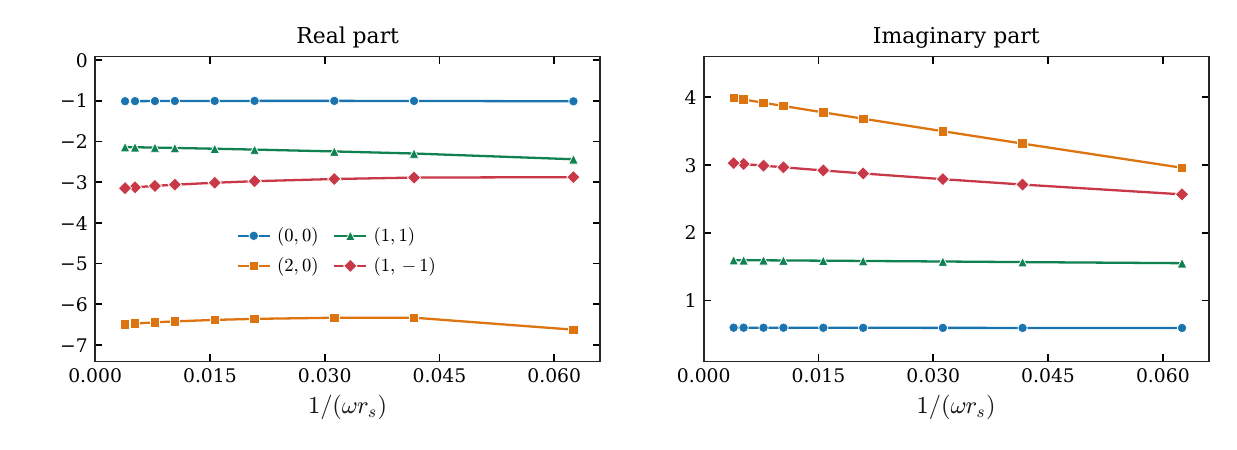}
\caption{Real and imaginary parts of
$\omega r_s(\mathcal R_{\rm num}/\mathcal R_{\rm pred}-1)$ at
$a/M=0.9$ for the four modes $(\ell,m)$ of Figure~\ref{fig:kerr}(a).
The high-frequency limit is on the left of each panel. To first
order in the discrepancy, the real part in parentheses gives the
fractional difference in modulus and the imaginary part gives the
phase difference in radians.}
\label{fig:kerr-correction}
\end{figure}

To find the logarithm in \eqref{kerr-log} we use the WKB expansion of the same equation for $w$ in $r$. With the eigenvalue \eqref{oblate-eigenvalue} expanded to order $1/(a\omega)$, this equation is $w''+\big[\omega^2p^2+\omega\,Q_1+Q_0+\omega^{-1}Q_{-1}+\dots\big]w=0$, with $p=(r^2+a^2)/\Delta$ and
\begin{align}
Q_1&=-\frac{2am\,(r^2+a^2)}{\Delta^2}-\frac{2a\,(q-m)}{\Delta},
\qquad
Q_{-1}=\frac{q\,(q^2-m^2+1)}{8a\,\Delta},
\nonumber\\
Q_0&=\frac{a^2m^2}{\Delta^2}+\frac{q^2-m^2+1}{2\Delta}-\frac{\Delta''}{2\Delta}+\frac{\Delta'^2}{4\Delta^2} .
\end{align}
For the outgoing wave we write $w'/w=\ic\omega p+\mathcal S_0+\mathcal S_1/\omega+\mathcal S_2/\omega^2+\dots$, and the equation gives
\beq
\mathcal S_0=\frac{\ic Q_1-p'}{2p},
\qquad
\mathcal S_1=-\frac{\mathcal S_0'+\mathcal S_0^2+Q_0}{2\ic p},
\qquad
\mathcal S_2=-\frac{\mathcal S_1'+2\mathcal S_0\mathcal S_1+Q_{-1}}{2\ic p} .
\label{riccati}
\eeq
The incoming wave is obtained by $p\to-p$. Each $\mathcal S_k$ has a pole at the zero $r=-\ic a$ of $p$, and its residue is the contribution of that order to the power of $r+\ic a$ with which the wave enters the local region. For the outgoing wave we find
\beq
\mathop{\rm Res}_{r=-\ic a}\mathcal S_0=n,
\qquad
\mathop{\rm Res}_{r=-\ic a}\mathcal S_1=0,
\qquad
\mathop{\rm Res}_{r=-\ic a}\mathcal S_2=\frac{M^2\,(2n+1)(5n^2+5n+3)}{32\,a^4}\equiv B_n ,
\eeq
for all $M$, $a$, $q$ and $m$ with $q-m=2n+1$, and for the incoming wave $-n-1$, $0$ and $-B_n$. The difference of the two powers is $2n+1$ at leading order, which gives the factor $(8a^2\omega/M)^{n+1/2}$ in \eqref{kerr-result}. The corrections replace the exponent $n+\tfrac12$ by $n+\tfrac12+B_n/\omega^2$, which is \eqref{kerr-log}. The vanishing of the residue of $\mathcal S_1$ needs the terms $\mathcal S_0'$ and $\mathcal S_0^2$ in \eqref{riccati}. The square root of the coefficient of $w$, expanded to the same order, does have a residue. For $M=1$, $a=0.9$ and $(q,m)=(1,0)$ it is $\tfrac{19}{648}+\tfrac{5\ic}{36}$.

We turn to fields of spin weight $s$. The first step is the factor in \eqref{kerr-spin-radial}. With $w=\Delta^{(s+1)/2}R$, equation \eqref{teukolsky-spin} becomes $w''+\mathcal Q\,w=0$, where
\beq
\mathcal Q=\frac{K^2-2\ic s(r-M)K+(4\ic s\omega r-\lambda)\Delta+(1-s^2)(M^2-a^2)}{\Delta^2}-\frac{s(s+1)}{\Delta}.
\eeq
At $r=-\ic a$ one has $\Delta=2\ic Ma$ and $4\ic s\omega r-\lambda\simeq-2a\omega\,(q-m-2s)$. In the variable $x$ of \eqref{kerr-weber} the leading terms are therefore $w_{xx}+[x^2+\ic(q-m-2s)]\,w=0$. Away from this point,
\beq
\sqrt{\mathcal Q}\simeq\frac K\Delta-\frac{a(q-m)}{r^2+a^2}+\ic s\,\frac{\diff}{\diff r}\log\frac{r^2+a^2}{\Delta^{1/2}}
\eeq
to order $\omega^0$, which gives the two waves $R_+=(r^2+a^2)^{-s-1/2}e^{\ic\Theta}$ and $R_-=\Delta^{-s}(r^2+a^2)^{s-1/2}e^{-\ic\Theta}$ quoted in the text. Compared with the waves of the scalar problem with index $q-m-2s$, the functions $\Delta^{(s+1)/2}R_\pm$ carry the additional factors $\varrho^{\mp s}$, with $\varrho=(r^2+a^2)\,\Delta^{-1/2}\,e^{2\ic\arctan(r/a)}=(a+\ic r)^2\Delta^{-1/2}$. At infinity $\varrho\to-r$, which supplies the powers of $r$ in \eqref{teukolsky-asymptotics}. At $r=-\ic a$ it tends to the constant $\varrho_*=4a^2/(2\ic Ma)^{1/2}$. The ratio of the outgoing to the incoming coefficient is therefore that of the scalar problem with index $q-m-2s$, multiplied by $\varrho_*^{2s}=(-8\ic a^3/M)^s$. For $s=-|s|$ this is \eqref{kerr-spin-radial}.

The second step is \eqref{B1-unpaired}. For $s=-1$ the angular equation reads, with $c=a\omega$,
\beq
\frac{1}{\sin\theta}\frac{\diff}{\diff\theta}\lc\sin\theta\,\frac{\diff S}{\diff\theta}\rc+\ls c^2\cos^2\theta+2c\cos\theta-\frac{(m-\cos\theta)^2}{\sin^2\theta}-1+\lambda-c^2+2mc\rs S=0 .
\eeq
When $\lambda=\lambda_0$ with $\lambda_0^2=4c\,(c-m)$, which is the condition $\mathcal B_1=0$, it has the elementary solution
\beq
S_0=e^{c\cos\theta}\;\tan^m\!\frac\theta2\;\,\frac{2c\cos\theta-\lambda_0}{\sin\theta} .
\label{S0-special}
\eeq
This function is regular at $\theta=0$ and singular at $\theta=\pi$. The root $\lambda_0<0$ belongs to the level $n=-1$, and the root $\lambda_0>0$ to $n=0$. For $m=0$ only the level $n=0$ is unpaired, with $\lambda_0=2c$, and then the factor $2c\cos\theta-\lambda_0=-4c\sin^2(\theta/2)$ removes the singularity of $1/\sin\theta$ at $\theta=0$. The eigenfunction $S$ is regular at both ends, with $\lambda=\lambda_0+\delta\lambda$. Combining the two equations and integrating from $\theta=0$ to a point $\theta_1$ near $\pi$ gives
\beq
\delta\lambda\int_0^{\theta_1}S_0\,S\,\sin\theta\,\diff\theta=-\sin\theta\,\lc S_0\,\frac{\diff S}{\diff\theta}-S\,\frac{\diff S_0}{\diff\theta}\rc\bigg|_{\theta=\theta_1} .
\label{wronskian-identity}
\eeq
The eigenfunction is concentrated near $\theta=0$, where $S\simeq S_0$, and the integral comes from that region:
\beq
\int_0^{\theta_1}S_0\,S\,\sin\theta\,\diff\theta\simeq\frac{e^{2c}}{2\,(4c)^m}\,N_n,
\qquad
N_{-1}=16c^2\,(m-1)!\,,\quad N_0=m!\; .
\eeq
The level $n=-1$ occurs only for $m\ge1$, so these and the following expressions are finite.
Near $\theta=\pi$ we use the variable $\varpi=2c\,(1+\cos\theta)$. For $\varpi\ll c$ both functions solve
\beq
\frac{\diff}{\diff\varpi}\lc\varpi\,\frac{\diff S}{\diff\varpi}\rc+\ls-\frac\varpi4+\frac{m+2n}{2}-\frac{(m+1)^2}{4\varpi}\rs S=0,
\eeq
whose solutions are
\beq
S_{\rm sing}=e^{\varpi/2}\,\varpi^{-\frac{m+1}{2}}\,h_n(\varpi),
\qquad
S_{\rm reg}=e^{-\varpi/2}\,\varpi^{\frac{m+1}{2}}\;{}_1F_1(1-n;m+2;\varpi),
\eeq
with $h_{-1}=1-\varpi/m$ and $h_0=1$. Their Wronskian is $\varpi\,(S_{\rm sing}S_{\rm reg}'-S_{\rm reg}S_{\rm sing}')=m+1$. For $\varpi\gg1$ their ratio is constant up to terms of order $e^{-\varpi}$, $S_{\rm reg}/S_{\rm sing}\to(m+1)!/g_n$ with $g_{-1}=-1/m$ and $g_0=1$. The elementary solution is the singular one, $S_0=\mathcal A_n\,S_{\rm sing}$ with
\beq
\mathcal A_{-1}=-m\,\mathcal A,
\qquad
\mathcal A_0=-4c\,\mathcal A,
\qquad
\mathcal A=2^m\,c^{\frac{m+1}{2}}\,e^{-c} .
\eeq
The eigenfunction is regular at $\theta=\pi$ and agrees with $S_0$ for $1\ll\varpi\ll c$, so $S=\mathcal A_n\,g_n\,S_{\rm reg}/(m+1)!$ there. The right side of \eqref{wronskian-identity} is $2\varpi\,(S_0\,S'-S\,S_0')$ in the variable $\varpi$, which is $2\,g_n\,\mathcal A_n^2/m!$. Dividing by the integral,
\beq
\delta\lambda\simeq\frac{4\,g_n\,\mathcal A_n^2\,(4c)^m}{m!\;N_n}\;e^{-2c}=\pm\,\frac{(4c)^{2m+4n+3}}{[(m+n)!]^2}\;e^{-4c},
\eeq
with the sign of $\lambda_0$. Since $\mathcal B_1^2=\lambda^2-\lambda_0^2\simeq2\lambda_0\,\delta\lambda$ and $|\lambda_0|\simeq2c$, the result is \eqref{B1-unpaired}. We compared it with the exact constant for the seven modes with $n=-1,0$ and $m\le3$, using eigenvalues computed with up to $170$ digits. At $a\omega=64$ the two differ by between $2\times10^{-5}$ and ten percent, and the difference decreases at least like $1/(a\omega)$.

The third step is \eqref{B2-unpaired}, and it follows the same lines. For $s=-2$ we set $\eta=\cos\theta$ and write
\beq
S_0=e^{c\cos\theta}\,\tan^m\!\frac\theta2\;\frac{P(\cos\theta)}{\sin^2\theta}
=e^{c\eta}\,(1-\eta)^{\frac{m-2}{2}}(1+\eta)^{-\frac{m+2}{2}}\,P(\eta) .
\label{S0-graviton}
\eeq
The angular equation with $s=-2$ then becomes
\beq
(1-\eta^2)\,P''+\big[2c\,(1-\eta^2)+2\eta-2m\big]P'+\big(\tilde\lambda-2+6c\eta\big)P=0,
\label{cubic-equation}
\eeq
with $\tilde\lambda=\lambda+2$ as in \eqref{starobinsky-constants}. On a polynomial of degree $k$ the highest term it produces is $2c\,(3-k)\,\eta^{k+1}$, so \eqref{cubic-equation} maps cubic polynomials into cubic polynomials. In the basis $(1+\eta)^k$, $k=0,\dots,3$, it acts as the tridiagonal matrix
\beq
\begin{pmatrix}
\tilde\lambda-2-6c & -2(m+1) & 0 & 0\\
6c & \tilde\lambda-2c & -4m & 0\\
0 & 4c & \tilde\lambda+2c & -6(m-1)\\
0 & 0 & 2c & \tilde\lambda-2+6c
\end{pmatrix},
\eeq
and its determinant is $\mathcal B_2^2$ of \eqref{starobinsky-constants}, identically in $\tilde\lambda$, $c$ and $m$. Hence \eqref{cubic-equation} has a cubic solution exactly when $\mathcal B_2=0$, just as \eqref{S0-special} exists exactly when $\mathcal B_1=0$. At large $c$ the four roots are $\tilde\lambda_0\simeq2c\,(2n+1)$ with $n=-2,\dots,1$, the values of $n$ of the unpaired graviton levels.

Let $P_n$ be the cubic that belongs to the root $n$, normalized so that $P_n\simeq(1-\eta)^{n+2}(1+\eta)^{1-n}$ away from the poles. Near $\theta=0$, in the variable $w=2c\,(1-\eta)$, equation \eqref{cubic-equation} becomes Laguerre's equation $wP_{ww}+(m-1-w)P_w+(n+2)P=0$, so $P_n$ is proportional to $L^{(m-2)}_{n+2}(w)$. For $m\ge2$ the factor $(1-\eta)^{(m-2)/2}$ in \eqref{S0-graviton} is regular at $\theta=0$. For $m<2$ it is not, but on an unpaired level $m+n\ge0$, and then
\[
L^{(m-2)}_{n+2}(w)=\frac{(m+n)!}{(n+2)!}\,(-w)^{2-m}\,L^{(2-m)}_{m+n}(w)
\]
vanishes like $w^{2-m}$, which cancels it. Thus $S_0$ is regular at $\theta=0$ on every unpaired level, and the integral in \eqref{wronskian-identity} comes from that region,
\beq
\int_0^{\theta_1}S_0\,S\,\sin\theta\,\diff\theta\simeq8\,e^{2c}\,(4c)^{-m-2n-3}\,(n+2)!\,(m+n)! .
\label{B2-norm}
\eeq
Near $\theta=\pi$, in $\varpi=2c\,(1+\eta)$, equation \eqref{cubic-equation} becomes $\varpi P_{\varpi\varpi}+(\varpi-m-1)P_\varpi+(n-1)P=0$, whose polynomial solution has degree $1-n$, and $P_n(-1)\simeq(-1)^{1-n}\,2^{n+2}(2c)^{n-1}(m+1)!/(m+n)!$. Since this does not vanish, $S_0$ is singular at $\theta=\pi$. The eigenfunction that is regular there is proportional to $e^{-\varpi/2}\varpi^{(m+2)/2}\,{}_1F_1(2-n;m+3;\varpi)$, which for $1\ll\varpi\ll c$ grows like $\frac{(m+2)!}{(1-n)!}\,e^{\varpi/2}\varpi^{-(m+2n)/2}$, as $S_0$ does. The eigenvalue enters the angular equation as before, so \eqref{wronskian-identity} holds with $\delta\tilde\lambda$ in place of $\delta\lambda$. We match the two functions for $1\ll\varpi\ll c$. The right side of \eqref{wronskian-identity} then becomes ${(-1)^{1-n}\,8\,e^{-2c}\,(4c)^{m+2n}\,(1-n)!/(m+n)!}$, and dividing by \eqref{B2-norm} gives
\beq
\delta\tilde\lambda\simeq(-1)^{1-n}\,\frac{(1-n)!}{(n+2)!\,[(m+n)!]^2}\;(4c)^{2m+4n+3}\,e^{-4c} .
\eeq
Finally $\mathcal B_2^2\simeq\partial_{\tilde\lambda}\mathcal B_2^2\;\delta\tilde\lambda$, and at the root $\partial_{\tilde\lambda}\mathcal B_2^2\simeq(-1)^{1-n}\,64\,c^3\,(n+2)!\,(1-n)!$. The signs cancel, and the square root is \eqref{B2-unpaired}. We checked the reduction to \eqref{cubic-equation} and the value of the determinant symbolically. For the thirteen unpaired modes with $m\le3$ and $\ell\le5$ we also compared the integral \eqref{B2-norm}, the value $P_n(-1)$, the derivative of $\mathcal B_2^2$ and the shift $\delta\tilde\lambda$ with their exact values at $c=20$ and $c=40$. Each ratio approaches one, with a relative correction of order $1/c$ whose coefficient grows with $m$ and $n$.

We also checked the angular constants independently of the radial solution. At $a/M=0.9$ and $\omega r_s=64$, so that $c=28.8$, we inserted numerical spheroidal eigenvalues into \eqref{starobinsky-constants}. For the photon $(\ell,m)=(1,1)$ the ratio of $\mathcal B_1$ to \eqref{B1-unpaired} is $1.0000781$. For the graviton $(2,2)$ the ratio of $\mathcal B_2$ to \eqref{B2-unpaired} is $1.0177417$. These ratios are unchanged to the digits shown when the basis is reduced from $154$ to $109$ functions. This comparison tests the small angular constants directly, before the conversion to energy flux.

The equations with $s=+|s|$ are consistent with these results, but they do not give an independent derivation. By the identities behind \eqref{flux-conversion}, the ratio $|Z_{\rm out}/Z_{\rm in}|$ for $s=+|s|$ is that for $s=-|s|$ multiplied by $(\mathcal B_1/4\omega^2)^2$ for photons and by $(|\mathcal C|/16\omega^4)^2$ for gravitons. On an unpaired level the local index of the equation with $s=+|s|$ is the negative integer $n-|s|$, so its Stokes coefficient vanishes at leading order. The index also has corrections of order $1/(a\omega)$, however, and on their own these would give a coefficient that decreases only as a power of $\omega$. For photons their effect must therefore cancel to all orders in $1/\omega$, which the local problem alone does not show. Working with $s=-|s|$, whose local index $n+|s|$ is never a negative integer, avoids this question.

\section{Numerical methods}
\label{app:numerics}

We computed the numerical scattering amplitudes in the figures and
tables on the real axis outside the outer horizon. The curves obtained
from the local matching equations are described separately below.
The difficulty is the accuracy needed to separate the two waves at
large $r$. For instance, at $a=0.9M$ and $\omega r_s=96$ the reflected
amplitude of the Kerr monopole has modulus about $3\times10^{-276}$.
Extracting it from a solution with an incident amplitude of order
one costs about $276$ decimal digits.

For Schwarzschild we factor out the ingoing wave and expand
$e^{\ic\omega r_*}\psi_\ell$ in a regular series at the horizon.
For the Regge-Wheeler potential, writing this function as $H$ and
setting $r_s=1$, the equation becomes
\[
 r^2(r-1)H''+(r-2\ic\omega r^3)H'
 -\big[Lr+1-j^2\big]H=0 ,
\]
where primes denote derivatives in $r$. We set $H(1)=1$ and the
equation fixes the derivative there. For Zerilli we use the full
potential \eqref{Zerilli-potential} and expand $[(L-2)r+3]H$ to
simplify the recurrence. This allows us to use \eqref{Chandrasekhar-relation}
as a check.

Starting with the horizon series, we continue the solution along the
real axis by Taylor expansion about successive radii. At the matching
radius we evaluate the two asymptotic solutions and their derivatives
from the large-$r$ series, truncated near the least term.
An isolated vanishing coefficient does not terminate the series. The
Wronskians \eqref{Wronskians} then determine the ratio of the two
coefficients. We restore the phase with the tortoise coordinate of
\eqref{RW-equation}. The same procedure applies at fixed impact
parameter, where we set $\omega=(\ell+\tfrac12)/b$ before integrating.

We used multiple precision throughout the propagation and projection.
In units $r_s=1$ the first calculation used $\lceil4.25\omega\rceil+62$
decimal digits for the radial sums. We repeated the Schwarzschild
calculations with $\lceil4.9\omega\rceil+89$ digits, increased the
order of the Taylor expansions and moved the matching radius from
$r=8$ to $10$ for $\omega\geq16$. At lower frequencies we matched
farther out. For the frequencies in Table~\ref{tab:fits}, including
$\omega r_s=2048$, the two determinations of the scaled complex
amplitudes agree to better than $10^{-20}$ in relative terms.
We fitted the real and imaginary parts with the same weights.

We also checked how well a short fit interpolates between frequencies for the Schwarzschild monopole. Writing $x=\omega r_s$, we fixed $C_0=-2\ic$ and fitted $e^{\beta_H\omega/2}\mathcal R_0-C_0$ to $(32/x)^{k/2}$, $k=1,2,3$, by unweighted complex least squares at $x=32,64,128,256,512$. At the geometric mean of each successive pair of frequencies the absolute errors in the scaled complex amplitude were $1.1\times10^{-6}$, $2.9\times10^{-7}$, $4.5\times10^{-7}$ and $1.8\times10^{-7}$, in order of increasing frequency. Figure~\ref{fig:residuals} tests the analytic coefficients directly, without a fit.

For Kerr we factor the ingoing behavior out of the Teukolsky
function $R$. The function regular at $r_+$ is
\[
 \Delta^s e^{\ic I(r)}R(r),\qquad
 I(r)=\omega r_*-\frac{am}{r_+-r_-}\log\frac{r-r_+}{r-r_-}.
\]
Here $s=0$ for the scalar. Since $I'=K/\Delta$, the remaining
equation has polynomial coefficients. We propagate its regular
solution as above. At infinity the logarithm in $I-\omega r_*$
vanishes, so the phase convention is that of \eqref{kerr-tortoise}.
For photons and gravitons the different radial powers in
\eqref{teukolsky-asymptotics} enter the projection. We convert
$Z_{\rm out}/Z_{\rm in}$ to the flux-normalized modulus using
\eqref{flux-conversion}. Increasing the precision, moving the matching
radius and enlarging the angular basis leave all entries in
Table~\ref{tab:kerr-spin} unchanged to the digits shown.

For the scalar we diagonalize \eqref{teukolsky-angular} in an
associated-Legendre basis of the required parity and refine the
eigenvalue in multiple precision. For the real-axis data in
Figure~\ref{fig:kerr}(c), we reached $\omega r_s=640$ at $a/M=0.1$
with $2782$ decimal digits in the radial sums and $\omega r_s=2560$
at $a/M=0.05$ with $10\,942$ digits. At both $a/M=0.025$ and
$0.0125$ we reached $\omega r_s=5120$ with $21\,822$ digits.
We repeated both calculations at $\omega r_s=5120$ with $25\,177$
digits and a larger matching radius. The complex amplitudes changed
by less than $10^{-30}$ in relative terms. For Figure~\ref{fig:kerr}(d)
we fit $\log|\mathcal R_{00}|-\tfrac12\log(\omega r_s)$ as a linear
function of $\omega$ over $48\leq\omega r_s\leq96$. For the Born
column of Table~\ref{tab:born-kerr} we evaluate the first integral
in \eqref{Born-identity} directly on the real exterior. We factor $e^{-2\ic\omega r_*}$ out of the integral
from the horizon to $r$ and use an inverse-radius expansion for
the tail beyond the matching radius. For the exact column we use the same full scalar equation
as in Figure~\ref{fig:kerr}.

The spin-weighted eigenvalues are obtained by diagonalizing the angular equation in a basis of spin-weighted spherical harmonics. For the constants \eqref{starobinsky-constants} on the unpaired levels they are refined in multiple precision by Rayleigh-quotient iteration. For Table~\ref{tab:kerr-spin} we used $182$ decimal digits and repeated the calculation with $222$ digits and $45$ additional basis functions. The extra precision is needed because the cancellation in $\mathcal B_1^2$ can cost about $4a\omega/\ln10$ digits. Raising the precision by $60$ digits and the basis by $80$ functions changes $\mathcal B_1$ of the unpaired photon modes $(1,1)$ and $(2,1)$ by less than $2\times10^{-59}$ in relative terms at $a\omega=32$ and $64$. At $s=0$ the results agree with the independent scalar calculation to eleven digits, and the leading and constant terms of the eigenvalue at large $a\omega$ agree with \cite{Breuer:1977,Casals:2005}.

For Reissner-Nordstr\"om we factor $e^{-\ic\omega r_*}$ out of the
scalar radial function, using the coordinate of \S\ref{sec:RN}.
We start at the outer horizon and use the same real-axis propagation
and projection as for Schwarzschild.

The curves $F_0(\chi)$ and $G_j(u)$ in Figures~\ref{fig:kerr}
and~\ref{fig:impact} are predictions of the local equations. To
evaluate them we use a pair of Frobenius solutions about the origin,
including the logarithmic solution when required. We evaluate the
series on the two matching rays with the branches fixed by the
continuation in the text. Matching their values and derivatives to
the asymptotic waves on each ray gives the connection coefficient.
For $F_0$ we include the propagation factor in
\eqref{crossover-function}. Increasing the matching radius in
$\tilde x$ from $12$ to $14$ and the number of terms in the asymptotic
series from $32$ to $40$ gives $F_0=3.01822$ at $\chi=0.18620$
in both calculations.

\bibliographystyle{jhep}
\bibliography{citation}

\providecommand{\href}[2]{#2}\begingroup\raggedright\begin{thebibliography}{100}

\bibitem{Fabbri:1975}
R.~Fabbri, {\it {Scattering and absorption of electromagnetic waves by a Schwarzschild black hole}},  {\em Phys. Rev. D} {\bf 12} (1975) 933.

\bibitem{Sanchez:1976}
N.~G. Sanchez, {\it {Scattering of scalar waves from a Schwarzschild black hole}},  {\em J. Math. Phys.} {\bf 17} (1976) 688.

\bibitem{Sanchez:1978}
N.~G. Sanchez, {\it {Absorption and emission spectra of a Schwarzschild black hole}},  {\em Phys. Rev. D} {\bf 18} (1978) 1030.

\bibitem{Andersson:1995}
N.~Andersson, {\it {Scattering of massless scalar waves by a Schwarzschild black hole: A phase-integral study}},  {\em Phys. Rev. D} {\bf 52} (1995) 1808.

\bibitem{PK}
V.~L. Pokrovskii and I.~M. Khalatnikov, {\it {On the problem of above-barrier reflection of high-energy particles}},  {\em Sov. Phys. JETP} {\bf 13} (1961) 1207.

\bibitem{LL}
L.~D. Landau and E.~M. Lifshitz, {\em {Quantum Mechanics: Non-Relativistic Theory}}.
\newblock Pergamon Press, 1977.
\newblock Section 52.

\bibitem{BerryMount:1972}
M.~V. Berry and K.~E. Mount, {\it {Semiclassical approximations in wave mechanics}},  {\em Rept. Prog. Phys.} {\bf 35} (1972) 315.

\bibitem{Berry:1982}
M.~V. Berry, {\it {Semiclassically weak reflections above analytic and non-analytic potential barriers}},  {\em J. Phys. A} {\bf 15} (1982) 3693.

\bibitem{Froman:1992}
N.~Fr{\"o}man, P.~O. Fr{\"o}man, N.~Andersson, and A.~H{\"o}kback, {\it {Black hole normal modes: Phase integral treatment}},  {\em Phys. Rev. D} {\bf 45} (1992) 2609--2616.

\bibitem{Andersson:1992}
N.~Andersson and S.~Linn{\ae}us, {\it {Quasinormal modes of a Schwarzschild black hole: Improved phase-integral treatment}},  {\em Phys. Rev. D} {\bf 46} (1992) 4179--4187.

\bibitem{Itzhaki:2018}
N.~Itzhaki and L.~Liram, {\it {A stringy glimpse into the black hole horizon}},  {\em JHEP} {\bf 04} (2018) 018, [\href{http://arxiv.org/abs/1801.04939}{{\tt arXiv:1801.04939}}].

\bibitem{Basha:2018pvt}
R.~Basha, N.~Itzhaki, and L.~Liram, {\it {High Energy Reflection Coefficients of Black Holes and Branes}},  \href{http://arxiv.org/abs/1808.02036}{{\tt arXiv:1808.02036}}.

\bibitem{MotlNeitzke}
L.~Motl and A.~Neitzke, {\it {Asymptotic black hole quasinormal frequencies}},  {\em Adv. Theor. Math. Phys.} {\bf 7} (2003), no.~2 307--330, [\href{http://arxiv.org/abs/hep-th/0301173}{{\tt hep-th/0301173}}].

\bibitem{Neitzke:2003}
A.~Neitzke, {\it {Greybody factors at large imaginary frequencies}},  \href{http://arxiv.org/abs/hep-th/0304080}{{\tt hep-th/0304080}}.

\bibitem{Harmark:2007}
T.~Harmark, J.~Natario, and R.~Schiappa, {\it {Greybody Factors for d-Dimensional Black Holes}},  {\em Adv. Theor. Math. Phys.} {\bf 14} (2010), no.~3 727--794, [\href{http://arxiv.org/abs/0708.0017}{{\tt arXiv:0708.0017}}].

\bibitem{Bonelli:2021}
G.~Bonelli, C.~Iossa, D.~Panea~Lichtig, and A.~Tanzini, {\it {Exact solution of Kerr black hole perturbations via CFT2 and instanton counting: Greybody factor, quasinormal modes, and Love numbers}},  {\em Phys. Rev. D} {\bf 105} (2022), no.~4 044047, [\href{http://arxiv.org/abs/2105.04483}{{\tt arXiv:2105.04483}}].

\bibitem{Bautista:2023}
Y.~F. Bautista, G.~Bonelli, C.~Iossa, A.~Tanzini, and Z.~Zhou, {\it {Black hole perturbation theory meets CFT$_2$: Kerr-Compton amplitudes from Nekrasov-Shatashvili functions}},  {\em Phys. Rev. D} {\bf 109} (2024) 084071, [\href{http://arxiv.org/abs/2312.05965}{{\tt arXiv:2312.05965}}].

\bibitem{Arnaudo:2026gtd}
P.~Arnaudo and B.~Withers, {\it {Bouncing and QNM convergence in Kerr}},  \href{http://arxiv.org/abs/2611.03791}{{\tt arXiv:2611.03791}}.

\bibitem{Ciattaglia:2026uie}
D.~Ciattaglia, A.~Kuntz, and E.~Barausse, {\it {Convergence of the quasinormal-mode expansion of the Kerr Green function}},  \href{http://arxiv.org/abs/2611.23110}{{\tt arXiv:2611.23110}}.

\bibitem{Abedi:2026Kerr}
J.~Abedi, {\it {A Nonthermal Frequency Scale for Gravitational-Wave Reflection by Kerr Black Holes}},  \href{http://arxiv.org/abs/2612.16762}{{\tt arXiv:2612.16762}}.

\bibitem{CasalsTeixeira:2021}
M.~Casals and R.~Teixeira~da Costa, {\it {The Teukolsky--Starobinsky constants: facts and fictions}},  {\em Class. Quant. Grav.} {\bf 38} (2021) 165016, [\href{http://arxiv.org/abs/2102.06734}{{\tt arXiv:2102.06734}}].

\bibitem{Dolan:2008}
S.~R. Dolan, {\it {Scattering and absorption of gravitational plane waves by rotating black holes}},  {\em Class. Quant. Grav.} {\bf 25} (2008) 235002, [\href{http://arxiv.org/abs/0801.3805}{{\tt arXiv:0801.3805}}].

\bibitem{Liu:1996}
H.~Liu and B.~Mashhoon, {\it {On the spectrum of oscillations of a Schwarzschild black hole}},  {\em Class. Quant. Grav.} {\bf 13} (1996) 233.

\bibitem{Andersson:1997}
N.~Andersson, {\it {Evolving test fields in a black-hole geometry}},  {\em Phys. Rev. D} {\bf 55} (1997) 468, [\href{http://arxiv.org/abs/gr-qc/9607064}{{\tt gr-qc/9607064}}].

\bibitem{Correia:2025bhsmatrix}
M.~Correia, T.~Gopalka, G.~Isabella, and A.~M. Wolz, {\it {Analyticity of the black hole S-matrix}},  {\em JHEP} {\bf 10} (2026) 150, [\href{http://arxiv.org/abs/2511.11794}{{\tt arXiv:2511.11794}}].

\bibitem{Masaood:2026}
H.~Masaood, {\it {On the image of the scattering map for horizon-regular solutions of the linear scalar wave equation on the Schwarzschild black hole exterior}},  \href{http://arxiv.org/abs/2607.06668}{{\tt arXiv:2607.06668}}.

\bibitem{Fidkowski:2003nf}
L.~Fidkowski, V.~Hubeny, M.~Kleban, and S.~Shenker, {\it {The Black hole singularity in AdS / CFT}},  {\em JHEP} {\bf 02} (2004) 014, [\href{http://arxiv.org/abs/hep-th/0306170}{{\tt hep-th/0306170}}].

\bibitem{Festuccia:2005pi}
G.~Festuccia and H.~Liu, {\it {Excursions beyond the horizon: Black hole singularities in Yang-Mills theories. I.}},  {\em JHEP} {\bf 04} (2006) 044, [\href{http://arxiv.org/abs/hep-th/0506202}{{\tt hep-th/0506202}}].

\bibitem{Dodelson:2023vrw}
M.~Dodelson, C.~Iossa, R.~Karlsson, and A.~Zhiboedov, {\it {A thermal product formula}},  {\em JHEP} {\bf 01} (2024) 036, [\href{http://arxiv.org/abs/2304.12339}{{\tt arXiv:2304.12339}}].

\bibitem{Ceplak:2024bja}
N.~\v{C}eplak, H.~Liu, A.~Parnachev, and S.~Valach, {\it {Black hole singularity from OPE}},  {\em JHEP} {\bf 10} (2024) 105, [\href{http://arxiv.org/abs/2404.17286}{{\tt arXiv:2404.17286}}].

\bibitem{Ceplak:2025censor}
N.~\v{C}eplak, H.~Liu, A.~Parnachev, and S.~Valach, {\it {Fooling the censor: going beyond inner horizons with the OPE}},  {\em JHEP} {\bf 05} (2026) 001, [\href{http://arxiv.org/abs/2511.09638}{{\tt arXiv:2511.09638}}].

\bibitem{Amado:2008Cavities}
I.~Amado and C.~Hoyos-Badajoz, {\it {{AdS} black holes as reflecting cavities}},  {\em JHEP} {\bf 09} (2008) 118, [\href{http://arxiv.org/abs/0807.2337}{{\tt arXiv:0807.2337}}].

\bibitem{Grinberg:2020fdj}
M.~Grinberg and J.~Maldacena, {\it {Proper time to the black hole singularity from thermal one-point functions}},  {\em JHEP} {\bf 03} (2021) 131, [\href{http://arxiv.org/abs/2011.01004}{{\tt arXiv:2011.01004}}].

\bibitem{Singhi:2024sdr}
K.~Singhi, {\it {Proper time to the singularity and thermal correlators}},  {\em Phys. Rev. D} {\bf 112} (2025), no.~10 106011, [\href{http://arxiv.org/abs/2406.08553}{{\tt arXiv:2406.08553}}].

\bibitem{Singhi:2026xbc}
K.~Singhi, {\it {Exact thermal correlators at vanishing momenta and the black hole singularity}},  \href{http://arxiv.org/abs/2611.05473}{{\tt arXiv:2611.05473}}.

\bibitem{Barrat:2025twb}
J.~Barrat, D.~N. Bozkurt, E.~Marchetto, A.~Miscioscia, and E.~Pomoni, {\it {Analytic thermal bootstrap meets holography}},  {\em JHEP} {\bf 05} (2026) 180, [\href{http://arxiv.org/abs/2510.20894}{{\tt arXiv:2510.20894}}].

\bibitem{Arnaudo:2026axe}
P.~Arnaudo, C.~Iossa, R.~Karlsson, and B.~Withers, {\it {OPE = QNM}},  \href{http://arxiv.org/abs/2607.24909}{{\tt arXiv:2607.24909}}.

\bibitem{Oh:2026qcm}
H.~Oh, {\it {Spectral function, OPE, and QNMs detect different singular points of black branes with unequal R-charges}},  \href{http://arxiv.org/abs/2611.10998}{{\tt arXiv:2611.10998}}.

\bibitem{Jia:2026qvp}
H.~F. Jia and M.~Rangamani, {\it {Expiscating the black hole singularity in holography}},  \href{http://arxiv.org/abs/2611.13261}{{\tt arXiv:2611.13261}}.

\bibitem{Bhattacharya:2026fqs}
J.~Bhattacharya, A.~Mishra, A.~Sharma, and S.~Singha, {\it {A Pole-Cut Formula for Holographic Extremal Correlators}},  \href{http://arxiv.org/abs/2611.34824}{{\tt arXiv:2611.34824}}.

\bibitem{Ratcliffe:2026fux}
A.~Ratcliffe, {\it {First-order transport coefficients from the OPE}},  \href{http://arxiv.org/abs/2612.08206}{{\tt arXiv:2612.08206}}.

\bibitem{Chakravarty:2025four}
J.~Chakravarty, {\it {Imprint of the black hole interior on thermal four-point correlators}},  \href{http://arxiv.org/abs/2512.10912}{{\tt arXiv:2512.10912}}.

\bibitem{Chakravarty:2026xvr}
J.~Chakravarty, {\it {Imaging the two-sided black hole interior with four-point correlators}},  \href{http://arxiv.org/abs/2611.15933}{{\tt arXiv:2611.15933}}.

\bibitem{Chen:2025cee}
H.-Y. Chen, Y.~Hikida, and Y.~Koga, {\it {AdS gravastar and bulk-cone singularities}},  {\em JHEP} {\bf 07} (2025) 199, [\href{http://arxiv.org/abs/2502.11403}{{\tt arXiv:2502.11403}}].

\bibitem{Chen:2025jbf}
H.-Y. Chen, Y.~Hikida, and Y.~Koga, {\it {Bulk-cone singularities and echoes from AdS exotic compact objects}},  {\em JHEP} {\bf 04} (2026) 210, [\href{http://arxiv.org/abs/2512.21535}{{\tt arXiv:2512.21535}}].

\bibitem{Almheiri:2026cpv}
A.~Almheiri, M.~Dodelson, and Z.~Komargodski, {\it {Quantum gravity on the bulk cone}},  \href{http://arxiv.org/abs/2610.31610}{{\tt arXiv:2610.31610}}.

\bibitem{Hartnoll:2026}
S.~A. Hartnoll and A.~Zhiboedov, {\it {Can one hear the shape of a black hole singularity?}},  {\em JHEP} {\bf 12} (2026) 003, [\href{http://arxiv.org/abs/2609.07514}{{\tt arXiv:2609.07514}}].

\bibitem{Oh:2026dky}
H.~Oh, {\it {Kasner Exponents from the Bouncing Singularity}},  \href{http://arxiv.org/abs/2610.31699}{{\tt arXiv:2610.31699}}.

\bibitem{Lyu:2026xec}
H.-D. Lyu, {\it {Landau Theory of Black Brane Phase Transitions from Kasner Singularities}},  \href{http://arxiv.org/abs/2611.14075}{{\tt arXiv:2611.14075}}.

\bibitem{Liu:2026nid}
X.-L. Liu and Z.-Q. Xiao, {\it {High-overtone Dirac quasinormal modes probe Kasner transitions and complex singularities}},  \href{http://arxiv.org/abs/2612.15961}{{\tt arXiv:2612.15961}}.

\bibitem{Batra:2026gbq}
G.~Batra, A.~Levine, and S.~H. Shenker, {\it {A backreacted bouncing geodesic in 2D}},  \href{http://arxiv.org/abs/2609.32071}{{\tt arXiv:2609.32071}}.

\bibitem{Chen:2026efa}
H.-Y. Chen, Y.~Hikida, and Y.~Koga, {\it {Quasinormal modes, complex null geodesics and singularity resolution in regular AdS black holes}},  \href{http://arxiv.org/abs/2610.30915}{{\tt arXiv:2610.30915}}.

\bibitem{Parnachev:2026mai}
A.~Parnachev, {\it {Thermal deep inelastic scattering, universality and complex geodesics}},  \href{http://arxiv.org/abs/2611.21127}{{\tt arXiv:2611.21127}}.

\bibitem{Grozdanov:2026c}
S.~Grozdanov, S.~Valach, and M.~Vrbica, {\it {Bouncing geodesics, black hole singularities, and singularities of thermal correlators}},  {\em JHEP} {\bf 08} (2026) 022, [\href{http://arxiv.org/abs/2603.15598}{{\tt arXiv:2603.15598}}].

\bibitem{Arnaudo:2026}
P.~Arnaudo and B.~Withers, {\it {Bouncing singularities in Schwarzschild: a geometric origin of the QNM convergence region}},  \href{http://arxiv.org/abs/2605.16489}{{\tt arXiv:2605.16489}}.

\bibitem{Grozdanov:2026}
S.~Grozdanov, V.~Movrin, and S.~Valach, {\it {Bouncing Geodesics, Singularities, and the Cavity Thermal Product Formula in Asymptotically Flat and de Sitter Black Holes}},  \href{http://arxiv.org/abs/2606.11297}{{\tt arXiv:2606.11297}}.

\bibitem{Grozdanov:2026b}
S.~Grozdanov, V.~Movrin, and S.~Valach, {\it {Quasinormal modes as exterior probes of black hole interiors in our Universe}},  \href{http://arxiv.org/abs/2608.13643}{{\tt arXiv:2608.13643}}.

\bibitem{LiuRuan:2026Bouncing}
M.~Liu and S.-M. Ruan, {\it {Smoothing the Bouncing-Geodesic Singularity in AdS/CFT}},  \href{http://arxiv.org/abs/2611.03347}{{\tt arXiv:2611.03347}}.

\bibitem{Dodelson:2025}
M.~Dodelson, C.~Iossa, and R.~Karlsson, {\it {Bouncing off a stringy singularity}},  {\em JHEP} {\bf 07} (2026) 161, [\href{http://arxiv.org/abs/2511.09616}{{\tt arXiv:2511.09616}}].

\bibitem{Buric:2026}
I.~Buri\'c, I.~Gusev, and A.~Parnachev, {\it {Stringy resolution of bouncing singularities}},  \href{http://arxiv.org/abs/2610.12311}{{\tt arXiv:2610.12311}}.

\bibitem{Komargodski:2026}
Z.~Komargodski, {\it {Fate of Bouncing Singularities at Finite $G_N$}},  \href{http://arxiv.org/abs/2609.31309}{{\tt arXiv:2609.31309}}.

\bibitem{Grozdanov:2026gaq}
S.~Grozdanov, {\it {Stringy corrections to the bouncing singularity and its resolution in a hyperbolic black hole near the Rindler temperature}},  \href{http://arxiv.org/abs/2612.20246}{{\tt arXiv:2612.20246}}.

\bibitem{AfkhamiJeddi:2025}
N.~Afkhami-Jeddi, S.~Caron-Huot, J.~Chakravarty, and A.~Maloney, {\it {Imprint of the black hole singularity on thermal two-point functions}},  {\em Phys. Rev. D} {\bf 114} (2026), no.~2 025005, [\href{http://arxiv.org/abs/2510.21673}{{\tt arXiv:2510.21673}}].

\bibitem{Jia:2025jbi}
H.~F. Jia and M.~Rangamani, {\it {Thermal spectral function asymptotics and black hole singularity in holography}},  {\em Phys. Rev. D} {\bf 114} (2026), no.~4 046025, [\href{http://arxiv.org/abs/2512.15114}{{\tt arXiv:2512.15114}}].

\bibitem{Giombi:2026kdz}
S.~Giombi, Y.-Z. Li, and J.~Shan, {\it {Bouncing singularities and thermal correlators on line defects}},  {\em JHEP} {\bf 07} (2026) 170, [\href{http://arxiv.org/abs/2603.11012}{{\tt arXiv:2603.11012}}].

\bibitem{Jia:2026ryl}
H.~F. Jia and M.~Rangamani, {\it {Exact holographic thermal spectral functions: OPE, non-perturbative corrections, and black hole singularity}},  \href{http://arxiv.org/abs/2604.10803}{{\tt arXiv:2604.10803}}.

\bibitem{Chakravarty:2026fdm}
J.~Chakravarty and Y.~Zigdon, {\it {A signature of the timelike singularity in holography}},  \href{http://arxiv.org/abs/2610.30134}{{\tt arXiv:2610.30134}}.

\bibitem{Chakravarty:2026les}
J.~Chakravarty and S.~K. Sharma, {\it {Leading stringy corrections to bouncing singularities}},  \href{http://arxiv.org/abs/2612.27369}{{\tt arXiv:2612.27369}}.

\bibitem{Oshita:2022pkc}
N.~Oshita, {\it {Thermal ringdown of a Kerr black hole: overtone excitation, Fermi-Dirac statistics and greybody factor}},  {\em JCAP} {\bf 04} (2023) 013, [\href{http://arxiv.org/abs/2208.02923}{{\tt arXiv:2208.02923}}].

\bibitem{Oshita:2023cjz}
N.~Oshita, {\it {Greybody factors imprinted on black hole ringdowns: An alternative to superposed quasinormal modes}},  {\em Phys. Rev. D} {\bf 109} (2024), no.~10 104028, [\href{http://arxiv.org/abs/2309.05725}{{\tt arXiv:2309.05725}}].

\bibitem{Okabayashi:2024qbz}
K.~Okabayashi and N.~Oshita, {\it {Greybody factors imprinted on black hole ringdowns. II. Merging binary black holes}},  {\em Phys. Rev. D} {\bf 110} (2024), no.~6 064086, [\href{http://arxiv.org/abs/2403.17487}{{\tt arXiv:2403.17487}}].

\bibitem{Rosato:2024arw}
R.~F. Rosato, K.~Destounis, and P.~Pani, {\it {Ringdown stability: Graybody factors as stable gravitational-wave observables}},  {\em Phys. Rev. D} {\bf 110} (2024), no.~12 L121501, [\href{http://arxiv.org/abs/2406.01692}{{\tt arXiv:2406.01692}}].

\bibitem{Oshita:2024fzf}
N.~Oshita, K.~Takahashi, and S.~Mukohyama, {\it {Stability and instability of the black hole greybody factors and ringdowns against a small-bump correction}},  {\em Phys. Rev. D} {\bf 110} (2024), no.~8 084070, [\href{http://arxiv.org/abs/2406.04525}{{\tt arXiv:2406.04525}}].

\bibitem{Konoplya:2024lir}
R.~A. Konoplya and A.~Zhidenko, {\it {Correspondence between grey-body factors and quasinormal modes}},  {\em JCAP} {\bf 09} (2024) 068, [\href{http://arxiv.org/abs/2406.11694}{{\tt arXiv:2406.11694}}].

\bibitem{Konoplya:2024vuj}
R.~A. Konoplya and A.~Zhidenko, {\it {Correspondence between grey-body factors and quasinormal frequencies for rotating black holes}},  {\em Phys. Lett. B} {\bf 861} (2025) 139288, [\href{http://arxiv.org/abs/2408.11162}{{\tt arXiv:2408.11162}}].

\bibitem{Rosato:2025ulx}
R.~F. Rosato, S.~Yi, E.~Berti, and P.~Pani, {\it {Modeling the frequency-domain ringdown amplitude of comparable-mass mergers with greybody factors}},  {\em Phys. Rev. D} {\bf 113} (2026), no.~6 064060, [\href{http://arxiv.org/abs/2512.15877}{{\tt arXiv:2512.15877}}].

\bibitem{Rosato:2026moe}
R.~F. Rosato, M.~De~Amicis, and P.~Pani, {\it {Singular structures and causality of the Schwarzschild Green's function in the frequency domain}},  {\em Phys. Rev. D} {\bf 114} (2026), no.~2 024024, [\href{http://arxiv.org/abs/2603.20490}{{\tt arXiv:2603.20490}}].

\bibitem{Rosato:2026apq}
R.~F. Rosato, F.~Crescimbeni, S.~Yi, E.~Berti, and P.~Pani, {\it {Novel Ringdown Tests of General Relativity with Black Hole Graybody Factors}},  {\em Phys. Rev. Lett.} {\bf 137} (2026), no.~12 121402, [\href{http://arxiv.org/abs/2604.11895}{{\tt arXiv:2604.11895}}].

\bibitem{Konoplya:2026qql}
R.~A. Konoplya and A.~Zhidenko, {\it {Grey-body factors of black holes}},  {\em Rept. Prog. Phys.} {\bf 89} (2026), no.~11 116901, [\href{http://arxiv.org/abs/2610.24356}{{\tt arXiv:2610.24356}}].

\bibitem{Caron-Huot:2022lff}
S.~Caron-Huot, {\it {Holographic cameras: an eye for the bulk}},  {\em JHEP} {\bf 03} (2023) 047, [\href{http://arxiv.org/abs/2211.11791}{{\tt arXiv:2211.11791}}].

\bibitem{Caron-Huot:2025hmk}
S.~Caron-Huot, J.~Chakravarty, and K.~Namjou, {\it {Looking at bulk points in general geometries}},  {\em JHEP} {\bf 06} (2025) 197, [\href{http://arxiv.org/abs/2502.14963}{{\tt arXiv:2502.14963}}].

\bibitem{Caron-Huot:2025she}
S.~Caron-Huot, J.~Chakravarty, and K.~Namjou, {\it {Boundary imprint of bulk causality}},  {\em JHEP} {\bf 07} (2025) 076, [\href{http://arxiv.org/abs/2501.13182}{{\tt arXiv:2501.13182}}].

\bibitem{Glorioso:2018SK}
P.~Glorioso, M.~Crossley, and H.~Liu, {\it {A prescription for holographic Schwinger-Keldysh contour in non-equilibrium systems}},  \href{http://arxiv.org/abs/1812.08785}{{\tt arXiv:1812.08785}}.

\bibitem{Jana:2020SK}
C.~Jana, R.~Loganayagam, and M.~Rangamani, {\it {Open quantum systems and Schwinger-Keldysh holograms}},  {\em JHEP} {\bf 07} (2020) 242, [\href{http://arxiv.org/abs/2004.02888}{{\tt arXiv:2004.02888}}].

\bibitem{Chakrabarty:2019Langevin}
B.~Chakrabarty, J.~Chakravarty, S.~Chaudhuri, C.~Jana, R.~Loganayagam, and A.~Sivakumar, {\it {Nonlinear Langevin dynamics via holography}},  {\em JHEP} {\bf 01} (2020) 165, [\href{http://arxiv.org/abs/1906.07762}{{\tt arXiv:1906.07762}}].

\bibitem{Loganayagam:2025Loops}
R.~Loganayagam, G.~Martin, and S.~K. Sharma, {\it {Loops outside a black hole}},  {\em JHEP} {\bf 06} (2026) 087, [\href{http://arxiv.org/abs/2509.03656}{{\tt arXiv:2509.03656}}].

\bibitem{Loganayagam:2022teq}
R.~Loganayagam, M.~Rangamani, and J.~Virrueta, {\it {Holographic thermal correlators: a tale of Fuchsian ODEs and integration contours}},  {\em JHEP} {\bf 07} (2023) 008, [\href{http://arxiv.org/abs/2212.13940}{{\tt arXiv:2212.13940}}].

\bibitem{Martin:2024mdm}
G.~Martin and S.~K. Sharma, {\it {Open EFT for Interacting Fermions from Holography}},  \href{http://arxiv.org/abs/2403.10604}{{\tt arXiv:2403.10604}}.

\bibitem{Ammon:2026zla}
M.~Ammon, L.~Chawla, and J.~Virrueta, {\it {Non-Gaussian Fluid Effective Actions from Holography}},  \href{http://arxiv.org/abs/2612.19259}{{\tt arXiv:2612.19259}}.

\bibitem{Giveon:2015cma}
A.~Giveon, N.~Itzhaki, and D.~Kutasov, {\it {Stringy Horizons}},  {\em JHEP} {\bf 06} (2015) 064, [\href{http://arxiv.org/abs/1502.03633}{{\tt arXiv:1502.03633}}].

\bibitem{DLMF}
F.~W.~J. Olver et~al., ``{NIST Digital Library of Mathematical Functions}.'' \url{https://dlmf.nist.gov/}.
\newblock Chapters 10, 12 and 13.

\bibitem{BerryHowls:1990}
M.~V. Berry and C.~J. Howls, {\it {Fake Airy functions and the asymptotics of reflectionlessness}},  {\em J. Phys. A} {\bf 23} (1990) L243.

\bibitem{Teukolsky:1972}
S.~A. Teukolsky, {\it {Rotating black holes: separable wave equations for gravitational and electromagnetic perturbations}},  {\em Phys. Rev. Lett.} {\bf 29} (1972) 1114--1118.

\bibitem{Starobinsky:1973}
A.~A. Starobinsky, {\it {Amplification of waves during reflection from a rotating black hole}},  {\em Sov. Phys. JETP} {\bf 37} (1973) 28.

\bibitem{TeukolskyPress:1974}
S.~A. Teukolsky and W.~H. Press, {\it {Perturbations of a rotating black hole. III. Interaction of the hole with gravitational and electromagnetic radiation}},  {\em Astrophys. J.} {\bf 193} (1974) 443--461.

\bibitem{NewmanJanis:1965}
E.~T. Newman and A.~I. Janis, {\it {Note on the Kerr spinning particle metric}},  {\em J. Math. Phys.} {\bf 6} (1965) 915--917.

\bibitem{Flammer}
C.~Flammer, {\em {Spheroidal Wave Functions}}.
\newblock Stanford University Press, Stanford, 1957.

\bibitem{Breuer:1977}
R.~A. Breuer, M.~P. Ryan, and S.~Waller, {\it {Some properties of spin-weighted spheroidal harmonics}},  {\em Proc. Roy. Soc. Lond. A} {\bf 358} (1977) 71--86.

\bibitem{Berti:2005gp}
E.~Berti, V.~Cardoso, and M.~Casals, {\it {Eigenvalues and eigenfunctions of spin-weighted spheroidal harmonics in four and higher dimensions}},  {\em Phys. Rev. D} {\bf 73} (2006) 024013, [\href{http://arxiv.org/abs/gr-qc/0511111}{{\tt gr-qc/0511111}}]. [Erratum: Phys. Rev. D 73, 109902 (2006)].

\bibitem{Casals:2019}
M.~Casals, A.~C. Ottewill, and N.~Warburton, {\it {High-order asymptotics for the spin-weighted spheroidal equation at large real frequency}},  {\em Proc. Roy. Soc. Lond. A} {\bf 475} (2019) 20180701, [\href{http://arxiv.org/abs/1810.00432}{{\tt arXiv:1810.00432}}].

\bibitem{Keshet:2012}
U.~Keshet and A.~Ben-Meir, {\it {The missing asymptotic sector of rotating black-hole spectroscopy}},  {\em Phys. Lett. B} {\bf 737} (2014) 379--382, [\href{http://arxiv.org/abs/1207.2460}{{\tt arXiv:1207.2460}}].

\bibitem{Teukolsky:1973}
S.~A. Teukolsky, {\it {Perturbations of a rotating black hole. I. Fundamental equations for gravitational, electromagnetic, and neutrino-field perturbations}},  {\em Astrophys. J.} {\bf 185} (1973) 635--647.

\bibitem{Starobinsky:1974}
A.~A. Starobinsky and S.~M. Churilov, {\it {Amplification of electromagnetic and gravitational waves scattered by a rotating black hole}},  {\em Sov. Phys. JETP} {\bf 38} (1974) 1.

\bibitem{Chandrasekhar}
S.~Chandrasekhar, {\em {The Mathematical Theory of Black Holes}}.
\newblock Oxford University Press, 1983.

\bibitem{Casals:2005}
M.~Casals and A.~C. Ottewill, {\it {High frequency asymptotics for the spin-weighted spheroidal equation}},  {\em Phys. Rev. D} {\bf 71} (2005) 064025, [\href{http://arxiv.org/abs/gr-qc/0409012}{{\tt gr-qc/0409012}}].

\bibitem{AnderssonHowls:2004}
N.~Andersson and C.~J. Howls, {\it {The asymptotic quasinormal mode spectrum of non-rotating black holes}},  {\em Class. Quant. Grav.} {\bf 21} (2004), no.~6 1623--1642, [\href{http://arxiv.org/abs/gr-qc/0307020}{{\tt gr-qc/0307020}}].

\bibitem{Kasner:1921}
E.~Kasner, {\it {Geometrical theorems on Einstein's cosmological equations}},  {\em Am. J. Math.} {\bf 43} (1921) 217--221.

\bibitem{Frenkel:2020}
A.~Frenkel, S.~A. Hartnoll, J.~Kruthoff, and Z.~D. Shi, {\it {Holographic flows from CFT to the Kasner universe}},  {\em JHEP} {\bf 08} (2020) 003, [\href{http://arxiv.org/abs/2004.01192}{{\tt arXiv:2004.01192}}].

\bibitem{Ceplak:2026}
N.~\v{C}eplak and S.~Valach, {\it {Where's Kasner? OPE Signature of Kasner Exponents}},  \href{http://arxiv.org/abs/2609.23776}{{\tt arXiv:2609.23776}}.

\bibitem{BenIsrael:2017}
R.~Ben-Israel, A.~Giveon, N.~Itzhaki, and L.~Liram, {\it {On the black hole interior in string theory}},  {\em JHEP} {\bf 05} (2017) 094, [\href{http://arxiv.org/abs/1702.03583}{{\tt arXiv:1702.03583}}].

\bibitem{Castro:2013}
A.~Castro, J.~M. Lapan, A.~Maloney, and M.~J. Rodriguez, {\it {Black Hole Scattering from Monodromy}},  {\em Class. Quant. Grav.} {\bf 30} (2013) 165005, [\href{http://arxiv.org/abs/1304.3781}{{\tt arXiv:1304.3781}}].

\bibitem{KeshetNeitzke:2008}
U.~Keshet and A.~Neitzke, {\it {Asymptotic spectroscopy of rotating black holes}},  {\em Phys. Rev. D} {\bf 78} (2008) 044006, [\href{http://arxiv.org/abs/0709.1532}{{\tt arXiv:0709.1532}}].

\bibitem{Mano:1996}
S.~Mano, H.~Suzuki, and E.~Takasugi, {\it {Analytic solutions of the Teukolsky equation and their low frequency expansions}},  {\em Prog. Theor. Phys.} {\bf 95} (1996) 1079, [\href{http://arxiv.org/abs/gr-qc/9603020}{{\tt gr-qc/9603020}}].

\bibitem{Dorey:2007}
P.~Dorey, C.~Dunning, and R.~Tateo, {\it {The ODE/IM correspondence}},  {\em J. Phys. A} {\bf 40} (2007) R205, [\href{http://arxiv.org/abs/hep-th/0703066}{{\tt hep-th/0703066}}].

\bibitem{Cantarini:2021}
M.~Cantarini, {\it {A note on Clebsch--Gordan integral, Fourier--Legendre expansions and closed form for hypergeometric series}},  {\em Ramanujan J.} {\bf 59} (2022), no.~2 549--557, [\href{http://arxiv.org/abs/2107.11969}{{\tt arXiv:2107.11969}}].

\bibitem{Zhou:2014}
Y.~Zhou, {\it {Legendre functions, spherical rotations, and multiple elliptic integrals}},  {\em Ramanujan J.} {\bf 34} (2014) 373, [\href{http://arxiv.org/abs/1301.1735}{{\tt arXiv:1301.1735}}].

\bibitem{Wan:2012}
J.~G. Wan, {\it {Moments of products of elliptic integrals}},  {\em Adv. Appl. Math.} {\bf 48} (2012) 121, [\href{http://arxiv.org/abs/1101.1132}{{\tt arXiv:1101.1132}}].

\bibitem{Dorey:2001}
P.~Dorey, C.~Dunning, and R.~Tateo, {\it {Spectral equivalences, Bethe ansatz equations, and reality properties in ${\cal PT}$-symmetric quantum mechanics}},  {\em J. Phys. A} {\bf 34} (2001) 5679, [\href{http://arxiv.org/abs/hep-th/0103051}{{\tt hep-th/0103051}}].

\end{thebibliography}\endgroup

\end{document}